\documentclass[sn-mathphys,Numbered]{sn-jnl}

\usepackage[utf8]{inputenc}
\usepackage[T1]{fontenc}

\usepackage{amsmath, amssymb}
\usepackage{graphicx, nicefrac, textcomp}
\usepackage{mwe}
\usepackage{braket}
\usepackage{color}
\usepackage{dcolumn}
\usepackage{float}
\usepackage{dsfont}
\usepackage{ragged2e} 
\usepackage[version=4]{mhchem}
\usepackage[title]{appendix}
\usepackage[table]{xcolor} 
\usepackage{manyfoot} 
\usepackage{booktabs} 
\usepackage{tabularx}

\definecolor{codebg}{RGB}{240, 240, 240} 

\newcommand{\code}[1]{%
  \colorbox{codebg}{\small\ttfamily #1}%
}

\let\cline\cmidrule

\hypersetup{colorlinks=true,citecolor=blue,linkcolor=blue,urlcolor=blue}

\definecolor{tableheader}{gray}{0.80}
\definecolor{sectionheader}{gray}{0.88}
\definecolor{rowgray}{gray}{0.95}

\newcommand{\mr}{\mathrm}

\newcommand{\mi}{\mu^i}

\newcommand{\oi}{\Omega^i}
\newcommand{\hi}{\Phi^i}
\newcommand{\dmi}{\Delta\mu^i}

\newcommand{\al}{\alpha}
\newcommand{\ab}{{\alpha\beta}}
\newcommand{\aby}{{\alpha\beta\gamma}}
\newcommand{\abyd}{{\alpha\beta\gamma\delta}}
\newcommand{\abyde}{{\alpha\beta\gamma\delta\epsilon}}

\newcommand{\be}{\beta}
\newcommand{\by}{{\beta\gamma}}

\newcommand{\bfr}{\mathbf{r}}

\newcommand{\ecom}{COM}

\begin{document}

\title[Equivariant NN-Augmented Polarizable Force Fields for Water]{Equivariant Neural Network-Augmented Polarizable Force Fields for Solvent Simulations: Water as an Example}

\author*[1]{\fnm{Anoop} \sur{Ajaya Kumar Nair}}\email{mailanoopanair@gmail.com}

\author[1]{\fnm{Moritz} \sur{Sallermann}}

\author[1]{\fnm{Magnus A. H.} \sur{Christiansen}}

\author[1]{\fnm{Hannes} \sur{J\'onsson}}

\author*[1]{\fnm{Elvar} \spfx{{\"O}rn} \sur{J\'onsson}}\email{elvarorn@hi.is}

\affil*[1]{\orgdiv{Science Institute and Faculty of Physical Sciences}, \orgname{University of Iceland}, \orgaddress{\postcode{107}, \city{Reykjav\'ik}, \country{Iceland}}}

\abstract{Accurate molecular simulations of water require a faithful description of both the long-range, self-consistent electrostatic polarization response and the short-range quantum-mechanical interactions that govern hydrogen bonding. Physically motivated polarizable force fields capture the former with well-defined, transferable parameters, while machine-learned interatomic potentials excel at the latter but, due to their finite atomic cutoffs, cannot represent long-range and many-body electrostatic effects without additional architecture-specific machinery. Here we present SCME-MACE, a hybrid potential that combines the Single-Center Multipole Expansion (SCME), a polarizable force field built on geometry-dependent multipole moments up to the hexadecapole and self-consistently induced dipole and quadrupole moments, with an equivariant graph neural network based on the Message Passing Atomic Cluster Expansion (MACE) architecture. The neural network component is trained, via a difference-learning approach starting from the mace-mp-0 foundation model, to correct only the residual short-range interactions not captured by SCME, avoiding double counting of long-range electrostatics. We validate SCME-MACE against density-functional-theory reference data for water dimers, trimers, and clusters up to hexamers, as well as for liquid water and ice. The hybrid model reproduces reference interaction energies with sub-meV-per-atom accuracy, correctly recovers the long-range asymptotic decay of the interaction energy beyond the neural network's cutoff radius, where standard MACE fails, captures the induction-driven anisotropy of cluster polarizabilities, and reproduces infrared vibrational spectra, demonstrating a transferable and interpretable route to combining physical and data-driven potentials.}

\keywords{polarizable force field, machine-learned interatomic potential, equivariant neural network, multipole electrostatics, water}

\maketitle

\section{Introduction}

Accurate molecular simulations of aqueous and polar environments demand an accurate representation of both the static electrostatic character of solvent molecules and their dynamic polarization response to fluctuating molecular environments \cite{MDIonic,jing2019polarizable}. Point-charge models, while computationally efficient, fail to capture the higher-order multipole character of the charge distribution and are inherently limited in their transferability across the gas, liquid, and solid phases \cite{HALGREN2001236}. This has motivated the development of an extensive family of polarizable potential functions for water, each approaching the problem with distinct physical philosophies \cite{shi2015polarizable}.

Several \ce{H2O} potential functions incorporating atomic or molecular polarizability exist~\cite{cisneros:2016,yu2005accounting,lopes2009molecular,scme, scme2}, including Thole-type multipole models such as the TTMn series~\cite{burnham2002development,ttmn2fr,fanourgakis2008development,burnham2008vibrational} and HBB2-pol~\cite{hbbpola,hbbpolb}. The TTM family, developed primarily by Fanourgakis and Xantheas~\cite{ttmn2fr, fanourgakis2008development}, uses atomic-site point charges augmented with inducible dipoles to balance accuracy and computational tractability. HBB2-pol combines a highly accurate short-range surface derived from permutationally invariant polynomials with TTM4-F-based long-range polarization, enabling near-chemical-accuracy condensed phase simulations. An alternative to single-site potentials is the fully distributed point multipole approach, exemplified by ASP-W4~\cite{aspw4}, DPP2~\cite{dpp2}, and DIFF~\cite{diff}, which decompose monomer properties and dimer interaction terms into atomic-site electrostatic, dispersion, repulsion, charge penetration, and charge delocalization contributions. ASP-W4, developed by Stone \textit{et al.}~\cite{aspw4}, uses distributes electrostatic multipole moments up to the hexadecapole as well as distributed polarizabilites up to quadrupole-quadrupole on all atomic sites for a physically motivated electrostatic decomposition. DPP2, by Jordan \textit{et al.}~\cite{dpp2}, extends this by explicitly treating charge penetration, induction, and charge transfer through distributed polarizable sites, yielding accurate interaction energies for water clusters and liquid water structure. DIFF~\cite{diff} includes atomic polarizabilities up to third rank and, despite being fitted only to dimer properties, accurately describes cluster interaction energies. However, distributed multipole approaches introduce point charges and the associated long-range Coulomb interactions, which pose challenges for condensed phase simulations \cite{thole:1981}. 


Potential energy functions with a high-level description of the electrostatics (based on the single center multipole expansion (SCME)) and thereby transferable to different environments have also been developed for water and acetonitrile~\cite{jonsson2019polarizable, dohn2019polarizable, naserifar2018quantum, EOJ2022, myneni2022polarizable}, typically parameterized by fitting quantum mechanical calculations (such as energy, atomic forces, multipole moments, and polarizabilities) of solvent molecules at a specified level of theory.

Representing a major advancement in hybrid many-body modeling, the MB-pol potential energy surface~\cite{mbbpola, mbbpolb, mbbpolc} unifies explicit physical electrostatics with data-driven short-range corrections. MB-pol combines the TTM4-F polarizable force field for long-range electrostatics and induction with non-linear permutationally invariant polynomial (PIP) fits to capture short-range two- and three-body quantum mechanical interactions at the coupled-cluster level (CCSD(T)). Although MB-pol accurately predicts the structural, thermodynamic, and dynamical properties of water across cluster, liquid, and ice phases, it relies on explicit polynomial expansions specifically parameterized for monomer, dimer, and trimer configurations of \ce{H2O}. Consequently, extending this methodology to multi-component systems, solute-solvent mixtures, or alternative molecular species requires deriving and fitting distinct, high-dimensional PIP representations for every unique combination of multi-body interactions, presenting parameterization and scaling challenges compared to modular atomic neural network representations.

Machine-learned interatomic potentials (MLIPs) offer an alternative, highly promising route to accurate molecular simulations, approaching quantum-mechanical accuracy at a fraction of the cost of direct ab initio calculations~\cite{MLIP1,MLIP2}. Trained on energies, forces, and stresses from density functional theory or higher-level methods such as coupled-cluster theory, MLIPs can reproduce complex potential energy surfaces across chemically diverse environments~\cite{BehHDNNP}. Several such models have been developed for water: the NEP-MB-pol framework combines a neuroevolution potential trained on near-coupled-cluster-accuracy MB-pol data with path-integral techniques, reproducing structural, thermodynamic, and transport properties across a broad temperature range~\cite{Xu2025}. Equivariant MLIPs trained solely on bulk liquid configurations have further been shown to recover the correct many-body decomposition of gas-phase water clusters and to transfer stably to ice and vapor-liquid equilibrium; a feat conventional invariant architectures fail to achieve~\cite{TMLIP}.

Despite these advances, standard MLIPs face fundamental limitations particularly acute for polar molecular liquids. Most widely used models decompose the total energy into local atomic contributions within a fixed spatial cutoff~\cite{MLIPBG}, neglecting long-range electrostatic and dispersion interactions by construction and leading to unphysical dielectric responses~\cite{parker2026falsemetallizationshortrangedmachine}, failure at liquid-vapor interfaces, and incorrect behavior in dilute ionic solutions~\cite{les2025}. A deeper problem is polarization: when H$_2$O acts as a solvent, its dipole moment increases from approximately 1.85~D in the gas phase to an effective 2.6-3.0~D in the liquid, driven by cooperative mutual induction that is inherently non-local and self-consistent~\cite{manybodywater2020}. Standard MLIPs, including message-passing architectures, encode these effects only implicitly through training and cannot respond explicitly and self-consistently to changes in the electrostatic environment. Charges derived from local geometry alone therefore cannot capture induced polarization between well-separated subsystems or respond correctly to external electric fields~\cite{cm5nnwater2024}, limiting transferability to environments (interfaces, dilute solutions, mixed phases) where the local electrostatic context differs from the training distribution. These shortcomings are compounded by the fact that low test-set errors in energies and forces do not guarantee accurate dynamical or thermodynamic properties, since rare-event configurations and transition states are systematically underrepresented in training data~\cite{fu2023forces}.

A growing body of work has sought to remedy the long-range deficiency of MLIPs directly within the network architecture rather than through an external physical model. Latent Ewald Summation augments an otherwise short-range MLIP with environment-dependent latent charges propagated through an Ewald summation to recover long-range electrostatic response without explicit multipole physics~\cite{les2025}. Related Sum-Of-Gaussians and Fourier-convolution architectures (e.g., SOG-Net) learn a short- and long-range kernel decomposition end-to-end from reference data~\cite{sognet}, while charge-equilibration and fourth-generation neural network potentials similarly learn global, environment-dependent charges to restore non-locality~\cite{4thG-NN}. Effective as they are, these approaches place the burden of learning a physically ambiguous quantity, an atomic ``charge'' or latent variable with no unique definition; entirely on the network, and their long-range response is entirely learned from the training distribution rather than fixed \textit{a priori}, offering no independent (e.g., multipole or polarizability) reference against which the resulting charges/latents can be validated. However, Ref.~\cite{les2026limits} presents a contrasting view, arguing that
incorporating long-range electrostatics into MLIPs may be simpler than is commonly
assumed. The authors distil two design principles: (i) a Coulomb functional form
with environment-dependent atomic charges predicted from the same local features
used for the short-range energy, and (ii) no explicit training on DFT partial
charges, whose definition is ambiguous. Trained solely on standard energy and
force data, such models avoid the need for charge labels, and the additional
fitting steps that charge-based training can require, while still recovering
physically meaningful charges and electrical response.
By contrast, pairing a machine-learned short-range correction with an independently validated, physically parameterized polarizable multipole model sidesteps the need to learn electrostatics from scratch, anchoring the long-range response to a transferable, interpretable framework whose parameters are fixed a priori by monomer and small n-cluster (n = 2-6) quantum-chemical properties rather than implicitly absorbed into the network's training data.

These considerations motivate a hybrid strategy in which the physically non-local, self-consistent polarization response is handled by an explicit, transferable electrostatic model (SCME \cite{scme,scme2}), while an equivariant neural network model (ex. MACE\cite{MACE}) captures the residual short-range quantum-mechanical interactions. Here we introduce SCME-MACE, which combines the Single-Center Multipole Expansion (SCME) polarizable force field with MACE, a state-of-the-art equivariant message-passing neural network that encodes up to four-body atomic correlations in a single interaction layer, achieving high accuracy with strict $O(3)$-equivariance and reduced data requirements relative to conventional two-body architectures.  Because SCME employs no distributed point charges, it avoids spurious long-range Coulomb artifacts common to distributed-multipole models, while retaining a rigorous, transferable electrostatic description across gas, liquid, and solid phases. 

By uniting the physical rigor of SCME with the short-range expressivity of MACE, the resulting potential aims to be simultaneously accurate, interpretable, and transferable. Quantitatively, we show that SCME-MACE reproduces reference density-functional-theory interaction energies for water dimers, trimers, and clusters up to the hexamer with sub-meV-per-atom accuracy, and that beyond the neural network's finite graph-convolution cutoff its long-range behavior remains physically smooth, with asymptotic errors confined to within about 0.2~meV/atom, compared with underbinding artifacts of up to $\sim$2~meV/atom for a standard (non-augmented) MACE model. Cluster-averaged energy errors ($n=3$--6) remain below 1.0~meV/atom with no systematic growth with cluster size, indicating a size-consistent, transferable short-range correction. The model further  captures the anisotropy of cluster dipole--dipole polarizabilities that arises from mutual induction, with isotropic polarizabilities within $5\%$ of reference values, and the infrared vibrational spectra of cyclic water clusters with relative errors below 3\% in the intramolecular bending and stretching regions and mean absolute errors of $0.4$--$45$~cm$^{-1}$ for the intermolecular modes, and is additionally applied to the structural properties of liquid water and the equation of state of ice. In what follows, we describe the SCME-MACE framework, beginning with a brief overview of the SCME model~\cite{EOJ2022, myneni2022polarizable}, its generalization to use geometry-dependent moments, the generation of training data for the MACE correction, and the validation of the composite SCME-MACE model for solvent simulations.

\section{Theory: Single Center Multipole Expansion}

The Single Center Multipole Expansion (SCME) model is a polarizable force field framework that collapses a molecule's full electrostatic and non-bonded identity onto a single interaction site. In the flexible variant of the SCME model, the total energy is a functional of the potential, $V_s^i$, evaluated at each molecular \ecom\ site $i$, 
 where $s=0,1,2,3\dots$ denotes the rank of the multipole-coupled potential derivative at site $i$ (potential, field, field gradient, and so on), and of the internal geometry, $G^i$, of each monomer, and is given by equation \ref{eq:scme_full_eq}.

\begin{align}
    E_\mr{tot}[\{V_s^i, G^{i}\}] = &E_\mr{elst}[\{V_s^i, G^{i}\}] 
                      + E_\mr{non-elst}[G^{i}] + E_\mr{mon}[G^{i}]
    \label{eq:scme_full_eq}
\end{align}
where the terms on the right hand side are, $E_\mr{elst}[\{V_s^i, G^{i}\}]$, 
the total electrostatic energy and
the non-electrostatic terms, $E_\mr{non-elst}[G^{i}]$, which includes non-electrostatic terms such 
as a pair-wise repulsive ($E_{rep}$, section \ref{sec:repulsion-theory}) and short to intermediate range potential functions (for example, the $C_{10}$ dispersion function mentioned in SCME/f~\cite{EOJ2022}). 
$E_\mr{mon}[G^{i}]$ is a potential function, which in the case of SCME/f~\cite{EOJ2022} is a sum of the internal energies described by the Partridge-Schwenke~\cite{Partridge1997TheDO} potential energy surface (PS-PES) of the water monomer. In the SCME-MACE model, the dispersion component is replaced by a mace-mp-0 foundation model fine-tuned via a difference learning approach ($E_{mace}$).  
Concretely, the non-electrostatic term $E_\mr{non-elst}[G^i]$ of equation~\ref{eq:scme_full_eq} is \emph{not} carried over unchanged into equation~\ref{eq:scme_mace_full_eq}; the analytic $C_{10}$ dispersion function is dropped entirely, and only the pair-wise repulsion survives, denoted $E_\mr{rep}[G^i]$ (Section~\ref{sec:non_elect_energy}). The resulting gap left by the removed dispersion term together with the more general short-range residual not captured by the SCME description as a whole (permanent electrostatics, induction and repulsion; see Section~\ref{sec:egnn_correction})  is what the machine-learned term $E_\mr{mace}[G^i]$ is trained to reproduce via difference learning (equation~\ref{eq:delta_learning}). $E_\mr{mace}$ therefore both replaces the discarded dispersion function \emph{and} absorbs the residual short-range quantum-mechanical effects (exchange-repulsion, charge-penetration, correlation) that $E_\mr{rep}$ and $E_\mr{elst}$ do not capture. Because $E_\mr{mace}$ is trained on intermolecular interaction energies only, the monomer term $E_\mr{mon}$ is not part of the learned residual, and the intramolecular energy remains that of the PS-type PES (Section~\ref{subsec:PSEnergy}). No term is double-counted between $E_\mr{rep}$ and $E_\mr{mace}$: the SCME model depicted in equation \ref{eq:scme_full_eq} is thus modified into equation \ref{eq:scme_mace_full_eq}, representing the full SCME-MACE model.

\begin{align}
    E_\mr{tot}[\{V_s^i, G^{i}\}] = &E_\mr{elst}[\{V_s^i, G^{i}\}] 
                      + E_\mr{rep}[G^{i}] + E_\mr{mon}[G^{i}] + E_\mr{mace}[G^{i}]
    \label{eq:scme_mace_full_eq}
\end{align}

\noindent\textbf{Note on dispersion:} Removing the analytic dispersion term is consistent with the reference data used
for difference learning. The training data are computed with the PBE functional,
which, like other semi-local functionals, does not describe long-range dispersion:
the reference interaction energies contain no $-C_6/r^6$ tail, and whatever
dispersion-like binding PBE provides is short-ranged and therefore lies within the
cutoff of $E_\mr{mace}$. An explicit dispersion term would thus have no counterpart
in the reference and would introduce binding that is absent from the training
target. This choice is, however, not irreversible. If the model is trained against
a reference that includes dispersion, such as a dispersion-corrected functional
(e.g., PBE-D3) or a higher-level method, an explicit long-range dispersion term,
for example a damped $C_6/C_8/C_{10}$ multipole expansion about the \ecom\ sites,
can be reintroduced alongside $E_\mr{mace}$. Because $E_\mr{mace}$ is strictly
local, such a term would be required to recover the dispersion tail beyond the
machine-learning cutoff, and it would also separate this contribution from the
learned short-range correction rather than leaving it absorbed implicitly.


\noindent The following sections explain in detail the current implementation of each energy term in equation \ref{eq:scme_mace_full_eq}.

\subsection{Electrostatics(\textbf{$E_{elst}$})}
\label{sec: scme_elst_energy}

\begin{figure}[h!]
\centering
\includegraphics[width=0.5\textwidth]{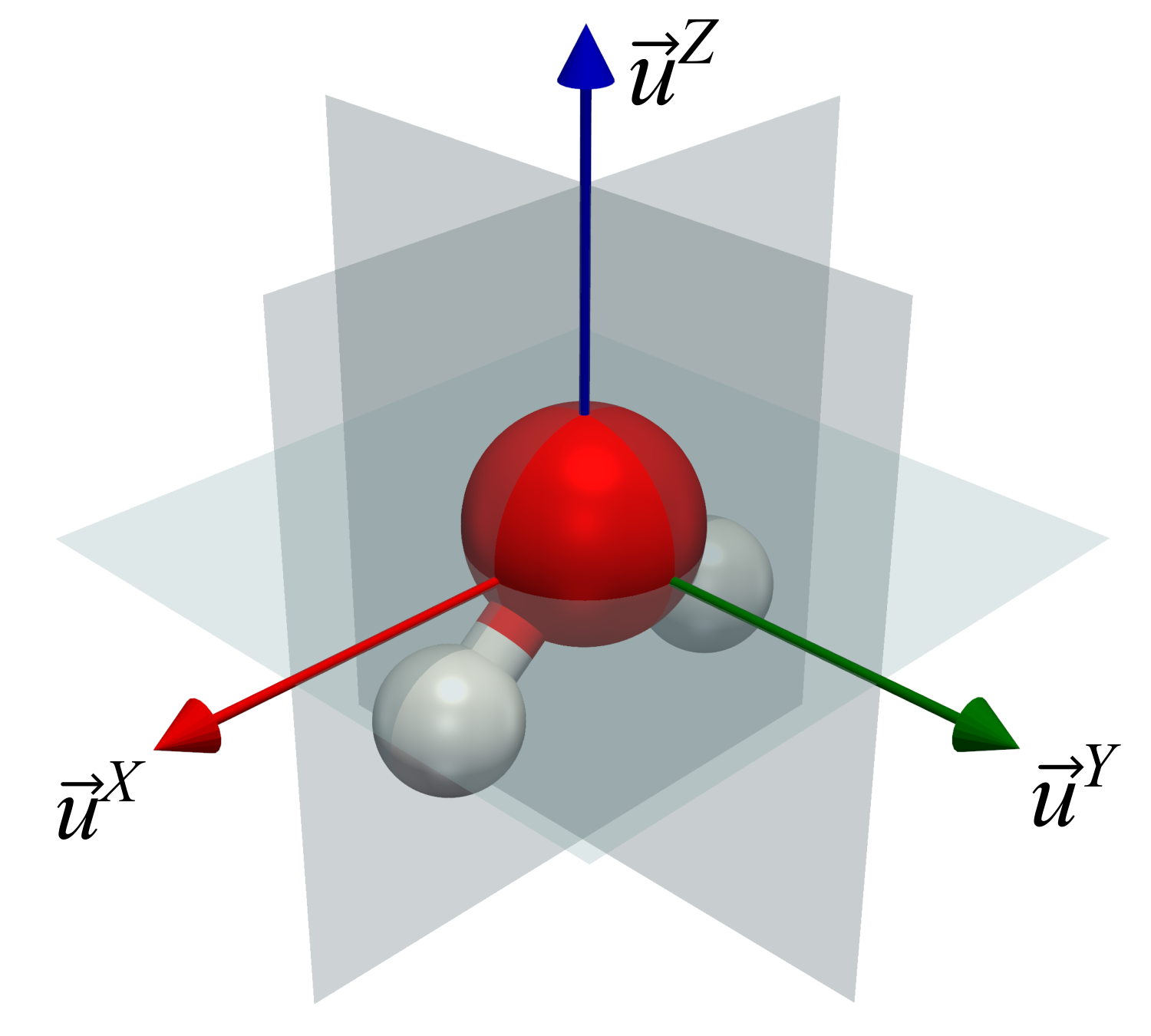}  
\caption{Standard orientation of the \ce{H2O} molecule. 
The unitary vectors $\{\vec{u}^X,\vec{u}^Y,\vec{u}^Z\}$ of the local molecular frame define the local-to-global coordinate frame rotation matrix (see \ref{sssec:LtoG}).}
\label{fig:h2o_svg}
\end{figure}

\noindent The electrostatic term can be split up into three components as given in equation \ref{eq:scme_elst}
\begin{align}
 E_\mr{elst}[\{V^i_s,G^{i}\}] &= E_\mathrm{perm}[\{V^i_s,G^{i}\}] + E_\mathrm{pol}[\{V^i_s,G^{i}\}] + E_\mathrm{self}[\{V^i_s,G^{i}\}] \label{eq:scme_elst}
\end{align}
accounting for the inter- and intramolecular contribution to the total electrostatic energy in the system. Each MM site $i$ in the SCME model is assigned a set of geometry-dependent  permanent multipole moments up to and including the hexadecapole,
$M^i=\{\mi_\al(G^i),\Theta^i_\ab(G^i),\oi_\aby(G^i),\hi_\abyd(G^i)\}$. In addition, each site is assigned geometry-dependent polarizabilities, such as, dipole-dipole ($\alpha^{i}_{\alpha,\beta}(G^i)$), dipole-quadrupole ($A^{i}_{\alpha,\beta\gamma}(G^i)$), and quadrupole-quadrupole ($C^{i}_{\alpha\beta, \gamma\delta}(G^i)$) polarizabilities, resulting in the induced moments $\Delta M^i=\{\dmi_\al(G^i),\Delta\Theta^i_\ab(G^i)\}$. At self-consistency $E_\mathrm{perm}[\{V^i_s,G^{i}\}]$ and $E_\mathrm{pol}[\{V^i_s,G^{i}\}]$ combine to give equation \ref{eq:scme_elst_conv}.
\begin{align}
 E_\mr{perm+pol}[\{V^i_s, G^i\}] &= \frac{1}{2}\sum_i^{N_\mathrm{MM}}\Big[(\mu^i_\al(G^i)+\Delta\mi_\al(G^i))V^i_\al(G^i) \nonumber \\
 & + (\Theta^i_\ab(G^i) + \Delta \Theta^i_\ab(G^i))V^i_\ab(G^i) \nonumber \\
 & + \Omega^i_\aby(G^i) V^i_\aby(G^i) \nonumber \\
 & + \Phi^i_\abyd(G^i) V^i_\abyd(G^i) \Big]
 \label{eq:scme_elst_conv}
\end{align}
The on-site self-energy ($E_\mr{self}$) is given by equation \ref{eq:scme_elst_self} and accounts for the cost in energy to polarize the molecules. 
\begin{align}
E_{\mathrm{self}}[\{V^i_s, G^i\}]
&= -\frac{1}{2}\sum_i^{N_{\mathrm{MM}}}
\Big(
\Delta \mu_\alpha (G^i) V^i_\alpha(G^i) + \frac{1}{3}\Delta \Theta^i_{\alpha\beta}(G^i) V^i_{\alpha\beta}(G^i)
\Big) \label{eq:scme_elst_self}
\end{align}
The induced dipole ($\Delta\mu^i_\al$) and quadrupole ($\Delta\Theta^i_\ab$) moments on
each molecule $i$ are converged iteratively/self-consistently (SCME-SCF cycle) under the influence of the field of all other
molecules. Given the potential field $V^i_\alpha$ and potential field gradient
$V^i_{\alpha\beta}$ at the center of mass of molecule $i$, the induced moments
are given in equation set~\ref{eq:SCF1}.
\begin{align}
    \Delta\mu^i_\alpha(G^i) &= -\alpha^i_{\alpha,\beta}(G^i)V^i_\beta(G^i)
        - \frac{1}{3}A^i_{\alpha,\beta\gamma}(G^i)V^i_{\beta\gamma}(G^i), \nonumber\\
    \Delta\Theta^i_{\alpha\beta}(G^i) &= -A^i_{\gamma,\alpha\beta}(G^i)V^i_\gamma(G^i)
        - C^i_{\gamma\delta,\alpha\beta}(G^i)V^i_{\gamma\delta}(G^i)
        \label{eq:SCF1}
\end{align}
where the external field at site $i$ is the superposition of contributions
from all other sites $j$, as given in equation~\ref{eq:SCF2}.
\begin{align}
    V^i_\alpha(G^i) &= \sum_{j \neq i}
        \Big[
            -T^{ij}_{\alpha\beta}\!\left(\mu^j_\beta(G^j) + \Delta\mu^j_\beta(G^j)\right) +\frac{1}{3}T^{ij}_{\alpha\beta\gamma} 
             \!\left(\Theta^j_{\beta\gamma}(G^j)+\Delta\Theta^j_{\beta\gamma}(G^j)\right) \nonumber \\
            &-\frac{1}{15}T^{ij}_{\alpha\beta\gamma\delta}\Omega^j_{\beta\gamma\delta}(G^j)
            +\frac{1}{105}T^{ij}_{\alpha\beta\gamma\delta\eta}
             \Phi^j_{\beta\gamma\delta\eta}(G^j)
        \Big]
        \label{eq:SCF2}
\end{align}
and 
$$T^{ij} = \frac{1}{r^{ij}}\lambda_0(r^{ij})$$
is a damped zeroth-order Coulomb interaction tensor with
$r^{ij}$ the distance between molecules $i$ and $j$, and zeroth-order damping function: 
$$\lambda_0(r^{ij}) = \text{erf}(\tau_er^{ij})$$
where $\tau_e$ is the electrostatic damping factor , i.e.\ $\tau_e \equiv 1/g$ where $g$ is the Gaussian damping width used in Appendix~\ref{app:DIT} (equation~\ref{eq:gaussdamp}); the two are the same damping function written in inverse-length ($\tau_e$) versus length ($g$) form, and this identification is used consistently throughout. 
In some cases it can be beneficial to include a polarization mixing term (similar to density mixing used in practical implementation of KS-DFT), such that
\begin{equation}
 \Delta M^i_{t+1} = (1 - a)\Delta M^{i}_{new}  + a\Delta M^i_{t}; M \in \{\mi_{\alpha}, \Theta^i_{\alpha\beta}\}
\end{equation}
where $a$ is a mixing parameter and $t$ is the SCF step. 
This has proven to stabilize the SCME-SCF cycle in highly symmetric arrangements of polarizable centers in periodic lattices.~\cite{myneni2022polarizable}

\begin{figure}[!t]
\centering
\includegraphics[width=\linewidth]{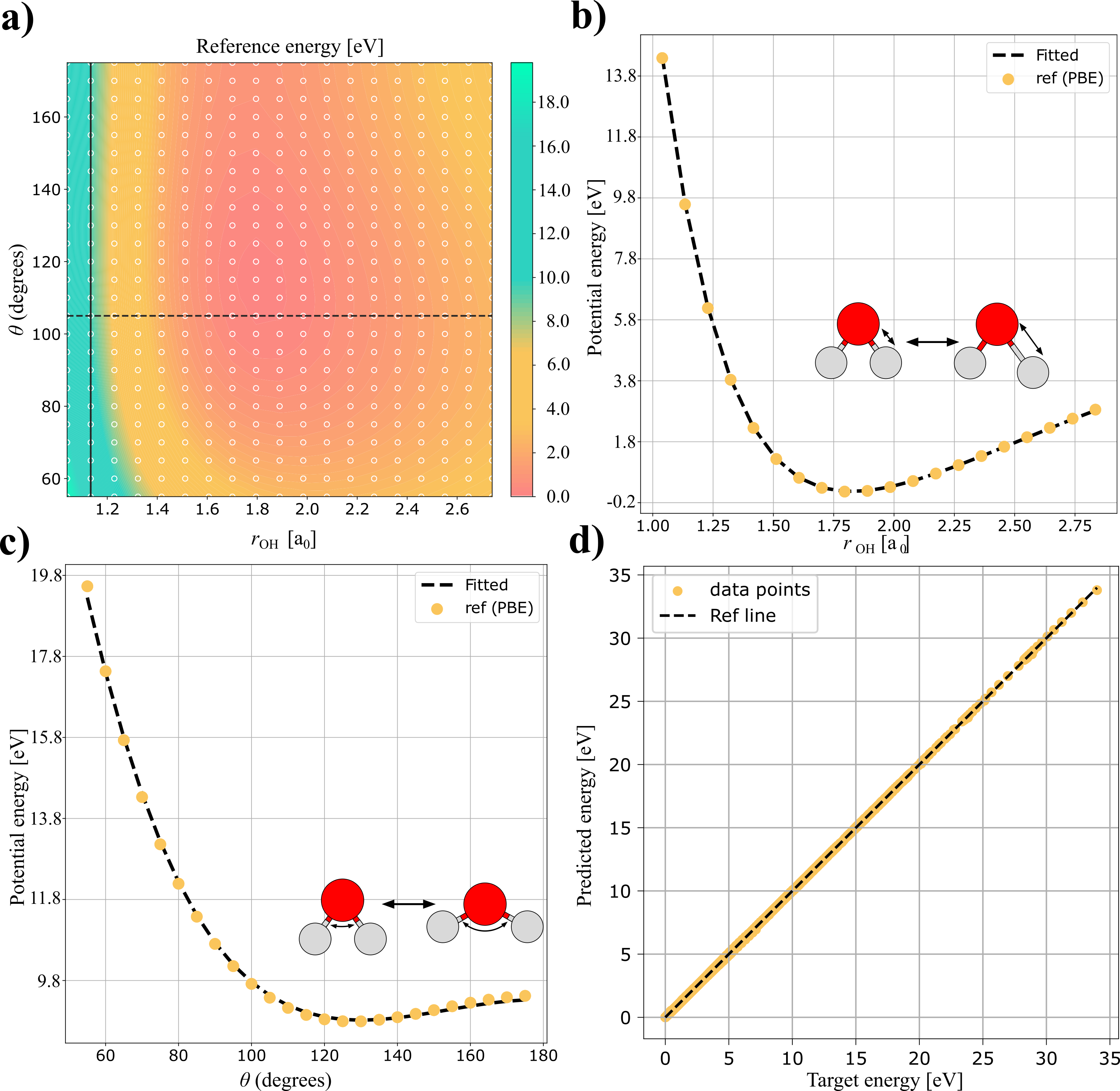} 
\caption{
\textbf{Validation of the fitted potential-energy surface (Partridge-Schwenke model)} for the H$_2$O-monomer using reference energies obtained from PBE calculations. (a) The two-dimensional energy landscape is shown as a function of the OH bond length $r_{\mathrm{OH}}$ and the HOH bond angle $\theta$. The color map represents the fitted reference energy, while the overlaid markers indicate the sampled training/reference configurations used in the fit. (b) One-dimensional cut of the potential energy along $r_{\mathrm{OH}}$ at fixed $\theta (=105^o)$, comparing the reference PBE energies with the fitted model. (c) One-dimensional cut of the potential energy along $\theta$ at fixed $r_{\mathrm{OH}}$ (=1.13 Bohr), and comparison with the reference data (yellow dots). (d) Parity plot of predicted versus target energies; the dashed line indicates perfect agreement. The error statistics of the fit has been presented in Table \ref{tab:energy_errors}}
\label{fig:PES}
\end{figure}


\subsection{Monomer electrostatics parameterization ($E_{mon}$)}
\label{sec: scme_monomer_energy}

\subsubsection{Monomer potential energy surface}
\label{subsec:PSEnergy}

The geometry-dependent monomer potential energy surface (PES) is fitted with a potential form closely 
resembling the Partridge-Schwenke PES~\cite{Partridge1997TheDO} resulting in the expression in equation \ref{eq:mon_energy} where $\{r_{\mr{OH}_i},r_\mathrm{HH},\theta_\mr{HOH}\} = G^i$.
\begin{align}
E_\mathrm{mon}&(\{r_{\mr{OH}_i},r_\mathrm{HH},\theta_\mr{HOH}\}) =E(\{r_{\mr{OH}_i}\})  + E(r_\mathrm{HH}) + E(\{r_\mr{OH_i},\theta_\mr{HOH}\})
\label{eq:mon_energy}
\end{align}
where the terms in equation \ref{eq:mon_energy} are provided in equations \ref{eq:Emon_OH}, \ref{eq:Emon_HH}, and \ref{eq:Emon_OHT}. 
\begin{equation}
 E(\{r_{\mr{OH}_i}\}) = \sum_i D\left(e^{-2\alpha(r_{\mr{OH}_i}-r_e)} - 2e^{-\alpha(r_{\mr{OH}_i}-r_e)}\right), r_{\mr{OH}_i} = |r_{\mr{H}_i}-r_\mr{O}|\label{eq:Emon_OH}
\end{equation}

\begin{equation}
 E(r_\mr{HH}) = A e^{-\beta r_\mr{HH}}, r_{\mr{HH}} = |r_{\mr{H}_2}-r_{\mr{H}_1}| \label{eq:Emon_HH}
\end{equation}

\begin{align}
 E(\{r_{\mr{OH}_i}\},\theta_{HOH}) =& c_{000} \nonumber + \prod_i e^{-\gamma\left[(r_{\rm{OH}_i}-r_e)^2 \right]}\times \nonumber \\ &\sum_{abc}c_{abc}r_{\rm{OH}_1}^ar_{\rm{OH}_2}^b(\cos(\theta_\mr{HOH})-\cos(\theta_e))^c \label{eq:Emon_OHT}
\end{align}

Here, $D, \alpha, A, \beta, \gamma$ and the $c_{abc}$ are fitted parameters (additional details in section 6, ESI). $r_e$ and $\theta_e$ are the bond lengths and angle of the relaxed water monomer. 
The power series is limited to order 5  such that $1\leq a+b+c\leq$5 and $a,b,c \leq$4. The fit results of equation \ref{eq:mon_energy} are presented in Figure \ref{fig:PES} and explained in section \ref{secsub:monomer_param}. 



\begin{figure}[!t]
\centering
\includegraphics[width=\linewidth]{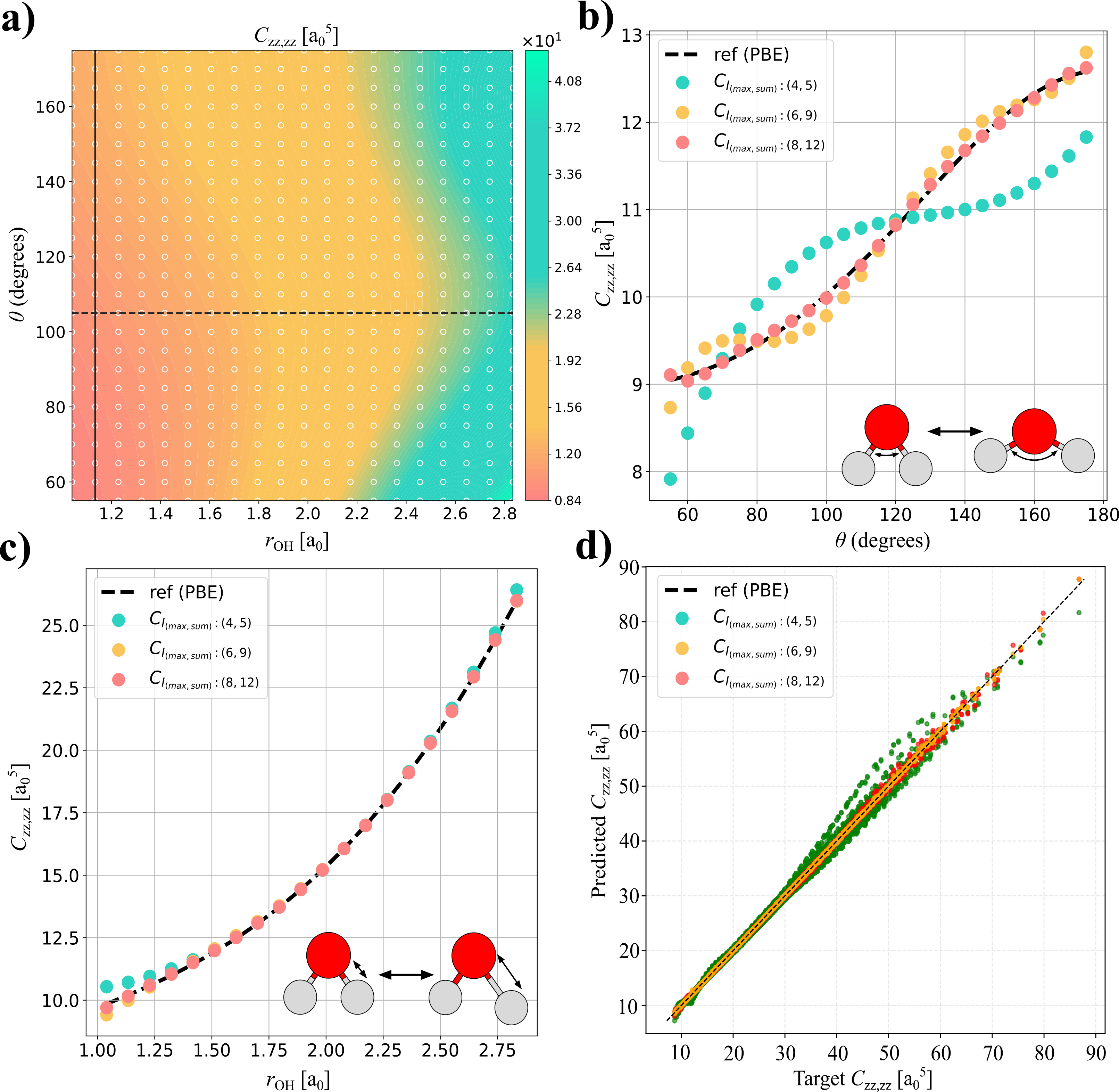} 
\caption{\textbf{Validation of the fitted quadrupole-quadrupole polarizability (here, $C_{zz,zz}$) surface (spectral-function model)} for the H$_2$O-monomer using reference $C_{zz,zz}$ tensor components obtained from CPOL calculations. (a) The two-dimensional $C_{zz,zz}$ heatmap is shown as a function of the OH bond length $r_{\mathrm{OH}}$ and the HOH bond angle $\theta$. The color map represents the reference $C_{zz,zz}$, while the overlaid markers indicate the sampled training/reference configurations used in the fit. (b) One-dimensional cut of the $C_{zz,zz}$ surface along $r_{\mathrm{OH}} (=105^o)$  at fixed $\theta$, comparing the reference $C_{zz,zz}$ values  (black dashed line) with the three fitted models. (c) One-dimensional cut of the potential energy along $\theta$ at fixed $r_{\mathrm{OH}}(=1.13 $ Bohr) , and comparison with the three fitted models. The errors for the fit presented in (b) and (c) is provided in Table \ref{tab:Czzzz_errors}. (d) Parity plot of predicted versus target values for the three models; the dashed line indicates perfect agreement. The error statistics for the fit are presented in Table \ref{tab:Czzzz_errors}}
\label{fig:CzzzzSpecFit}
\end{figure}

\begin{figure}[!t]
\centering
\includegraphics[width=\linewidth]{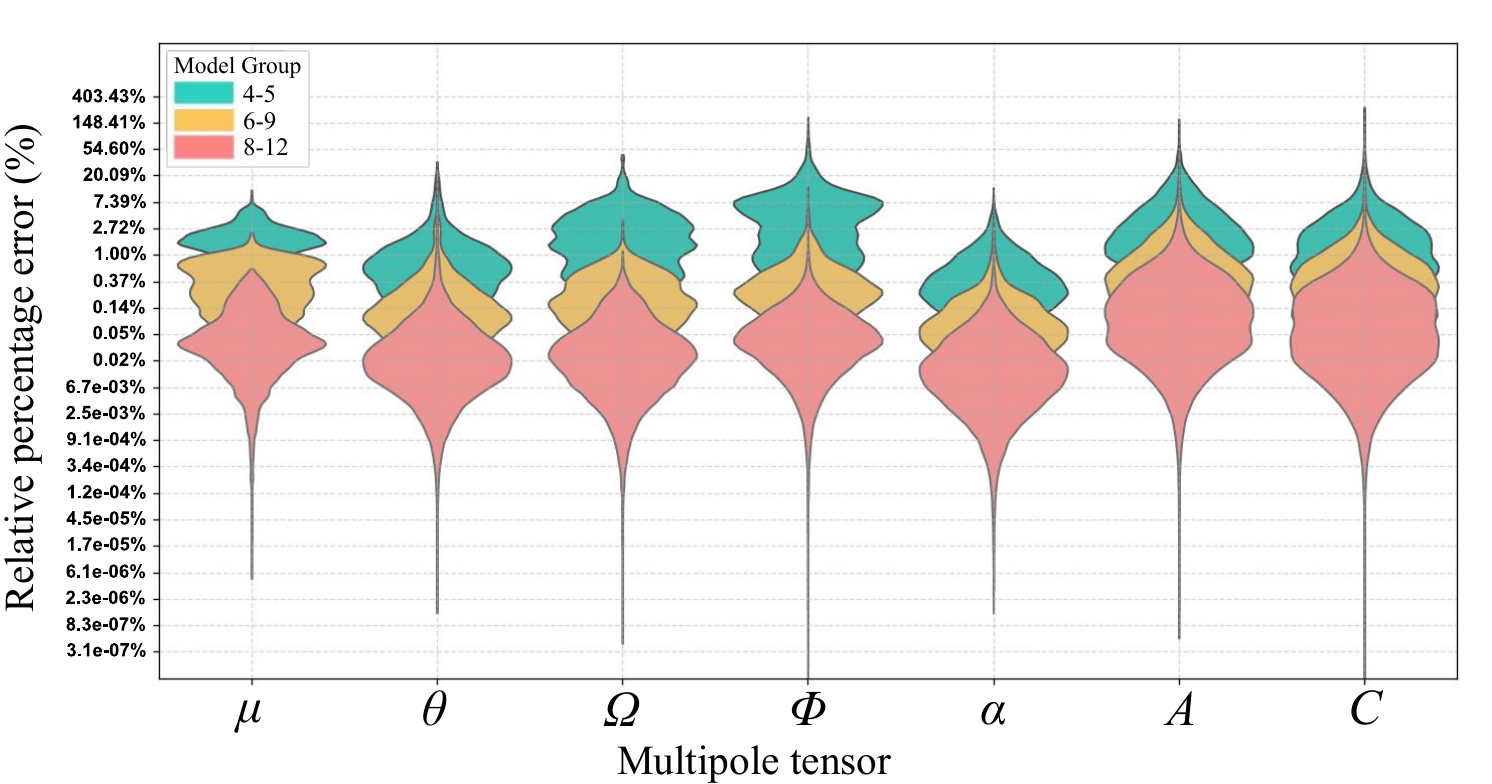} 
    \caption{Violin plots of the relative percentage error (log scale) for the seven multipole tensor components ($\mu$, $\theta$, $\Omega$, $\phi$, $\alpha$, $A$, $C$) across different model groups. The error distributions are shown for three model groupings based on polynomial complexity: 4–5 (teal), 6–9 (gold), and 8–12 (salmon). 
    }
    \label{fig:vioSpecFit}
\end{figure}


\begin{table*}[htbp]
\centering
\caption{\justifying Harmonic frequencies $\nu$ (cm$^{-1}$) and IR intensities $I$ (km\,mol$^{-1}$) of the water monomer from PBE (GPAW, grid spacing $0.18$\,\AA, corrected Hessian, see Section~S6 of the ESI) and from SCME (fitted monomer PES and dipole surface), at the respective relaxed geometries. $\Delta = \nu_\mathrm{SCME} - \nu_\mathrm{PBE}$.}
\label{tab:monomer_freq}
\begin{tabular}{lrrrrr}
\hline
 & \multicolumn{2}{c}{PBE} & \multicolumn{2}{c}{SCME} & \\
Mode & $\nu$ & $I$ & $\nu$ & $I$ & $\Delta$, cm$^{-1}$ (\%) \\
\hline
H--O--H bend      & 1592.1 & 68.1 & 1627.7 & 68.5 & $+35.6$ ($+2.2$) \\
Symmetric stretch & 3719.4 &  2.3 & 3714.1 &  2.0 & $-5.3$ ($-0.1$) \\
Antisymmetric stretch & 3821.4 & 51.3 & 3812.5 & 38.8 & $-8.9$ ($-0.2$) \\
\hline
\end{tabular}
\end{table*}

\subsubsection{Flexible permanent and polarizable moments}
\label{sec:flexmompol}

The dipole moment and polarizability surfaces (see Section~\ref{sec:datasets_and_fitting}) are evaluated using electronic structure calculations performed in \textsc{GPAW}~\cite{GPAW} combined with the \textsc{CPOL} package~\cite{nair2026cpolpointchargeperturbation}, which applies finite point-charge perturbations to extract response properties . The resulting property surfaces are mapped to monomer geometries using spectral expansions following the functional form of Loboda et al.~\cite{Loboda2016}:

\begin{equation}
\label{eq:spec_func}
M_{\alpha\beta\dots \eta}(\{r_{\mathrm{OH}_1}, r_{\mathrm{OH}_2}, \theta_{\mathrm{HOH}}\}) = m_{000,\alpha\beta\dots\eta} + \sum_{a,b,c} m_{abc,\alpha\beta\dots \eta} (\Delta s_1)^a (\Delta s_2)^b (\Delta s_3)^c
\end{equation}

\noindent where the symmetry-adapted coordinates $(\Delta s_1, \Delta s_2, \Delta s_3)$ are defined in terms of the internal bond displacement coordinates $\Delta r_{\mathrm{OH}_i}$ and angular displacement $\Delta \theta_{\mathrm{HOH}}$:

\begin{align}
\Delta r_{\mathrm{OH}_i} &= r_{\mathrm{OH}_i} - r_{ref} \quad (i = 1, 2) \label{eq:sf1}\\
\Delta s_1 &= \frac{\Delta r_{\mathrm{OH}_1} + \Delta r_{\mathrm{OH}_2}}{\sqrt{2}} \label{eq:sf2}\\
\Delta s_2 &= \frac{\Delta r_{\mathrm{OH}_1} - \Delta r_{\mathrm{OH}_2}}{\sqrt{2}} \label{eq:sf3}\\
\Delta s_3 &= \theta_{\mathrm{HOH}} - \theta_{ref} \label{eq:sf4}
\end{align}

Here, $r_{ref}$ and $\theta_{ref}$ represent the reference $\mathrm{OH}$ bond length and $\mathrm{HOH}$ bond angle corresponding to the relaxed geometry of the $\mathrm{H_2O}$ monomer optimized with the chosen exchange-correlation (XC) functional (e.g., PBE). Equations \ref{eq:sf1}-\ref{eq:sf4} are indicative of a symmetric triatomic system. Extension of the same to asymmetric triatomic/triatomic-like systems (Ex. HCN, HNO, CH$_3$OH (where -CH$_3$ is considered as a single unit, hence triatomic-like)) is presented in section S4 in the ESI. 


The expansion parameters $m_{abc,\alpha\beta\dots\eta}$ are determined by fitting the power series to the generated multipole moment surfaces (see section \ref{sec:data_gen}) using three distinct constraint sets on the polynomial indices $(a,b,c)$. These constraints are parameterized by the tuple ($C_{max}$, $C_{sum}$) such that:

\begin{equation}
0 \leq a + b + c \leq C_{sum}, \qquad a, b, c \leq C_{max}
\end{equation}

The constraints ($C_{max}$, $C_{sum}$) used in this work are, $(4,5)$, $(6,9)$ and $(8,12)$. Figures \ref{fig:vioSpecFit} and \ref{fig:CzzzzSpecFit} present the model fit comparisons across all components and a focused analysis of the $C_{zz,zz}$ component,  respectively (Details are in explained section \ref{secsub:monomer_param}).

\subsubsection{Local to global frame transformation}
\label{sssec:LtoG}

Since the moment and polarizability tensor mappings (via the spectral functions, see section \ref{sec:flexmompol}) are rotationally invariant, and CPOL \cite{nair2026cpolpointchargeperturbation} computes these tensors in the molecule's local coordinate frame (see Sections \ref{sec:data_gen}), the transformation of their components from the local frame to the global frame must be performed explicitly. All components are mapped with respect to the local frame of the H$_2$O molecule based on the bisector axis~\cite{EOJ2022}. The local frame of the \(i\)-th \ce{H2O} molecule is defined by the unit vectors
\(\mathbf{u}^{iC}\), where \(C \in \{X,Y,Z\}\) denotes the type of unit vector and
\(c\) denotes its Cartesian component.  Figure~\ref{fig:h2o_svg} illustrates the principal vectors that define the standard
orientation of the \ce{H2O} molecule. The $u^{iC}_c$ vectors are used to construct the rotation matrix as given in equation \ref{eq:rot_mat}.
\begin{equation}
    {\bf R}^i = \begin{bmatrix}
             u^{iX}_x & u^{iX}_y & u^{iX}_z \\
             u^{iY}_x & u^{iY}_y & u^{iY}_z \\
             u^{iZ}_x & u^{iZ}_y & u^{iZ}_z
            \end{bmatrix} \label{eq:rot_mat}
\end{equation}

Given the rotation matrix the flexible moment and polarizability matrices are 
rotated into the
global reference frame for each COM site $i$ using equation \ref{eq:mul_rot}.
\begin{equation}
    M^i_{\alpha\dots\eta}(\{r_{\mathrm{OH}_1}, r_{\mathrm{OH}_2}, \theta_{\mathrm{HOH}}\}) = R^i_{\kappa\alpha}\dots R^i_{\sigma\eta}M^{i'}_{\kappa\dots\sigma}(\{r_{\mathrm{OH}_1}, r_{\mathrm{OH}_2}, \theta_{\mathrm{HOH}}\})
    \label{eq:mul_rot}
\end{equation}
where the primed tensor $M^{i\prime}_{\kappa\dots\sigma}$ denotes the moment/polarizability components as computed by CPOL in the molecule's local frame (Section~\ref{sec:flexmompol}), prior to rotation.



\subsection{Non-electrostatic energy term}
\label{sec:non_elect_energy}

\subsubsection{Repulsion}
\label{sec:repulsion-theory}

A Born-Mayer-type potential is used \cite{BornMayer1932}, in which the pair-wise
repulsion is represented using equation \ref{eq:repulsion}.

\begin{equation}
E_{\mathrm{rep}}
=
\sum_{i=1}^{n}
\sum_{j<i}^{n}
A_{\mathrm{rep}}^{\alpha_i\alpha_j}\,
r_{ij}^{-k^{\alpha_i\alpha_j}}\,
e^{-h^{\alpha_i\alpha_j}r_{ij}},
\label{eq:repulsion}
\end{equation}

where the atom types are $\alpha_i,\alpha_j \in \{\mathrm{O},\mathrm{H}\}$. The non-electrostatic parameters $A_{\mathrm{rep}}^{\alpha\beta}$, $k^{\alpha\beta}$, $h^{\alpha\beta}$ are defined separately for each pair type $\alpha\beta \in
\{\mathrm{OO},\mathrm{OH},\mathrm{HH}\}$.  The SCME model containing the electrostatics, monomer and the repulsive energy terms was initially parameterized using the PBE energy dataset as described in section $\emph{Datasets and fitting}$  (see section \ref{sec:datasets_and_fitting}). The error in the SCME model energy prediction with respected to the DFT reference energy (using PBE), is corrected by using a difference learning approach utilizing an equivariant neural network (here, the mace-mp-0 class of foundation models is used).

\subsubsection{Equivariant graph neural-net (EGNN) correction}
\label{sec:egnn_correction}

The short-range energy correction is represented by an
equivariant neural network, i.e., an $\mathrm{E}(3)$-equivariant graph
neural network in which atoms are treated as nodes of a molecular graph
and edges connect pairs of atoms. One example of such an architecture is the Message
Passing Atomic Cluster Expansion (MACE) model \cite{MACE}. In this framework,
rotational and translational symmetries are built directly into the
network architecture through tensor-valued features that transform
according to irreducible representations of the three-dimensional
rotation group. Consequently, the predicted energies are invariant,
whereas the predicted forces transform equivariantly, under global
translations and rotations of the system.  In a MACE-like
implementation, information about the local chemical environment is
propagated along graph edges through equivariant message updates, while
higher-order correlations between neighbouring atoms are encoded using
learnable tensor-valued basis functions. This allows the model to
capture complex many-body effects, such as cooperative hydrogen bonding
and exchange-correlation contributions, using a compact and
data-efficient representation. Because the network operates on local
neighbourhoods and respects the underlying symmetry constraints, it
naturally extends to systems of different sizes and geometries without
requiring ad hoc descriptors or hand-crafted features (for example, a Lennard-Jones dispersion function).


In this work, an equivariant neural network (here, the mace-mp-0 class of models) serves as a flexible, short-range correction layered on top of the physically motivated polarizable force field (SCME), which handles electrostatics, induction and the short-range pairwise repulsion. SCME provides an explicit and transferable
description of permanent electrostatics and self-consistent induction, together with a pairwise repulsion; it contains no dispersion term (see the note on dispersion above),
while the neural network is tasked only with learning the residual
short-range interactions that are not captured by the long-range model. During inference, the total energy and total forces are decomposed additively according to Eqs.~\eqref{eq:SCME-MACE_energy} and~\eqref{eq:SCME-MACE_force}, respectively:

\begin{align}
E_{\text{total}} &= E_{\text{SCME}} +  E_{\text{MACE}} \label{eq:SCME-MACE_energy} \\
\mathbf{F}_{\text{total}} &= \mathbf{F}_{\text{SCME}} + \mathbf{F}_{\text{MACE}} \label{eq:SCME-MACE_force}
\end{align}
where $E_{\text{SCME}} = E_\mr{elst} + E_\mr{rep} + E_\mr{mon}$ is the SCME energy, i.e.\ equation~\ref{eq:scme_mace_full_eq} without $E_\mr{mace}$. Here $E_\mr{elst}$ captures the permanent electrostatic and self-consistent induction energy from static multipoles (up to hexadecapole) and anisotropic polarizabilities referenced to the molecular center of mass, $E_\mr{rep}$ is the short-range pairwise repulsion, and $E_\mr{mon}$ is the intramolecular energy. The reference data are intermolecular interaction energies,
\begin{equation}
 E^\mr{int}_\mr{DFT} = E^\mr{DFT}_{n} - \sum_{i=1}^{n} E^\mr{DFT}_{\mr{mon}}(G^i),
\label{eq:eint_dft}
\end{equation}
where $E^\mr{DFT}_{n}$ is the DFT energy of the $n$-molecule cluster and $E^\mr{DFT}_{\mr{mon}}(G^i)$ is the DFT energy of monomer $i$, isolated but held at its distorted geometry $G^i$ in the cluster. Accordingly, $E_{\text{MACE}}$ is trained as a delta-learning correction to the SCME interaction energy,
\begin{equation}
 E_{\text{MACE}} = E^\mr{int}_\mr{DFT} - \left(E_{\text{SCME}}-E_\mr{mon}\right) = E^\mr{int}_\mr{DFT} - \left(E_\mr{elst} + E_\mr{rep}\right),
\label{eq:delta_learning}
\end{equation}
The reference data are PBE-level interaction energies of (H$_2$O)$_n$ clusters ($n = 2$--$6$), and each training label is the total residual of equation~\ref{eq:delta_learning} for one cluster, so no monomer term enters the learned correction. At inference, however, $E_\mr{MACE}$ is evaluated on the whole system and is not constrained to vanish for an isolated molecule. We therefore checked its effect on the monomer: for an isolated water molecule, SCME-MACE-L reproduces the vibrational frequencies of the standalone PS-type PES to within 0.1\%, so the learned correction leaves the intramolecular surface essentially unchanged. The forces F$_\mathrm{SCME/MACE}$ are analytical derivatives of E$_\mathrm{SCME/MACE}$. This decomposition targets short-range exchange-repulsion, charge-penetration, and residual correlation effects not captured by SCME, while avoiding double-counting of long-range electrostatics and polarization. The resulting hybrid potential
retains the interpretability and transferability of SCME while achieving
near-first-principles accuracy for condensed-phase configurations
through the data-driven short-range correction.






\section{Dataset generation, fitting and inference}
\label{sec:datasets_and_fitting}



\noindent\subsection{Computational details}


All DFT calculations  such as monomer potential energy surfaces, water cluster intermolecular interaction energies, geometry optimization, IR spectra calculation, were performed using the grid-based projector augmented wave code~\cite{GPAW} (GPAW-v26.7.0) with the PBE exchange-correlation functional unless stated otherwise. Unless otherwise stated the GPAW calculations used a grid-spacing, density and energy convergence cutoff of 0.18~\AA, $10^{-8}$ [e$/a_0^5$], and $10^{-8}$ [e$V$] were used respectively. 
Latest release of the official GPAWs soft (non-norm conserving) PAW setups are used, where the $1s^2$ core electrons of the oxygen are frozen.

\noindent\textbf{Liquid water: radial distribution functions and self-diffusion.}
\label{subsec:liquid_rdf}
Bulk liquid water was simulated in the $NVT$ ensemble under three-dimensional
periodic boundary conditions. Initial velocities were drawn from a
Maxwell--Boltzmann distribution at $T = 300$~K, and the net centre-of-mass
momentum was removed. The temperature was controlled with a Langevin
thermostat (friction coefficient $\gamma = 0.01~\mathrm{fs}^{-1}$), and the
equations of motion were integrated with a time step of 0.5~fs.  Simulations
with SCME-MACE-L and MACE-M were run under the same conditions for
100~ps starting from a thermalized PBE trajectory, 
with frames saved at every step. The last 40ps were taken for analysis.

The oxygen--oxygen radial distribution function, $g_\mathrm{OO}(r)$, was
computed from these trajectories. Self-diffusion coefficients were obtained
from the mean-squared displacement (MSD) of the oxygen atoms over a window of
equal length, 14.3~ps, taken from the end of each trajectory: the last
1432 frames (10~fs apart) of the SCME-MACE-L trajectory and the last 73 frames
(200~fs apart) of the MACE-M and DFT trajectories.
Positions were unwrapped across the periodic boundaries using minimum-image displacements
between consecutive frames, and the drift of the oxygen centre of mass was removed. The MSD,
averaged over all oxygen atoms and time origins, was computed with an FFT
algorithm, and $D$ was obtained from a linear fit of
$\mathrm{MSD}(t) = 6Dt + c$ between 2 and 7~ps (up to half of the window length).
Within this window the local exponent
$\alpha = \mathrm{d}\ln\mathrm{MSD}/\mathrm{d}\ln t$ is still below 1
($0.47$, $0.61$ and $0.34$ for DFT, SCME-MACE-L and MACE-M), partly because of the
cage contribution $c$, so the fitted values are effective short-time diffusion
coefficients, suitable for comparing the three methods rather than converged
long-time values. Fits to the two halves of each window differ by up to
$0.05\times10^{-9}\,\mathrm{m^2\,s^{-1}}$, which we take as the statistical uncertainty.
No finite-size (Yeh--Hummer) correction was applied.

\noindent\textbf{Energy-volume curves: }
To assess the thermodynamic stability and equation of state of the ice structures, energy-volume curves were constructed by applying isotropic volume expansions and compressions within a range of $\pm 1.5\%$ relative to the equilibrium volume. For each strained configuration, static single-point density functional theory (DFT) calculations were performed using GPAW with a grid spacing of $h = 0.18$ \AA and the PBE exchange-correlation functional. Electronic iterations were converged using the Davidson eigensolver, with tolerance thresholds set to $10^{-6}$~eV for both total density and eigenstates. The interaction energy per unit cell ($E_{\mathrm{interaction}}$) as a function of cell volume $V$ was evaluated according to:
\begin{equation}
    E_{\mathrm{interaction}}(V) = E_{\mathrm{ice}}(V) - 96 \times E_{\mathrm{monomer}}
\end{equation}
where $E_{\mathrm{ice}}(V)$ is the total potential energy of the 96-molecule ice supercell at volume $V$, and $E_{\mathrm{monomer}}$ denotes the DFT energy of an isolated, fully relaxed ground-state water monomer computed using the same electronic structure parameterization.


\subsection{Dataset generation}
\label{sec:data_gen}
\noindent\subsubsection{Monomer dataset} To generate the energy and multipole tensor surfaces for different monomer configurations, the OH bond lengths ($r_{\mathrm{OH}}$) were varied systematically from 0.55~\AA{} ($\approx 1.04\,a_0$) to 1.55~\AA{} ($\approx 2.93\,a_0$) in steps of 0.05~\AA{} ($\approx 0.094\,a_0$). Simultaneously, the $\theta_{HOH}$ angle was varied from $55^o$ to $175^o$ in increments of $5^o$, resulting in a total of 9600 different molecular geometries. This represents the coarse grid of point used as a dataset for finding the optimal spectral function (given in equation \ref{eq:spec_func}). For fitting the energy surface (equation~\ref{eq:mon_energy}), an additional fine grid surrounding the minimum-energy configuration was created, in which both OH bond lengths were varied from $r^0_{\mathrm{OH}} - 0.1$~\AA{} ($\approx 0.189\,a_0$) to $r^0_{\mathrm{OH}} + 0.1$~\AA{} in steps of 0.02~\AA{} ($\approx 0.038\,a_0$), and the angle was varied from $\theta^0_{\mathrm{HOH}} - 0.1^\circ$ to $\theta^0_{\mathrm{HOH}} + 0.1^\circ$ in steps of $0.02^\circ$. This yields 11 values for each coordinate and hence $11^3 = 1331$ additional configurations. This is done to improve the fit near the minimum energy configurations. The optimized values of the OH bond length ($r^0_{\mathrm{OH}}$) and the HOH angle ($\theta^0_{\mathrm{HOH}}$) were obtained using the BFGS algorithm with a maximum-force tolerance of 0.001~eV/\AA{} ($\approx 1.94\times10^{-5}\,E_\mathrm{h}/a_0$). With the PBE exchange--correlation functional, the optimized values are $r^0_{\mathrm{OH}} = 0.971$~\AA{} ($\approx 1.835\,a_0$) and $\theta^0_{\mathrm{HOH}} = 104.14^\circ$. The molecular orientation is then fixed as given in figure \ref{fig:h2o_svg}.  The PES and spectral function plots (reference data and the fits associated with it) is presented in Figure \ref{fig:PES} and Figure \ref{fig:CzzzzSpecFit} respectively and is detailed in section \ref{subsec:PSEnergy} and \ref{sec:flexmompol}.

\noindent\subsubsection{Intermolecular energy dataset}The training data for fitting the SCME-model and MACE-based correction were generated from GPAW simulations of water clusters ranging from dimers to hexamers. The dataset comprises of 28\,000 configurations \cite{h2o_dataset_anoop}. The dimer
configurations were taken from scans of the dimer potential energy surface,
and the trimer configurations from the MB-pol trimer training set. The
tetramer, pentamer and hexamer configurations were sampled from NVT molecular
dynamics simulations of the respective clusters, using the same simulation
parameters as for the liquid (Section~\ref{subsec:liquid_rdf}). 

For each configuration, the reference DFT interaction energy ($E^\mr{int}_\mr{DFT}$) was calculated by subtracting the monomer energies (distorted) for each cluster from the total energy of the cluster, as defined in equation~\ref{eq:eint_dft}.
The SCME water potential without the $E_{mace}$ component and without the monomer term, i.e.\ the SCME interaction energy $E_\mr{elst} + E_\mr{rep}$, was fitted to the full dataset of 28\,000 configurations. The fitting resulting in finding the optimal parameters for each component: 
\begin{enumerate}
    \item For $E_{elst}$ : The optimal electrostatic damping parameter ($\tau_e$) was obtained. 
    \item Fo $E_{rep} $: The optimal non-electrostatic parameters $A_{\mathrm{rep}}^{\alpha\beta}$, $k^{\alpha\beta}$, $h^{\alpha\beta}$ were obtained
\end{enumerate}

\noindent The multipoles in the $E_{elst}$ term were parameterized using the spectral functions (Equation \ref{eq:spec_func}). For the fitting procedure (using the chemfit package \cite{chemfit}) the loss, based on the per-atom error, was calculated as given in equation \ref{eq:e_loss}.

\begin{equation}
\mathcal{L} = \sum_{\mathrm{conf}}^{N_\mathrm{conf}} \left[ \frac{E^\mr{int}_\mr{DFT}-(E_{rep} + E_{elst})}{N_{\mathrm{atoms}}} \right]^2
\label{eq:e_loss}
\end{equation}

\noindent \subsection{$\Delta$-learning approach using equivariant neural
networks} To account for short-range many-body quantum
effects that are not captured by the SCME interaction energy ($E_\mr{elst}$ and $E_\mr{rep}$), a machine-learned correction $\Delta
E_{mace}(G^i)$ represented by an $\mathrm{E}(3)$-equivariant MACE
neural network (here, mace-mp-0 foundation model) is used. 

\subsubsection{$\Delta$-learning dataset}
For each configuration $\mathbf{G}$ in the
reference dataset, containing the same 28\,000 configurations as in the preceding section, the residual is calculated as given in equation \ref{eq:delta_learning}, i.e.\ as the total residual interaction energy of each cluster.
The network is fine-tuned by taking the residual energies for each configuration as the reference data.  For the training dataset we employ three disjoint extended-XYZ
files (80\%/10\%/10\% data split) containing residual labels (\code{energy=<value>} in the comment line): \texttt{train.xyz} is used to
optimise the network parameters, \texttt{val.xyz} is used for
on-the-fly validation and early stopping, and \texttt{test.xyz}
provides an independent benchmark of the final model.

\subsubsection{Model details}

\begin{figure}[!t]
\centering
\includegraphics[width=\linewidth]{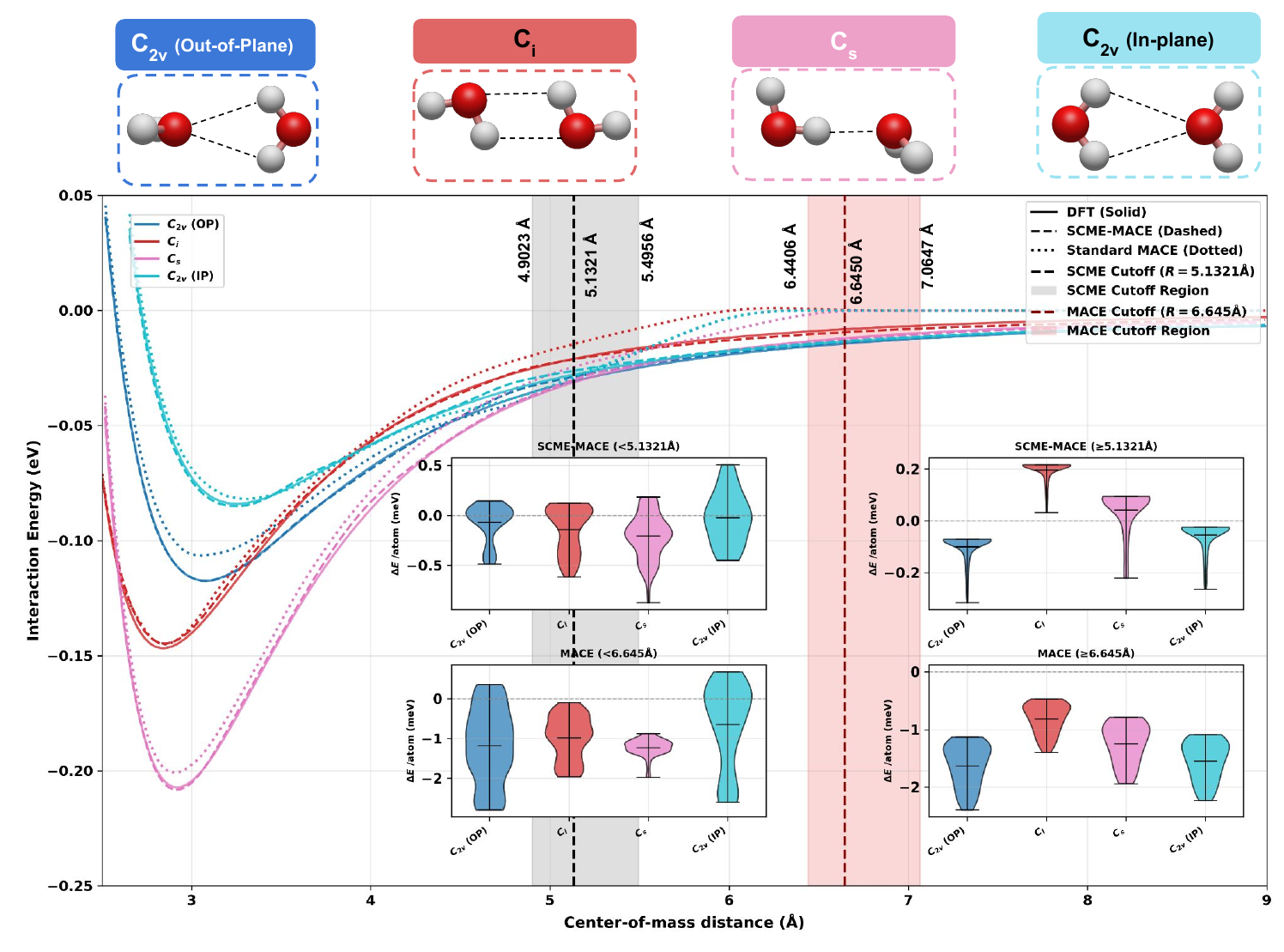}
\caption{\textbf{Interaction energy and error distribution for four H$_2$O dimer
  configurations.}
  \textbf{(Top)} Structures of the $C_{2v}$ (out-of-plane, OP), $C_i$, $C_s$ and
  $C_{2v}$ (in-plane, IP) dimers; dashed lines indicate the intermolecular contacts.
  \textbf{(Main)} Interaction energy as a function of centre-of-mass (COM) distance
  for each configuration (colour-coded as in the top row), computed with DFT (solid
  lines), SCME-MACE-L (dashed lines) and standard MACE-M (dotted lines).
  Shaded bands mark the cutoff transition region of each model, expressed as a COM
  distance (see Section~S3 of the ESI): 4.90--5.50\,\AA{} for SCME-MACE-L
  (grey) and 6.44--7.06\,\AA{} for MACE-M (light red).
  Vertical dashed lines mark the COM distance corresponding to each model's cutoff,
  5.13\,\AA{} for SCME-MACE-L (black) and 6.65\,\AA{} for MACE-M (dark red).
  \textbf{(Insets)} Distributions of the per-atom energy error,
  $\Delta E = (E_\text{DFT} - E_\text{model})/6$ (meV\,atom$^{-1}$), for each
  configuration over the points shown in the main panel, for SCME-MACE-L (top row)
  and MACE-M (bottom row), split at each model's own cutoff distance (left: below;
  right: at or beyond). Negative values indicate underbinding relative to DFT.
  Horizontal bars indicate the mean and extrema.}
\label{fig:water_dimer_energies}
\end{figure}

Rather than initializing with random weights, the publicly available mace-mp-0 foundation models were selected as the starting point. All model parameters were subsequently fine-tuned on our residual dataset, evaluating small, medium, and large architectures. This strategy leverages the chemically broad prior
encoded in the foundation model while allowing the network to
specialise to the specific short-range correlations missing from
SCME. The optimisation is carried out with a  learning rate of
$10^{-3}$ and batch sizes of 64 (training) and 32 (validation),
over a maximum of 500 epochs with an early-stopping patience of 50
validation evaluations to avoid overfitting. To improve robustness
and generalization of the resulting potential we employ stochastic
weight averaging, activated in the later stages of training, and
maintain an exponential moving average of the network parameters
with decay factor $0.99$. The atomic reference energies $E_0(Z)$ are
re-estimated on our dataset, which reduces initial systematic offsets in
the residual targets, and we use an adaptive optimiser with
gradient clipping to ensure numerically stable updates. Details of the models are given in Table S3. The derivation of the
centre-of-mass cutoffs shown in Figure~\ref{fig:water_dimer_energies} is
described in Section S3, and the resulting values are listed in
Table S2.

\section{Results and discussion}

\subsection{Monomer parameterization}
\label{secsub:monomer_param}

To rigorously evaluate the accuracy and transferability of the monomer parameterizations for energy (using Partridge--Schwenke, see section~\ref{subsec:PSEnergy}) and multipoles (using spectral functions, see section~\ref{sec:flexmompol}), we analysed the comparison plots (figures~\ref{fig:PES} and \ref{fig:CzzzzSpecFit}), the error statistics (tables~\ref{tab:energy_errors} and \ref{tab:Czzzz_errors}) and the error distributions (figure~\ref{fig:vioSpecFit}).

The fitted monomer PES (figure~\ref{fig:PES}), constructed using the
Partridge--Schwenke functional form, reproduces the reference DFT energies
(figure~\ref{fig:PES}(a)) closely across the configuration space spanned by the
two O--H bond lengths ($r_{\mathrm{OH}}$, figure~\ref{fig:PES}(b)) and the H--O--H
bond angle ($\theta$, figure~\ref{fig:PES}(c)). The one-dimensional cross-sections
along $r_{\mathrm{OH}}$ and $\theta$ overlap almost perfectly with the reference
points, with root-mean-square errors (RMSEs) of $4.78\times10^{-3}$~eV and
$6.86\times10^{-3}$~eV, respectively (table~\ref{tab:energy_errors}). Over all
configurations, the energy parity plot ($0$--$35$~eV, figure~\ref{fig:PES}(d))
lies tightly along the ideal $y = x$ line, with an RMSE of $6.73\times10^{-3}$~eV,
a maximum absolute error of $0.059$~eV and $R^2 = 0.999998$.

\begin{table}[htbp]
\centering
\caption{Error statistics of the fitted PBE monomer energy surface
(equation~\ref{eq:mon_energy}) with respect to the reference PBE energies, for the two
one-dimensional cuts and for all configurations. Errors $\varepsilon$ are defined as predicted
minus reference and are given in eV; $R^2$ is the coefficient of determination.}
\label{tab:energy_errors}
\footnotesize
\renewcommand{\arraystretch}{1.3}
\begin{tabularx}{\textwidth}{|>{\raggedright\arraybackslash\hsize=1.6\hsize}X|*{4}{>{\centering\arraybackslash\hsize=0.85\hsize}X|}}
\hline
Subset & min $|\varepsilon|$ & max $|\varepsilon|$ & RMSE & $R^2$ \\
\hline
\begin{tabular}[c]{@{}l@{}}Cut along $r_{\mathrm{OH}}$\\ {\scriptsize $r_{\mathrm{OH}} = 1.04\,a_0$, $\theta = 105.0^\circ$}\end{tabular}
 & $5.63\times10^{-5}$ & $1.28\times10^{-2}$ & $4.78\times10^{-3}$ & 0.999998 \\
\hline
\begin{tabular}[c]{@{}l@{}}Cut along $\theta$\\ {\scriptsize $r_{\mathrm{OH}} = 1.04\,a_0$ and $1.13\,a_0$}\end{tabular}
 & $1.77\times10^{-4}$ & $1.58\times10^{-2}$ & $6.86\times10^{-3}$ & 0.999978 \\
\hline
All configurations
 & $4.67\times10^{-7}$ & $5.90\times10^{-2}$ & $6.73\times10^{-3}$ & 0.999998 \\
\hline
\end{tabularx}
\end{table}

In contrast, the representation of polarizability response properties ($C_{zz,zz}$, figure~\ref{fig:CzzzzSpecFit}) depends strongly on the order of the spectral-function expansion, $(l_{\max}, l_{\mathrm{sum}})$. The low-order model $(4,5)$ (teal) shows pronounced systematic deviations along the angular coordinate $\theta$ because it fails to capture the non-linear inflection points (figure~\ref{fig:CzzzzSpecFit}(b)); along this cut it reaches an RMSE of $0.66\,a_0^5$ and only $R^2 = 0.71$ (table~\ref{tab:Czzzz_errors}). The intermediate $(6,9)$ (gold) and high-order $(8,12)$ (salmon) models progressively resolve these features, reducing the RMSE along $\theta$ to $0.17\,a_0^5$ ($R^2 = 0.980$) and $0.041\,a_0^5$ ($R^2 = 0.999$), respectively. The same trend holds over all configurations, where the RMSE decreases from $0.74$ to $0.18$ to $0.068\,a_0^5$, so that the $(8,12)$ parameter set closely follows the reference across the entire target domain ($10$--$90\,a_0^5$, figure~\ref{fig:CzzzzSpecFit}(d)).

\begin{table}[htbp]
\centering
\caption{\justifying Error statistics of the fitted quadrupole--quadrupole polarizability $C_{zz,zz}$ (spectral-function model) relative to the reference PBE (CPOL) values
along the one-dimensional cuts and for all configurations of Fig.~\ref{fig:CzzzzSpecFit}.
Errors are defined as predicted minus reference and are given in $a_0^{5}$;
$R^2$ is the coefficient of determination.}
\label{tab:Czzzz_errors}
\footnotesize
\renewcommand{\arraystretch}{1.25}
\begin{tabularx}{\textwidth}{|>{\centering\arraybackslash}X|>{\centering\arraybackslash}X|>{\centering\arraybackslash}X|>{\centering\arraybackslash}X|>{\centering\arraybackslash}X|}
\hline
\multicolumn{5}{|l|}{\textbf{Slice along $\theta$} (Fig.~\ref{fig:CzzzzSpecFit}b): $r_{\mathrm{OH}} = 1.04\,a_0$ and $1.13\,a_0$} \\
\hline
$C_{l_{\max,\mathrm{sum}}}$ & min $|\varepsilon|$ & max $|\varepsilon|$ & RMSE & $R^2$ \\
\hline
$(4,\,5)$  & $4.973325\times10^{-2}$ & $1.132702$             & $6.569942\times10^{-1}$ & 0.705891 \\
\hline
$(6,\,9)$  & $3.793390\times10^{-3}$ & $3.146625\times10^{-1}$ & $1.703143\times10^{-1}$ & 0.980235 \\
\hline
$(8,\,12)$ & $3.155595\times10^{-3}$ & $6.092480\times10^{-2}$ & $4.113604\times10^{-2}$ & 0.998847 \\
\hline
\multicolumn{5}{|l|}{\textbf{Slice along $r_{\mathrm{OH}}$} (Fig.~\ref{fig:CzzzzSpecFit}c): $\theta = 105.0^\circ$, other bond fixed at $r_{\mathrm{OH}} = 1.04\,a_0$} \\
\hline
$C_{l_{\max,\mathrm{sum}}}$ & min $|\varepsilon|$ & max $|\varepsilon|$ & RMSE & $R^2$ \\
\hline
$(4,\,5)$  & $1.754065\times10^{-4}$ & $6.865869\times10^{-1}$ & $2.548616\times10^{-1}$ & 0.997265 \\
\hline
$(6,\,9)$  & $6.740759\times10^{-4}$ & $4.346521\times10^{-1}$ & $1.198697\times10^{-1}$ & 0.999395 \\
\hline
$(8,\,12)$ & $4.096810\times10^{-4}$ & $1.539684\times10^{-1}$ & $4.363759\times10^{-2}$ & 0.999920 \\
\hline
\multicolumn{5}{|l|}{\textbf{All configurations} (Fig.~\ref{fig:CzzzzSpecFit}d)} \\
\hline
$C_{l_{\max,\mathrm{sum}}}$ & min $|\varepsilon|$ & max $|\varepsilon|$ & RMSE & $R^2$ \\
\hline
$(4,\,5)$  & $1.849487\times10^{-5}$ & $6.610114$             & $7.423392\times10^{-1}$ & 0.994471 \\
\hline
$(6,\,9)$  & $4.461761\times10^{-7}$ & $2.100681$             & $1.753760\times10^{-1}$ & 0.999691 \\
\hline
$(8,\,12)$ & $2.514191\times10^{-7}$ & $1.008229$             & $6.819670\times10^{-2}$ & 0.999953 \\
\hline
\end{tabularx}
\end{table}

This trend is further corroborated by the log-scale violin plots of relative percentage errors across all seven multipole tensors (figure~\ref{fig:vioSpecFit}). Increasing the expansion order systematically lowers the median relative errors by several orders of magnitude, from typical low-order errors exceeding $10$--$100\%$ to well below $1\%$ for the high-order group, while tightly compressing the spread of the error distribution. Together, these results establish an accurate and balanced parameterization of both the monomer electrostatics and the response properties. The electrostatic term (equation~\ref{eq:scme_elst}) of the SCME-MACE model is parameterized using the PES (equation~\ref{eq:mon_energy}) and the spectral functions (equation~\ref{eq:spec_func}). 

\subsection{Small clusters}

To test the accuracy and transferability of the MACE correction to the SCME model (refered to as SCME-MACE-L), it is systematically bench-marked across a hierarchy of water systems. This allows us to isolate how local structural cutoffs and explicit long-range electrostatics impact energy and property surfaces from small molecular scales to extended structures. The following sections evaluate these models across isolated cluster systems (dimers, intermediate trimers, and larger cluster aggregates), concluding with an analysis of their vibrational spectra and dielectric properties. Since the MACE-MP-0 class of models has three variants (small, medium, and large), to select the appropriate models to benchmark against DFT data, each variant was trained on three datasets: (1) \textbf{full dataset}: containing $27,749$ datapoints with a repulsive (positive energy) region spanning from a minimum energy of $-0.1135~\text{eV}$ up to a maximum of $3.9703~\text{eV}$ (mean of $-0.0149~\text{eV}$), (2) \textbf{200 meV dataset}: containing $27,438$ datapoints where all datapoints with energy per atom greater than $0.1999~\text{eV}$ above the minimum were excluded, and (3) a \textbf{30 meV dataset}: containing $22,422$ datapoints where all datapoints with energy per atom greater than $0.0300~\text{eV}$ above the minimum were excluded. The distribution of datapoints in the provided energy ranges of all three systems is given in Figure S1 in the ESI. The models (small, medium and large, with and without SCME component) were tested on the test-set obtained from the full dataset, where the F1 score (calculated using an error threshold of $1~\text{meV}$ on the full-dataset, see section S2 \emph{"F1 score calculation"} in ESI) was used to determine the best model. Based on the results presented in Table S1, ESI, SCME + l-mace (refered as SCME-MACE-L) is selected as the optimal classification model for the 200 meV dataset. Specifically, SCME-MACE-L achieves a superior F1 score of 0.9738, outperforming MACE-M (from the class of pure MACE models), which records an F1 score of 0.9301. 

\noindent\subsubsection{Dimer systems}

To evaluate the short- and long-range behaviour of the SCME-MACE-L model, we computed
the interaction-energy profiles of four water-dimer configurations, $C_{2v}$
(out-of-plane, OP), $C_i$, $C_s$ and $C_{2v}$ (in-plane, IP), as a function of the
centre-of-mass (COM) separation using DFT, SCME-MACE-L and the baseline MACE-M model
(Fig.~\ref{fig:water_dimer_energies}). Each model's cutoff is expressed as a COM
distance (see Section S3 of the ESI): $5.13~\text{\AA}$ for SCME-MACE-L
(mace-mp0-large based), with a transition region of $4.90$--$5.50~\text{\AA}$
(grey band), and $6.65~\text{\AA}$ for MACE-M (mace-mp0-medium), with a transition
region of $6.44$--$7.06~\text{\AA}$ (light-red band). The insets show, for each
configuration, the distribution of the per-atom error, $\Delta E/\text{atom}$, below
and beyond each model's own cutoff.

Near the potential minima (${\sim}2.9$--$3.3~\text{\AA}$), SCME-MACE-L is nearly
indistinguishable from DFT for all four configurations and reproduces the DFT
ordering of binding strengths ($C_s > C_i > C_{2v}\text{-OP} > C_{2v}\text{-IP}$).
MACE-M recovers the same ordering but underbinds, most visibly for $C_{2v}$-OP
(by ${\sim}10~\text{meV}$) and $C_s$ (by ${\sim}8~\text{meV}$). The difference
between the two models becomes more pronounced at longer range. Because MACE-M is
strictly local, its interaction energies decay to zero (and for $C_i$ slightly
overshoot it) on approaching the cutoff and remain flat beyond it, even though the
DFT interaction energies are still about $-8$ to $-12~\text{meV}$ at
$7~\text{\AA}$. Consequently, MACE-M shows broad error distributions below its
cutoff (${\approx}-2.8$ to $+0.7~\text{meV/atom}$) and a systematic underbinding of
${\approx}-0.5$ to $-2.4~\text{meV/atom}$ beyond it, largest for the two $C_{2v}$
configurations. SCME-MACE-L, in contrast, continues to capture the long-range
attraction through the explicit SCME multipole electrostatics and induction, so its
energy curves pass smoothly through the cutoff region and follow the DFT tails for
all four configurations. Its errors remain within ${\approx}-0.9$ to
$+0.5~\text{meV/atom}$ below the cutoff and within ${\approx}-0.3$ to
$+0.2~\text{meV/atom}$ beyond it, despite a machine-learning cutoff
${\sim}1.5~\text{\AA}$ shorter than that of MACE-M. Over the range shown, the
residual long-range error of SCME-MACE-L is therefore roughly an order of magnitude
smaller than that of MACE-M and changes sign with configuration (slight underbinding
for the $C_{2v}$ geometries, slight overbinding for $C_i$), rather than reflecting a
truncation artefact.



\subsubsection{Trimer systems}

\begin{figure}[!t]
\centering
\includegraphics[width=\linewidth]{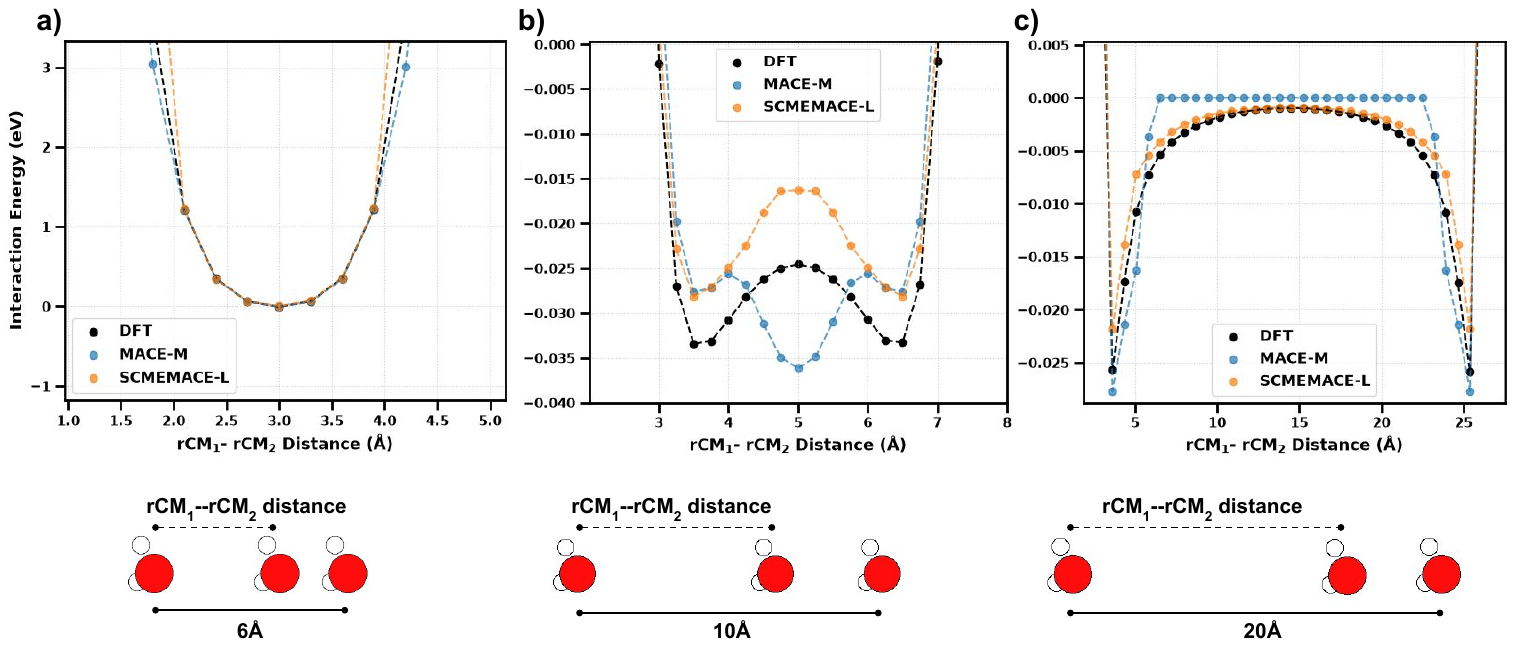} 
\caption{\textbf{Interaction energy profiles for the water trimer system:} Comparison of interaction energies ($E_{\text{interaction}}$ in eV) calculated using reference DFT (black), standard MACE-M (blue), and SCME-MACE-L (orange) as a function of the center-of-mass distance between the first two water molecules ($r\mathrm{CM}_{1}$--$r\mathrm{CM}_2$ distance in \AA) across three distinct spacings between the first and third molecule: \textbf{(a)} 6~\AA, \textbf{(b)} 10~\AA, and \textbf{(c)} 20~\AA. Schematic representations below each plot display the corresponding trimer geometric configurations and overall span distances. Scatter points denote single-point evaluation data, while dashed lines are provided as visual guides.}
  \label{fig:water_trimer_curve}
\end{figure}

To evaluate the physical consistency of the potential energy surface across extended spatial regimes, interaction energy profiles for the water trimer systems were calculated. This analysis was conducted to examine how the potential energy surface (PES) changes for molecular configurations within the nearest-neighbor cutoff radius. The center-of-mass of the first and third molecules ($\textrm{rCM}_1$,$\textrm{rCM}_3$) was fixed at three distinct separations: 6\,\text{\AA} (where all atoms lie within the first cutoff radius), 10\,\text{\AA} (where all atoms are reachable within two cutoff radii), and 20\,\text{\AA} (where at least one monomer remains outside the bounds of the cutoff radii); and the PES is calculated (using SCME-MACE-L and MACE-M) as a result of moving the COM of the second molecule ($\textrm{rCM}_2$) between $\textrm{rCM}_1$ and $\textrm{rCM}_3$ in a straight line and bench-marked against reference density functional theory (DFT) calculations (Fig.~\ref{fig:water_trimer_curve}). At a compact configuration of 6~\AA\ (Fig.~\ref{fig:water_trimer_curve}a), both  MACE-M and SCME-MACE-L models exhibit excellent quantitative agreement with the reference DFT profile, accurately capturing the short-range repulsive wall and the potential minimum. However, as the spatial separation expands to intermediate (10~\AA, Fig.~\ref{fig:water_trimer_curve}b) and long-range scales (20~\AA, Fig.~\ref{fig:water_trimer_curve}c), MACE-M displays non-physical energy plateaus and fails to capture the true energy decay due to the finite local cutoff radius inherent to its architecture (Figure \ref{fig:water_trimer_curve}b). In contrast, SCME-MACE-L effectively recovers the long-range electrostatics, maintaining continuous energy variations and closely matching the qualitative trend and magnitude of the reference DFT calculations across all extended separations.

\subsubsection{Cluster systems}

\begin{figure}
    \centering
    \includegraphics[width=1\linewidth]{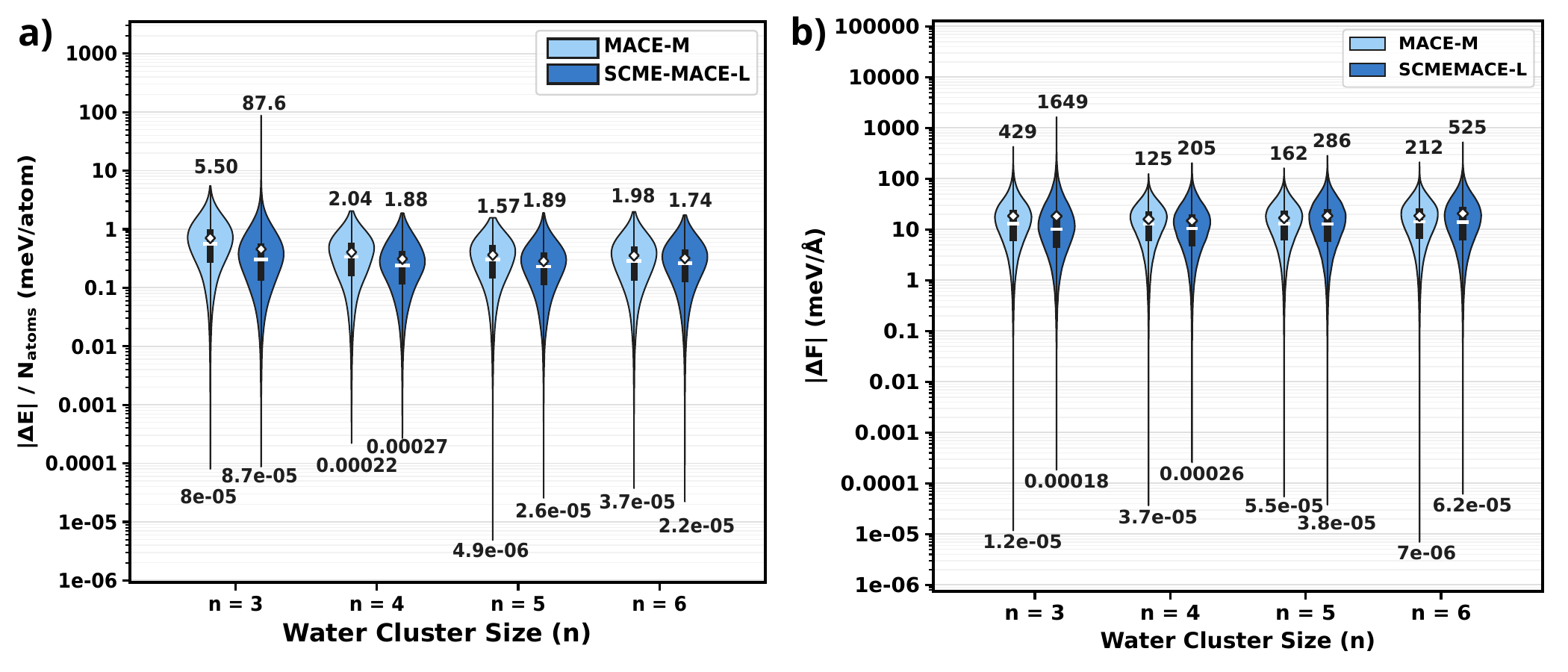}
    \caption{\textbf{Energy and force errors of MACE-M and SCME-MACE-L for water
clusters $(\mathrm{H}_2\mathrm{O})_n$, $n = 3$--$6$.} (a) Absolute
interaction-energy error per atom, $|\Delta E|/N_\mathrm{atoms}$
(meV/atom), with one value per configuration. (b) Absolute force-component
error, $|\Delta F| = |F_\mathrm{model} - F_\mathrm{DFT}|$ (meV/\AA), pooling
the $x$, $y$ and $z$ components of all H and O atoms over all configurations
of a given cluster size. Both panels use a logarithmic scale, with MACE-M in
light blue (left) and SCME-MACE-L in dark blue (right). The violin shapes show
the error distributions, the thin vertical line spans the minimum to maximum
error, the thick bar marks the interquartile range, the white tick the median
and the white diamond the mean (MAE). The numbers above and below each violin
give the maximum and minimum error, respectively. For both quantities the bulk
of the two distributions is similar, while SCME-MACE-L shows larger maximum
errors, most notably for the trimer, which arise from a small number of
outlying configurations.}
    \label{fig:energy_and_forces}
\end{figure}

\textbf{Energy calculations:} To assess the size dependence of the residual
energy errors, we evaluated both models on water clusters with $n = 3$--$6$
molecules and analysed the absolute interaction-energy error per atom,
$|\Delta E|/N_\mathrm{atoms}$, relative to the DFT reference.
Figure~\ref{fig:energy_and_forces}(a) shows the resulting distributions for
MACE-M and SCME-MACE-L on a logarithmic scale, and the corresponding
statistics are listed in Table~S4. Both models give small errors throughout:
the MAE is at most 0.71~meV/atom, and the median at most 0.56~meV/atom.
SCME-MACE-L, however, achieves a lower MAE and a lower median than MACE-M at
every cluster size, with non-overlapping 95\% confidence intervals in all
cases. The MAE is reduced by 35\% for the trimer (0.456 vs.\
0.705~meV/atom), by 22--23\% for the tetramer and pentamer, and by 10\% for
the hexamer (0.318 vs.\ 0.354~meV/atom). The improvement concerns the whole
distribution rather than only its mean: the interquartile range of
SCME-MACE-L lies between 0.11 and 0.58~meV/atom, compared with 0.13 to
0.99~meV/atom for MACE-M. The main exception is a small number of trimer
configurations for which SCME-MACE-L gives errors of up to 87.6~meV/atom,
compared with a maximum of 5.5~meV/atom for MACE-M. Errors above
30~meV/atom arise exclusively from configurations on the repulsive part of
the PES (Figure~S3), which lie far above the energies sampled at ambient
conditions. For all other cluster sizes, the maximum errors of the two
models are comparable (1.6--2.0~meV/atom). With increasing cluster size, the
per-atom errors of both models decrease from the trimer to the pentamer and
then level off, with no sign of error accumulation up to the hexamer. This
indicates that the learned many-body corrections transfer consistently
across cluster sizes, and that combining SCME with MACE improves, rather
than compromises, the accuracy of the short-range description.

\noindent\textbf{Force calculations:} The force accuracy was assessed in the
same way, using the absolute errors of the individual Cartesian force
components, $|\Delta F| = |F_\mathrm{model} - F_\mathrm{DFT}|$, with the $x$,
$y$ and $z$ components of all H and O atoms over all configurations pooled
into one distribution per cluster size (Figure~\ref{fig:energy_and_forces}(b)
and Table~S5). For both models, the errors remain at a similar level across
all cluster sizes, with MAEs between 14.9 and 20.6~meV/\AA{} and medians
between 10.2 and 14.3~meV/\AA{}, again without systematic growth with
cluster size. The comparison between the two models is more nuanced than for
the energies. SCME-MACE-L gives a lower median force error at every cluster
size, clearly so for the trimer and tetramer (10.15 vs.\ 13.02 and 10.52 vs.\
12.80~meV/\AA) and marginally for the pentamer and hexamer (by about
0.2~meV/\AA). Its MAE, however, is lower only for the tetramer (14.92 vs.\
16.00~meV/\AA), indistinguishable from that of MACE-M for the trimer, and
1.7--2.0~meV/\AA{} higher for the pentamer and hexamer. This difference
between median and mean reflects a heavier upper tail of the SCME-MACE-L
distribution: its maximum errors exceed those of MACE-M at every cluster
size, most strongly for the trimer (1649 vs.\ 429~meV/\AA), and for the
pentamer and hexamer its upper quartile is also higher. SCME-MACE-L
therefore predicts the forces of typical configurations at least as
accurately as MACE-M, while a minority of configurations carry larger
errors. These outliers are likely to arise from the same compressed,
repulsive configurations responsible for the largest energy errors, which
are rarely visited during MD at ambient conditions.

\begin{table}[!t]
\centering
\caption{Comparison of directional ($\mu_{x}, \mu_{y}, \mu_{z}$) and isotropic ($\mu_{\mathrm{iso}}$) dipole moment components calculated (in a.u.) via SCME (PBE) and GPAW (PBE) for water clusters $(\mathrm{H}_2\mathrm{O})_n$.}
\label{tab:dipole_moment}
\renewcommand{\arraystretch}{1.1}
\setlength{\tabcolsep}{4pt} 
\small                     
\begin{tabular}{|l|cccc|cccc|}
\hline
 & \multicolumn{4}{c|}{\textbf{SCME (PBE)}} & \multicolumn{4}{c|}{\textbf{GPAW (PBE)}} \\ \cline{2-9}
$(\mathrm{H}_2\mathrm{O})_n$ & $\mu_{x}$ & $\mu_{y}$ & $\mu_{z}$ & $\mu_{\mathrm{iso}}$ & $\mu_{x}$ & $\mu_{y}$ & $\mu_{z}$ & $\mu_{\mathrm{iso}}$ \\ \hline
Monomer  & 0.5299 & -0.3512  & 0.3172 & 0.7105 & 0.5298 & -0.3510 &  0.3171 & 0.7102 \\ \hline
Dimer    & -1.0119 & 0.0343 & -0.0030 & 1.0125 & -1.0258 &  0.0340 & -0.0029 & 1.0264 \\ \hline
Trimer   & 0.1333 & 0.1615 & -0.5237 & 0.5640 &  0.1372 & 0.1556 & -0.5255 & 0.5649 \\ \hline
Tetramer & -0.0780 & -0.0497 & 0.0452 & 0.1029 & -0.0740 & -0.0439 &  0.0399 & 0.0949 \\ \hline
Pentamer & 0.1068 & -0.1139 & -0.2857 & 0.3256 &  0.1096 & -0.1027 & -0.2913 & 0.3278 \\ \hline
Hexamer  & -0.8399 &  0.3425 & -0.3719 & 0.9803 & -0.8881 &  0.3821 & -0.4047 & 1.0480 \\ \hline
\end{tabular}
\end{table}

\begin{table}[!t]
\centering
\caption{Eigenvalues ($\lambda_1 \leq \lambda_2 \leq \lambda_3$), isotropic part $\alpha_{\mathrm{iso}} = \tfrac{1}{3}\sum_k \lambda_k$, and anisotropy $\Delta\alpha = \big\{\tfrac{1}{2}\big[(\lambda_1-\lambda_2)^2+(\lambda_2-\lambda_3)^2+(\lambda_3-\lambda_1)^2\big]\big\}^{1/2}$ of the dipole--dipole polarizability tensors of water clusters $(\mathrm{H}_2\mathrm{O})_n$, in atomic units ($e^2a_0^2E_\mathrm{h}^{-1}$). Both sets of tensors were obtained by finite differences of the total cluster dipole with respect to a uniform external field, $\alpha_{ab} = [\mu_a(+F\hat{e}_b)-\mu_a(-F\hat{e}_b)]/2F$, at the same PBE-relaxed geometries. For SCME, the self-consistent induced moments are solved in the field; the MACE term has no field dependence. Eigenvalues are independent of the coordinate frame.
}
\label{tab:polarizability_comparison}
\renewcommand{\arraystretch}{1.1}
\setlength{\tabcolsep}{4pt} 
\small                     
\begin{tabular}{|l|ccccc|ccccc|}
\hline
 & \multicolumn{5}{c|}{{\textbf{SCME (finite field)}}} & \multicolumn{5}{c|}{{\textbf{GPAW (PBE, finite field)}}} \\ \cline{2-11}
{$(\mathrm{H}_2\mathrm{O})_n$} & {$\lambda_1$} & {$\lambda_2$} & {$\lambda_3$} & {$\alpha_{\mathrm{iso}}$} & {$\Delta\alpha$} & {$\lambda_1$} & {$\lambda_2$} & {$\lambda_3$} & {$\alpha_{\mathrm{iso}}$} & {$\Delta\alpha$} \\ \hline
{Monomer}  & {10.71} & {10.73} & {10.87} & {10.77} & {0.15} & {10.70} & {10.73} & {10.87} & {10.77} & {0.16} \\ \hline
{Dimer}    & {20.38} & {20.50} & {25.55} & {22.14} & {5.12} & {20.28} & {20.94} & {24.80} & {22.01} & {4.23} \\ \hline
{Trimer}   & {28.95} & {36.38} & {36.46} & {33.93} & {7.47} & {28.57} & {35.29} & {35.47} & {33.11} & {6.82} \\ \hline
{Tetramer} & {37.52} & {50.56} & {50.75} & {46.28} & {13.14} & {37.08} & {48.13} & {48.31} & {44.50} & {11.14} \\ \hline
{Pentamer} & {46.60} & {64.60} & {64.80} & {58.67} & {18.10} & {46.22} & {60.82} & {61.00} & {56.01} & {14.68} \\ \hline
{Hexamer}  & {65.00} & {66.76} & {71.97} & {67.91} & {6.28} & {62.88} & {64.62} & {69.19} & {65.56} & {5.65} \\ \hline
\end{tabular}
\end{table}

\noindent\textbf{Multipole tensor calculations:} Because its electrostatic
component is described by SCME, SCME-MACE-L can also predict electrostatic
properties explicitly. Tables~\ref{tab:dipole_moment}
and~\ref{tab:polarizability_comparison} compare the dipole moments ($\mu$)
and dipole--dipole polarizabilities ($\alpha$) obtained with SCME against PBE
reference values for water clusters $(\mathrm{H}_2\mathrm{O})_n$,
$n = 1$--$6$.

SCME reproduces the PBE dipole moments closely in both magnitude and
direction (Table~\ref{tab:dipole_moment}). For the monomer, the magnitude
agrees to within 0.03\% ($0.7105$ vs.\ $0.7102$~a.u.). For the dimer to
pentamer, the absolute deviations remain below 0.014~a.u.: the dimer is
1.4\% too small ($1.0125$ vs.\ $1.0264$~a.u.), and the trimer and pentamer
agree to within 0.7\%. The tetramer shows a larger relative deviation of
8.5\% ($0.1029$ vs.\ $0.0949$~a.u.), but this corresponds to only 0.008~a.u.:
its net dipole is small because the molecular dipoles largely cancel in the
cyclic arrangement, which magnifies the relative error. The largest absolute
deviation occurs for the hexamer, whose dipole SCME underestimates by 6.5\%
($0.9803$ vs.\ $1.0480$~a.u.). In all cases, the SCME and PBE dipole vectors
point in nearly the same direction, with angles between them of at most
2.2$^\circ$. The deviations therefore reflect small differences in magnitude
rather than in orientation.

The cluster polarizabilities in Table~\ref{tab:polarizability_comparison}
provide a direct test of the self-consistent mutual induction in SCME. The
monomer tensor is almost isotropic ($\Delta\alpha \approx 0.15$~a.u.), so a
cluster polarizability approximated as the sum of rotated monomer tensors
would also be nearly isotropic. The pronounced anisotropy of the cluster
tensors therefore arises from the coupling between the induced dipoles of
neighbouring molecules. For the monomer, SCME reproduces the PBE eigenvalues
to within 0.1\%. For the clusters, it reproduces the characteristic
eigenvalue pattern of PBE: one enhanced eigenvalue in the dimer; one reduced
and two nearly degenerate, enhanced eigenvalues in the cyclic trimer,
tetramer and pentamer, consistent with an out-of-plane and two in-plane
principal directions; and a much less anisotropic tensor for the hexamer
($\Delta\alpha = 6.28$ vs.\ $5.65$~a.u.).

SCME does, however, overestimate the strength of the coupling. In the cyclic
clusters, the out-of-plane eigenvalue $\lambda_1$ agrees with PBE to within
1.3\%, whereas the two in-plane eigenvalues are too large by 2.8--3.1\% in the
trimer, 5.0\% in the tetramer and 6.2\% in the pentamer. In the dimer, the
enhanced eigenvalue is 3.0\% too large while $\lambda_2$ is 2.1\% too small,
and in the hexamer all three eigenvalues are overestimated by 3.3--4.0\%. As
a result, $\alpha_\mathrm{iso}$ is overestimated by 0.6--4.7\% and
$\Delta\alpha$ by 9.5--23\%, with the largest deviations for the tetramer and
pentamer. Per molecule, the PBE polarizability increases from 10.77~a.u.\ in
the monomer to at most 11.20~a.u.\ in the pentamer, an enhancement of 4\%,
whereas SCME reaches 11.73~a.u., an enhancement of 9\%. Because the monomer
tensor is reproduced to within 0.1\%, this deviation must originate in the
intermolecular coupling rather than in the monomer polarizability surface.
Two plausible causes are insufficient damping of the induced fields at
hydrogen-bond distances, since the damping parameter $\tau_e$ was fitted to
interaction energies only, and the absence in SCME of the exchange (Pauli)
confinement that reduces the molecular polarizability in DFT. The full SCME
and PBE tensors and an analysis of their principal axes are given in
Section~S5 and Table~S6 of the SI.

\begin{figure}
    \centering
    \includegraphics[width=1\linewidth]{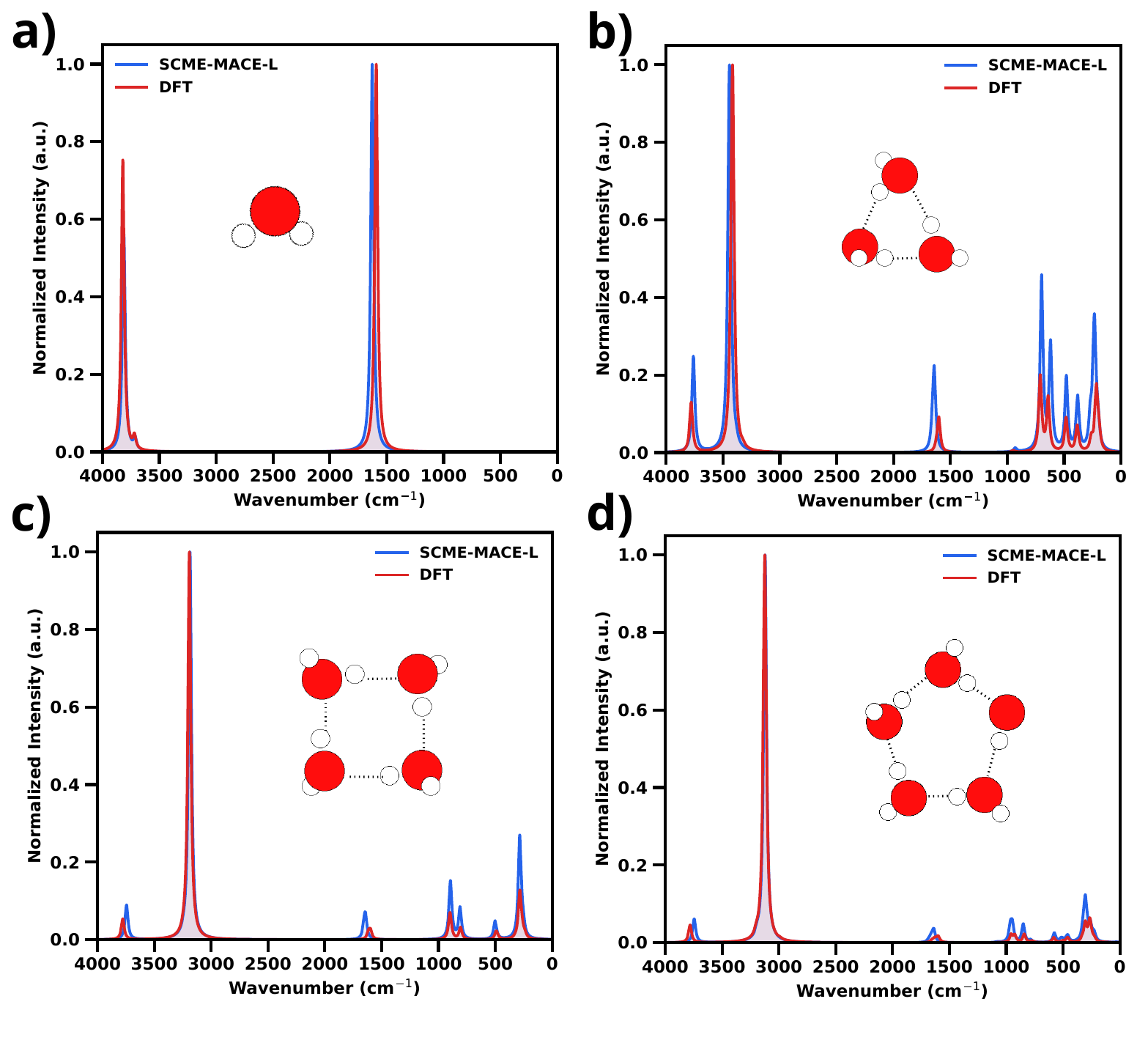}
    \caption{\textbf{Infrared (IR) spectra of the water monomer and clusters.}
Normalized IR intensities as a function of wavenumber (cm$^{-1}$) calculated
with SCME-MACE-L (200~meV dataset, blue) and with PBE density functional
theory (DFT, red) for (a) the water monomer, (b) cyclic trimer, (c) cyclic
tetramer and (d) cyclic pentamer. Each spectrum is normalized to its most
intense band. The insets show the corresponding structures (O red, H white;
dotted lines indicate hydrogen bonds). The DFT spectra are computed from the
corrected Hessians (see text and ESI). SCME-MACE-L reproduces the DFT band
positions across the O--H stretching, H--O--H bending and librational
regions, including the red shift of the hydrogen-bonded O--H stretch with
increasing cluster size, while overestimating the relative intensities of the
weaker bands of the clusters.}
    \label{fig:PES_vio_and_IR}
\end{figure}

\noindent\textbf{IR spectra:} The system dipole ($\mu_{sys}$) obtained from the SCME-MACE-L model can be used to predict the IR spectrum of the system. To assess the accuracy of the model in capturing vibrational dynamics (compared with DFT and MACE-M as a baseline), and the normalized infrared (IR) spectra (compared with the normalized DFT IR spectra) of cyclic water clusters ($n = 3, 4, \text{and } 5$) calculated using SCME-MACE-L, are shown in ESI Tables (Tables S7--S9) and Figure~\ref{fig:PES_vio_and_IR} (b-d). The PBE reference frequencies were obtained from finite-difference Hessians on the same $0.18$~\AA{} grid as all other DFT data. Because the grid breaks translational and rotational invariance (the egg-box effect), the uncorrected Hessians contain spurious rigid-body modes between $383i$ and $215$~cm$^{-1}$ that mix with the intermolecular modes. We therefore imposed the acoustic sum rule and charge neutrality on the Hessians and dipole derivatives and projected out translations and rotations, for the monomer and the clusters alike (Section~S6 of the ESI). The monomer spectra and frequencies are compared in Figure~\ref{fig:PES_vio_and_IR}(a) and Table~\ref{tab:monomer_freq}.

Across all cluster sizes, SCME-MACE-L reproduces the DFT spectra (Figure~\ref{fig:PES_vio_and_IR}(b--d)) in all three spectral regions. In the O--H stretching region ($3000$--$4000$~cm$^{-1}$), it captures the progressive red shift and intensity enhancement of the hydrogen-bonded O--H stretch with cluster size~\cite{bondsoft}. In PBE, the two strong IR-active hydrogen-bonded stretches move from $3412$--$3422$~cm$^{-1}$ in the trimer to $3190$--$3194$~cm$^{-1}$ in the tetramer and $3120$--$3128$~cm$^{-1}$ in the pentamer, and SCME-MACE-L places them within $+27$, $-8$ and $-6$~cm$^{-1}$ of these values, respectively. Only the lowest, weakly IR-active hydrogen-bonded stretch of each cluster is too high, by $39$--$58$~cm$^{-1}$. This progressive softening mirrors the empirical relationship established by Libowitzky between hydrogen-bond strength and the O--H stretching frequency~\cite{bondsoft}, and it emerges here from the self-consistent polarization of the SCME multipoles without fixed-charge corrections~\cite{MACE, h2o_review}. The free O--H stretches are underestimated by $18$--$37$~cm$^{-1}$ ($0.5$--$1.0\%$), compared with $5$--$9$~cm$^{-1}$ for the monomer (Table~\ref{tab:monomer_freq}), so the cluster environment softens the free O--H bonds slightly more in SCME-MACE-L than in PBE.

The H--O--H bending modes are overestimated by $26$--$44$~cm$^{-1}$ ($1.6$--$2.8\%$). This offset is inherited from the monomer: the fitted PES places the monomer bend $36$~cm$^{-1}$ ($2.2\%$) above PBE (Table~\ref{tab:monomer_freq}). The hydrogen-bond-induced blue shift of the bend relative to the monomer is reproduced to within about $10$~cm$^{-1}$: it is $+7$ to $+30$, $+6$ to $+56$ and $+5$ to $+67$~cm$^{-1}$ in PBE for the trimer, tetramer and pentamer, and $+11$ to $+29$, $+14$ to $+52$ and $+9$ to $+57$~cm$^{-1}$ in SCME-MACE-L. In the far-infrared and librational region (oscillation or hindered rotation, $<1100$~cm$^{-1}$), which is governed by the shallow intermolecular potential, the mean absolute deviations from PBE are $12$, $6$ and $14$~cm$^{-1}$ for the trimer, tetramer and pentamer, with a largest deviation of $45$~cm$^{-1}$. SCME-MACE-L therefore describes the intermolecular hydrogen-bond potential of these clusters as accurately as the intramolecular one.

\begin{figure}[htbp]
    \centering
    \includegraphics[width=\linewidth]{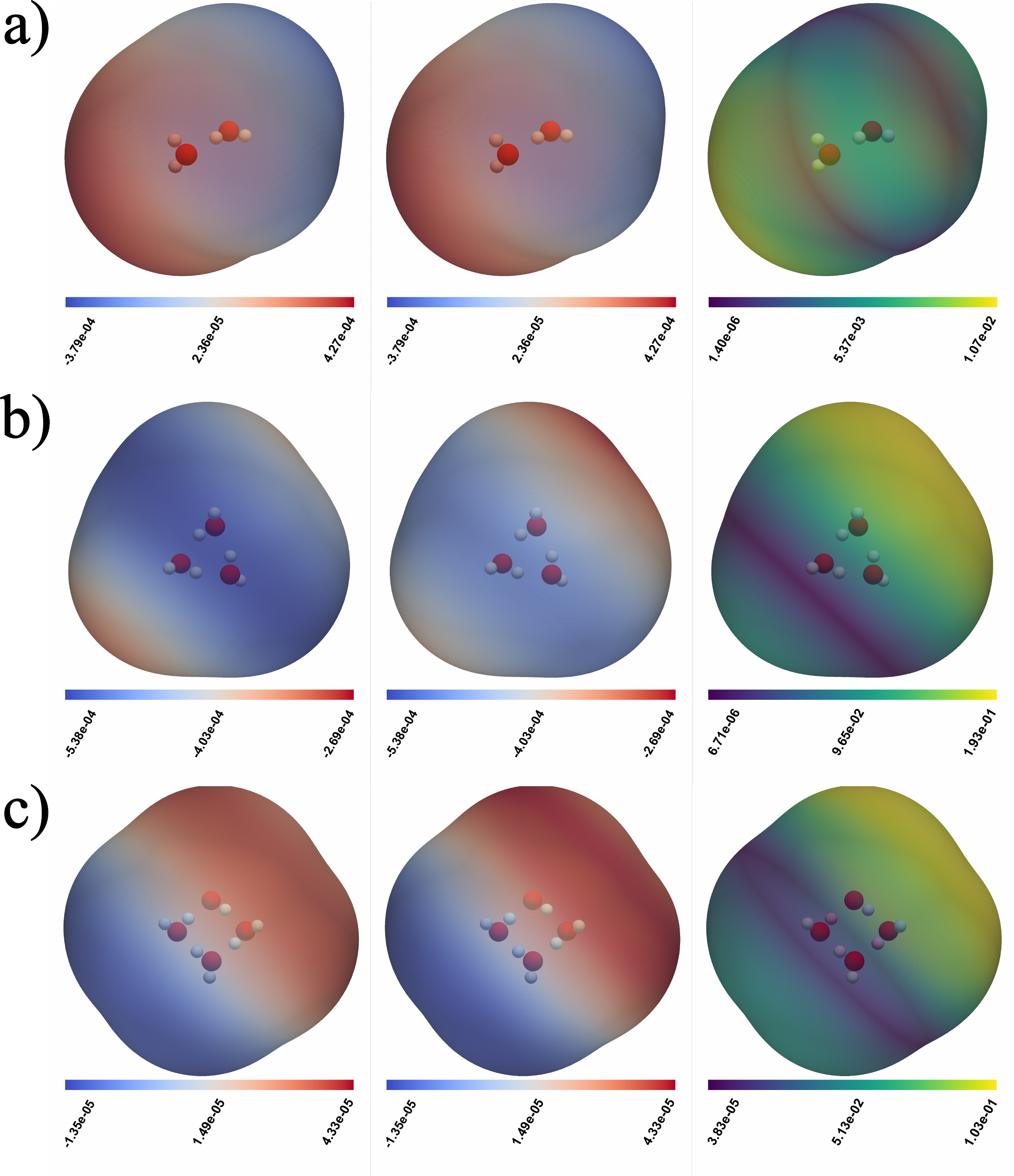}
    \caption{Electrostatic potential mapped onto the molecular surface of
    (a) the water dimer, (b) the water trimer, and (c) the water tetramer.
    Left: QM electrostatic potential. Middle: MM electrostatic potential.
    Right: relative difference $|V_\mathrm{QM} - V_\mathrm{MM}|/|V_\mathrm{QM}|$.
    For each system, the QM and MM panels share the same colour scale.
    Potentials are given in atomic units.}
    \label{fig:esp_comparison}
\end{figure}

A detailed tabulation of the vibrational modes predicted using SCME-MACE-L and MACE-M (baseline) and their comparison with the PBE modes is presented in Tables~S7--S9 for the water trimer, tetramer and pentamer. Both models reproduce the intermolecular modes with similar accuracy (mean absolute deviations of $6$--$14$~cm$^{-1}$ for SCME-MACE-L and $6$--$13$~cm$^{-1}$ for MACE-M). In the bending region, MACE-M underestimates the frequencies by $55$--$74$~cm$^{-1}$ ($3.5$--$4.5\%$), whereas SCME-MACE-L overestimates them by $26$--$44$~cm$^{-1}$ ($1.6$--$2.8\%$). For the hydrogen-bonded O--H stretches, which are most sensitive to the many-body polarization, SCME-MACE-L is clearly more accurate, with mean absolute deviations of $13$--$37$~cm$^{-1}$ compared with $42$--$70$~cm$^{-1}$ for MACE-M, which overestimates them by $25$--$95$~cm$^{-1}$. MACE-M is more accurate for the free O--H stretches ($1$--$22$~cm$^{-1}$, compared with $19$--$35$~cm$^{-1}$ for SCME-MACE-L).


\noindent\textbf{Electrostatic potential plots:}  Figure~\ref{fig:esp_comparison} compares the electrostatic potential (ESP)
from the QM reference and from the MM model, evaluated on the molecular
surface of the water dimer, trimer and tetramer. In all three cases the QM
and MM potentials are visually almost indistinguishable: the MM model
reproduces both the sign and the spatial distribution of the ESP, including
the positive and negative lobes of the dimer and the uniformly negative
potential surrounding the trimer. The magnitude of the potential decreases
markedly with cluster size, from $\sim\!10^{-4}$ for the dimer and trimer to
$\sim\!10^{-5}$ for the tetramer. This is consistent with the increasingly
symmetric arrangement of the water molecules, in which the individual
molecular dipoles largely cancel and the ESP becomes dominated by
higher-order multipole contributions.

The relative difference between the two potentials (right column) is
smallest for the dimer, with a maximum deviation of about 1\%. It is
considerably larger for the trimer and tetramer, reaching up to about 19\%
and 10\%, respectively. These larger relative errors should be interpreted
in light of the much smaller absolute potentials of the larger clusters:
because the reference ESP is close to zero, small absolute discrepancies
translate into large relative deviations. In all three systems the
difference varies smoothly across the surface, appearing as broad bands
rather than localised features around individual atoms. This suggests
that the residual error comes from a slight misrepresentation of the
overall low-order multipole moments of the cluster, such as the
orientation or magnitude of the net dipole, rather than from errors in
the local charge distribution. Overall, the MM model captures the
electrostatic environment of the clusters well, with the largest relative
deviations confined to regions where the potential itself is weak.

\subsection{Liquid}

\begin{figure}
    \centering
    \includegraphics[width=1\linewidth]{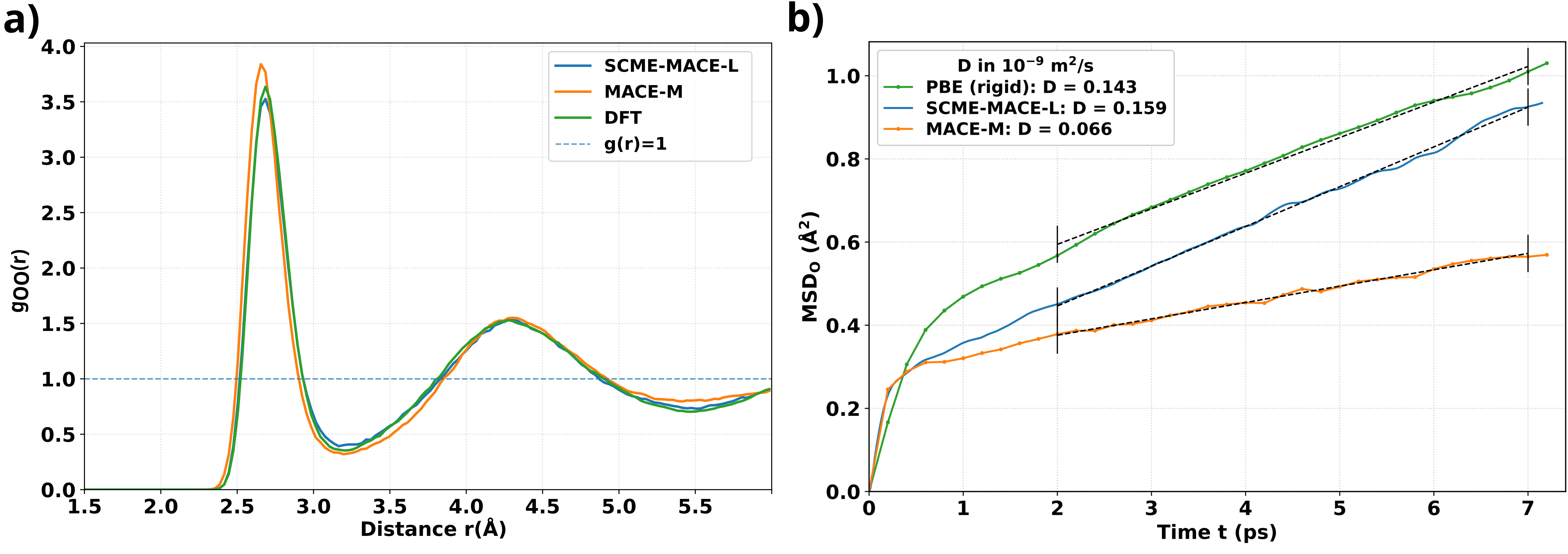}
    \caption{\textbf{Structure and dynamics of liquid water at 300~K} from $NVT$
molecular dynamics with SCME-MACE-L (blue), MACE-M (orange) and the DFT (PBE)
reference (green). (a) Oxygen--oxygen radial distribution functions,
$g_\mathrm{OO}(r)$; the dashed line marks $g(r) = 1$. SCME-MACE-L closely
follows the DFT reference over the whole range, with a slightly lower first
peak. MACE-M over-structures the first coordination shell, giving a higher
first peak and a deeper first minimum, while all three methods agree on the
position and height of the second peak at $\sim$4.3~\AA. {(b) Mean-squared
displacement of the oxygen atoms, $\mathrm{MSD_O}(t)$, over the last 14.3~ps of
each trajectory. Dashed black lines are linear fits of
$\mathrm{MSD}(t) = 6Dt + c$ over the common window from 2 to 7~ps (vertical
ticks). The resulting self-diffusion coefficients are given in the legend in
units of $10^{-9}\,\mathrm{m^2\,s^{-1}}$; their estimated uncertainty is about
$\pm0.05\times10^{-9}\,\mathrm{m^2\,s^{-1}}$ (see Section~\ref{subsec:liquid_rdf}).}}
    \label{fig:rdf_curve}
\end{figure}

\noindent\textbf{Radial distribution function: }To assess quantitatively how well the machine-learning potentials reproduce the
structure of liquid water at 300~K, we compared the radial distribution
functions (RDFs) obtained with SCME-MACE-L and MACE-M against reference RDFs from
DFT NVT (Figure \ref{fig:rdf_curve} (a)). The resulting goodness-of-fit statistics are summarized in
Table~\ref{tab:gof_statistics}. The SCME-MACE-L model demonstrates exceptional agreement, achieving a very low root mean square error (RMSE) of $0.02782$, a mean absolute error (MAE) of $0.01621$, and near-perfect correlation metrics with an $R^2$ score of $0.99858$ and a Pearson $r$ of $0.99939$. In comparison, while the MACE-M model also shows strong overall correlation ($R^2 = 0.97114$ and Pearson $r = 0.98663$), it exhibits higher error margins, including an RMSE of $0.12550$ and a maximum absolute error (MaxAE) reaching $0.73349$.

\begin{table}[htbp]
  \centering
  \caption{Goodness-of-fit statistics for the evaluated models versus the DFT reference data.}
  \label{tab:gof_statistics}
  \begin{tabular}{lccccc}
    \toprule
    Model & RMSE & MAE & MaxAE & $R^2$ Score & Pearson $r$ \\
    \midrule
    SCME-MACE-L & 0.02782 & 0.01621 & 0.12498 & 0.99858 & 0.99939 \\
    MACE-M      & 0.12550 & 0.05757 & 0.73349 & 0.97114 & 0.98663 \\
    \bottomrule
  \end{tabular}
\end{table}

\noindent\textbf{Self-diffusion coefficient:} Figure~\ref{fig:rdf_curve}(b)
shows the oxygen MSD obtained with SCME-MACE-L, MACE-M and DFT over the last
14.3~ps of each trajectory, together with the self-diffusion coefficients
obtained from linear fits over a common window from 2 to 7~ps. For all three
methods, the MSD rises steeply during the first $\sim$0.3~ps, the ballistic
regime, and then reaches about 0.3~\AA$^2$, which corresponds to rattling of each
molecule within the cage formed by its neighbours. With SCME-MACE-L and DFT, the
molecules escape this cage and the MSD grows nearly linearly between 2 and
7~ps, giving $D = 0.159\times10^{-9}\,\mathrm{m^2\,s^{-1}}$ for SCME-MACE-L and
$D = 0.143\times10^{-9}\,\mathrm{m^2\,s^{-1}}$ for DFT. The two values agree to
about 10\%, which is within the estimated uncertainty of
$\pm0.05\times10^{-9}\,\mathrm{m^2\,s^{-1}}$. With MACE-M, by contrast, the MSD
grows only slowly beyond the cage plateau (local exponent $\alpha = 0.34$, compared
with $0.61$ for SCME-MACE-L and $0.47$ for DFT), and the resulting
$D = 0.066\times10^{-9}\,\mathrm{m^2\,s^{-1}}$ is less than half of the DFT value.
MACE-M water is therefore markedly more glassy, consistent with the
over-structured first coordination shell seen in its $g_\mathrm{OO}(r)$
(Figure~\ref{fig:rdf_curve}(a)). All three values are well below the experimental
$2.3 \times 10^{-9}\,\mathrm{m^2\,s^{-1}}$ at 298~K. Since the DFT reference
itself shows this behaviour, the slow dynamics originate from the PBE
functional, which is known to over-structure liquid water and slow its
dynamics at ambient temperature~\cite{waterDFT}, rather than from the machine-learning
models. The Langevin thermostat ($\gamma = 0.01~\mathrm{fs^{-1}}$), which was
used in all three simulations, is expected to reduce $D$ only modestly and
does not affect the comparison between the methods. Because the windows are
short and the local exponents are still below 1, these values are effective
short-time diffusion coefficients; longer trajectories would be needed for
converged values. SCME-MACE-L therefore
reproduces the diffusive dynamics of its DFT reference, whereas MACE-M
underestimates them substantially.


\subsection{Solid}

\begin{figure}
    \centering
    \includegraphics[width=1\linewidth]{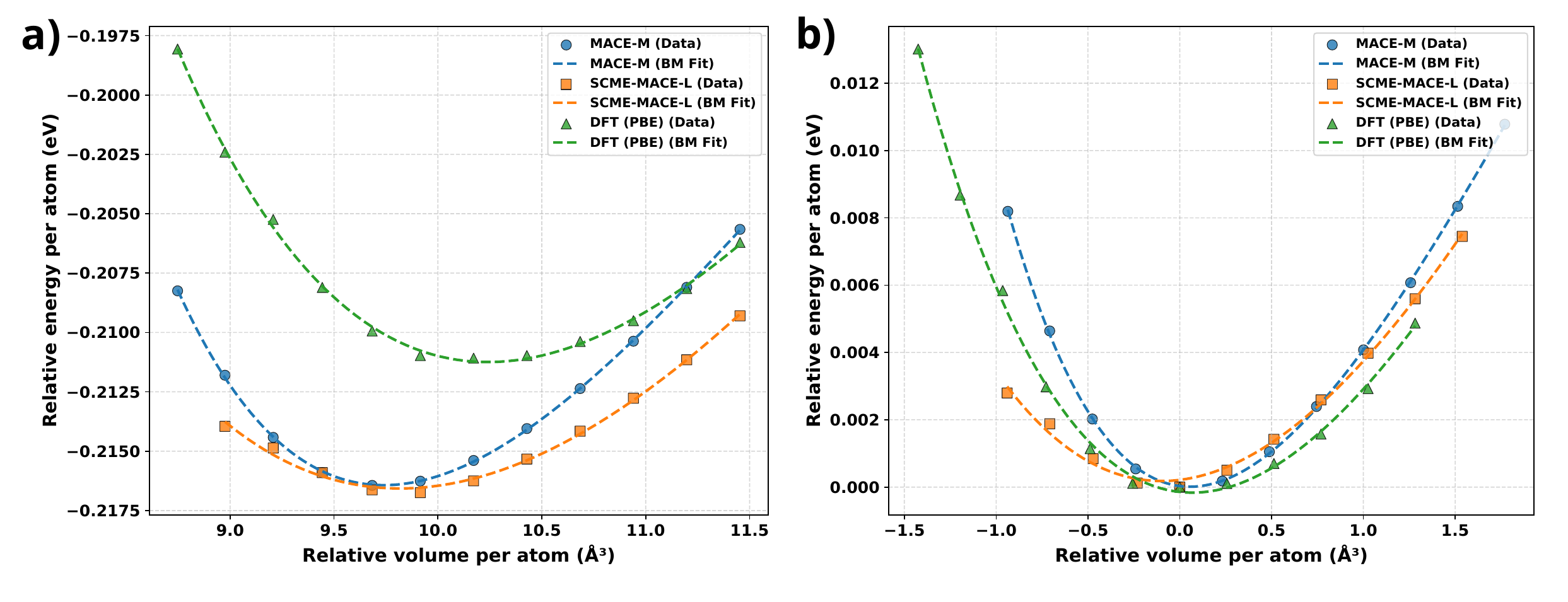}
    \caption{Equation of state (EOS) for ice-Ih structures evaluated across different volumes using MACE-M, SCME-MACE-L, and DFT (PBE) models alongside their respective Birch-Murnaghan (BM) fits. \textbf{(a)} Absolute energy per atom as a function of volume per atom ($\text{\AA}^3$), with minimum energy states highlighted by red circles. \textbf{(b)} Relative energy per atom versus relative volume per atom ($\text{\AA}^3$).}
    \label{fig:eos_ev}
\end{figure}

Third-order Birch--Murnaghan fits to the energy--volume curves of ice Ih
(Figure~\ref{fig:eos_ev} and Table~\ref{tab:eos_parameters}) show clear
differences between the models in the volumetric and elastic response of the
crystal. The DFT (PBE) reference gives an equilibrium volume of
$V_0 = 10.24$~\AA$^3$/atom, a bulk modulus of $B_0 = 13.96$~GPa and a pressure
derivative of $B' = 5.29$. Both machine-learning potentials underestimate the
equilibrium volume, MACE-M by 4.9\% ($9.74$~\AA$^3$/atom) and SCME-MACE-L by
4.1\% ($9.82$~\AA$^3$/atom), and both place the energy minimum about
5~meV/atom below the DFT value ($-0.2164$ and $-0.2166$ vs.\
$-0.2112$~eV/atom). The two models differ mainly in the stiffness of the
lattice. MACE-M is too stiff: it overestimates the bulk modulus by 35.6\%
($18.93$~GPa) and its pressure derivative by 52.9\% ($B' = 8.09$), so that the
lattice also stiffens too rapidly under compression. SCME-MACE-L instead
underestimates the bulk modulus by 21.8\% ($10.91$~GPa) and its pressure
derivative by 32.9\% ($B' = 3.55$), giving a somewhat too soft lattice that
also stiffens too slowly under compression. SCME-MACE-L thus reproduces the
DFT equilibrium volume, bulk modulus and pressure derivative more closely than
MACE-M, although neither model captures the elastic response of ice Ih to
better than about 20--35\%.

\begin{table*}[htbp]
\centering
\caption{\justifying Equation-of-state parameters of ice Ih obtained from third-order
Birch--Murnaghan fits: minimum energy $E_0$, equilibrium volume $V_0$, bulk
modulus $B_0$ and its pressure derivative $B'$. Values in parentheses are the
deviations from DFT (PBE): absolute for $E_0$ (meV/atom) and relative for
$V_0$, $B_0$ and $B'$.}
\label{tab:eos_parameters}
\renewcommand{\arraystretch}{1.15}
\begin{tabular}{|l|c|c|c|c|}
\hline
Model & $E_0$ (eV/atom) & $V_0$ (\AA$^3$/atom) & $B_0$ (GPa) & $B'$ \\
\hline
DFT (PBE)   & $-0.2112$          & $10.24$           & $13.96$             & $5.29$ \\
MACE-M      & $-0.2171$ ($-5.9$) & $9.74$ ($-4.9\%$) & $18.93$ ($+35.6\%$) & $8.09$ ($+52.9\%$) \\
SCME-MACE-L & $-0.2159$ ($-4.7$) & $9.82$ ($-4.1\%$) & $10.91$ ($-21.8\%$) & $3.55$ ($-32.9\%$) \\
\hline
\end{tabular}
\end{table*}

\section{Conclusion and Outlook}
\label{sec:conclusion}

We have introduced SCME-MACE, a hybrid potential for water that combines the
single-centre multipole expansion (SCME), a polarizable force field with
geometry-dependent multipole moments up to the hexadecapole and
self-consistently induced dipoles and quadrupoles, with an equivariant MACE
network fine-tuned from the mace-mp-0 foundation model. The two components
have clearly separated roles. SCME describes permanent electrostatics and
many-body induction explicitly and without a distance cutoff, while the MACE
correction is trained by difference learning to capture only the residual
short-range interactions. As a result, long-range electrostatics are not
double counted, and the model retains the physical interpretability of SCME.

At the monomer level, the flexible energy and multipole surfaces reproduce
the PBE reference closely. The Partridge--Schwenke energy surface reaches an
RMSE of $1.96\times10^{-2}$~eV, and the highest-order spectral-function
expansion brings the median relative errors of all seven multipole and
polarizability tensors below $1\%$. Building on this foundation, SCME-MACE-L
reproduces DFT interaction energies of water dimers, trimers and clusters up
to the hexamer with sub-meV-per-atom accuracy. For every cluster size it
achieves a lower mean error than a purely local MACE model, and its errors do
not grow with cluster size.

A key observation is the physically correct behaviour of SCME-MACE beyond the
range of the neural network. Although its machine-learning cutoff is about
$1.5$~\AA\ shorter than that of MACE-M, SCME-MACE-L follows the DFT
interaction-energy tails of the water dimers smoothly through and beyond the
cutoff region. Its residual long-range errors are roughly an order of
magnitude smaller than those of the purely local model. The trimer scans show
the same picture: SCME-MACE-L recovers the long-range energy variation at
separations of up to $20$~\AA, where a purely local model can only produce a
flat energy plateau. This shows that the explicit SCME electrostatics carry
the long-range physics, allowing the learned component to remain compact and
strictly local.

Because the electrostatics are explicit, SCME-MACE also provides direct
access to electrostatic observables. Cluster dipole moments agree closely with DFT. The self-consistent cluster polarizabilities reproduce the anisotropy that arises from intermolecular coupling, including the orientation of the principal axes. SCME does, however, overestimate the induction-driven enhancement, so that isotropic polarizabilities exceed PBE by up to $5\%$ and the anisotropy by up to $23\%$. Refining the damping of the induced fields at hydrogen-bond distances is a natural next step. The electrostatic potential on the molecular surfaces of
small clusters is reproduced in both sign and spatial distribution. The
infrared spectra derived from the model capture the size-dependent red shift
and intensity enhancement of the hydrogen-bonded O--H stretch, as well as the
H--O--H bending band, with intramolecular frequencies within $3\%$ of DFT and intermolecular modes within $0.5$--$45$~cm$^{-1}$ on average.
These results extend to the condensed phase. For liquid water, SCME-MACE
lowers the RMSE relative to the DFT reference by a factor of about $4.5$
compared with MACE-M. For ice-Ih, it gives a closer description of the
equation of state, most notably of the bulk modulus.

Taken together, these results show that anchoring a machine-learned
short-range correction to an independently parameterized, polarizable
multipole model is a promising route to potentials that are accurate,
physically grounded and interpretable at the same time. A particularly
attractive application is polarizable QM/MM embedding. Because the SCME
component represents each solvent molecule by explicit multipole moments and
polarizabilities, the MM environment can respond self-consistently to the
electron density of a quantum-mechanical region and polarize it in return.
The close agreement of the model's electrostatic potential and dipole moments with DFT, together with its anisotropic cluster polarizabilities,
suggests that SCME-MACE can provide a realistic
electrostatic environment for solutes treated quantum mechanically, while the
MACE correction supplies accurate short-range solvent--solvent interactions
at low cost. The framework is also modular: the electrostatic model is
parameterized from monomer properties, and the neural network learns only
what the physical model leaves out. It can therefore be retrained on
higher-level reference data and extended to other solvents and
solute--solvent mixtures, as well as to interfaces and electrochemical
environments, where an explicit and transferable electrostatic response is
essential. Ongoing work will apply SCME-MACE to the thermodynamic, structural
and dielectric properties of liquid water and to polarizable QM/MM
simulations of solvated systems.

\backmatter

\bmhead{Acknowledgments}
We thank Prof. Marko Melander for fruitful discussions.
This work was supported by the Icelandic Research Fund, project grant no.\ 2410644.
Computer resources, data storage, and user support were provided by the
Icelandic Research e-Infrastructure (IREI), funded by the Icelandic Infrastructure Fund.

\section*{Declarations}

\begin{itemize}
\item \textbf{Funding:} This work was supported by the Icelandic Research Fund, project grant no.\ 2410644. Computer resources, data storage, and user support were provided by the Icelandic Research e-Infrastructure (IREI), funded by the Icelandic Infrastructure Fund.
\item \textbf{Competing interests:} The authors have no relevant financial or non-financial interests to disclose.
\item \textbf{Ethics approval:} Not applicable.
\item \textbf{Consent to participate:} Not applicable.
\item \textbf{Consent for publication:} Not applicable.
\item \textbf{Availability of data and materials:} \href{https://gitlab.com/theochem-ui/scme_input.git }{GITLAB repo}, \href{https://zenodo.org/records/21053088}{Zenodo repo} \cite{h2o_dataset_anoop}
\item \textbf{Code availability:} Will be added before full submission.
\item \textbf{Authors' contributions:} Not applicable.
\end{itemize}

\begin{appendices}

\section{Damped Interaction Tensors}
\label{app:DIT}
Potentials and gradients in terms of the interaction tensors will diverge when $r\rightarrow 0$, resulting in 
what is commonly known as the polarization catastrophe 
-- as coined by Thole~\cite{thole:1981}.
In order to avoid this, tensor damping functions are included in the formulation. Effectively, the functions smear out
the point moments and describe a screened interaction as the 
electron densities start to overlap.

Common choices include Thole type~\cite{thole:1981} damping 
functions~\cite{masia2005,masia2006,burnham1999}
-- based on an exponential decay description of point charges -- 
or a normalized Gaussian description\cite{Stone:2011}. A more 
comprehensive comparison damping functions is beyond the 
scope of this work but can be found 
elsewhere.\cite{dampingbothyeah,masia2005,masia2006} Gaussian type damping functions are used in this work.

In SCME the Coulomb interaction tensors which couples the MM 
sites internally are damped using 
\begin{equation}
 T^{ij,d} = \frac{1}{r}\lambda_0(r)
\end{equation}
where $r = |\bfr_j - \bfr_i|$, and 
\begin{equation}\label{eq:gaussdamp}
 \lambda_0(r) = \mr{erf}\left(\frac{r}{g}\right)
\end{equation}
e.g. corresponding to normalized Gaussian type damping~\cite{Stone:2011}. The damping function subscript 
denotes the order of the tensor it applies to ($s=\{0,1,2,3\dots\}$). Evaluating the 
gradient results in
\begin{align}
 T^{ij,d}_\al =& -\frac{r_\al}{r^3}\lambda_1(r) \\
 T^{ij,d}_\ab =& 3\frac{r_\al r_\be}{r^5}\lambda_2(r) -
 \frac{\delta_\ab}{r^3}\lambda_1(r) \\
 \vdots&  \nonumber 
\end{align}
It is easy to show that starting from equation \eqref{eq:gaussdamp} 
the next order damping function -- in the series of orders $\{1,2,3,4\dots\}$ 
-- can be evaluated as
\begin{equation}
 \lambda_{k}(r) = \lambda_{k-1}(r) - 
 \frac{r}{2k-1}\frac{\partial}{\partial r}\lambda_{k-1}(r)
\end{equation}

The complete set of damped interaction tensors describing all electrostatic 
interactions in the SCME-MACE model are then:
\begin{align}
  T_\al^{ij,d} =&\ -\frac{r_\al}{r^3}\lambda_1(r) \\
 T_\ab^{ij,d} =&\ 3\frac{r_\al r_\be}{r^5}\lambda_2(r) 
 - \frac{\delta_\ab}{r^3}\lambda_1(r) \\
 T_\aby^{ij,d} =&\ -15\frac{r_\al r_\be r_\gamma}{r^7}\lambda_3(r) \nonumber \\
            &+ \frac{3}{r^5}\left(r_\al\delta_\by 
            + r_\be\delta_{\alpha\gamma} 
            + r_\gamma\delta_\ab\right)\lambda_2(r) \\ 
 T_\abyd^{ij,d} =& 105\frac{r_\al r_\be r_\gamma r_\delta}{r^9}\lambda_4(r) \nonumber \\
 &- \frac{15}{r^7}\begin{pmatrix}
   r_\al r_\be\delta_{\gamma\delta} 
   + &\!\!\!\! r_\al r_\gamma\delta_{\be\delta} 
   + &\!\!\!\! r_\al r_\delta\delta_{\be\gamma} \\
   + r_\be r_\gamma\delta_{\al\delta} 
   + &\!\!\!\! r_\be r_\delta\delta_{\al\gamma} 
   + &\!\!\!\! r_\gamma r_\delta\delta_{\ab}                             
      \end{pmatrix}\lambda_3(r) \nonumber \\
      &+\frac{3}{r^5}\left(\delta_\ab\delta_{\gamma\delta}
       +\delta_{\al\gamma}\delta_{\be\delta}
       +\delta_{\al\delta}\delta_{\be\gamma}\right)\lambda_2(r)
\end{align}

\begin{align}
     T_\abyde^{ij,d} =& 
 -945\frac{r_\al r_\be r_\gamma r_\delta r_\epsilon}
          {r^{11}}\lambda_{5}(r) \nonumber \\
  + \frac{105}{r^9}&\begin{pmatrix}
   r_\al r_\be r_\gamma\delta_{\delta\epsilon} 
   + &\!\!\!\! r_\al r_\be r_\delta\delta_{\gamma\epsilon} 
   + &\!\!\!\!
    r_\al r_\be r_\epsilon\delta_{\gamma\delta} 
   + &\!\!\!\! r_\al r_\gamma r_\delta\delta_{\be\epsilon} 
   + &\!\!\!\! 
    r_\al r_\gamma r_\epsilon\delta_{\be\delta} \\
   + r_\al r_\delta r_\epsilon\delta_{\be\gamma} 
   + &\!\!\!\! r_\be r_\gamma r_\delta\delta_{\al\epsilon} 
   + &\!\!\!\!
    r_\be r_\gamma r_\epsilon\delta_{\al\delta} 
   + &\!\!\!\! r_\be r_\delta r_\epsilon\delta_{\al\gamma} 
   + &\!\!\!\!
    r_\gamma r_\delta r_\epsilon\delta_{\al\be} 
                    \end{pmatrix}\lambda_4(r) \nonumber \\
   -\frac{15}{r^7}&\begin{pmatrix}
  r_\al\delta_{\be\gamma}\delta_{\delta\epsilon} 
 + &\!\!\!\! r_\al\delta_{\be\gamma}\delta_{\gamma\epsilon} 
 + &\!\!\!\!
  r_\al\delta_{\be\epsilon}\delta_{\gamma\delta} 
 + &\!\!\!\! r_\be\delta_{\al\gamma}\delta_{\delta\epsilon} 
 + &\!\!\!\!
  r_\be\delta_{\al\delta}\delta_{\gamma\epsilon} \\
 + r_\be\delta_{\al\epsilon}\delta_{\gamma\delta} 
 + &\!\!\!\! r_\gamma\delta_{\al\be}\delta_{\gamma\epsilon} 
 + &\!\!\!\!
  r_\gamma\delta_{\al\delta}\delta_{\be\epsilon} 
 + &\!\!\!\! r_\gamma\delta_{\al\epsilon}\delta_{\be\delta} 
 + &\!\!\!\!
  r_\delta\delta_{\al\be}\delta_{\gamma\epsilon} \\ 
 + r_\delta\delta_{\al\gamma}\delta_{\be\epsilon} 
 + &\!\!\!\! r_\delta\delta_{\al\epsilon}\delta_{\be\gamma} 
 + &\!\!\!\!
  r_\epsilon\delta_{\al\be}\delta_{\gamma\delta} 
 + &\!\!\!\! r_\epsilon\delta_{\al\gamma}\delta_{\be\delta} 
 + &\!\!\!\!
  r_\epsilon\delta_{\al\delta}\delta_{\be\gamma}
                   \end{pmatrix}\lambda_3(r)  .
\end{align}

\section{Long Range Electrostatics}
\label{app:LRE}


\end{appendices}

\bibliography{references}

\end{document}


\tableofcontents
\clearpage

\begin{figure}
    \centering
    \includegraphics[width=1\linewidth]{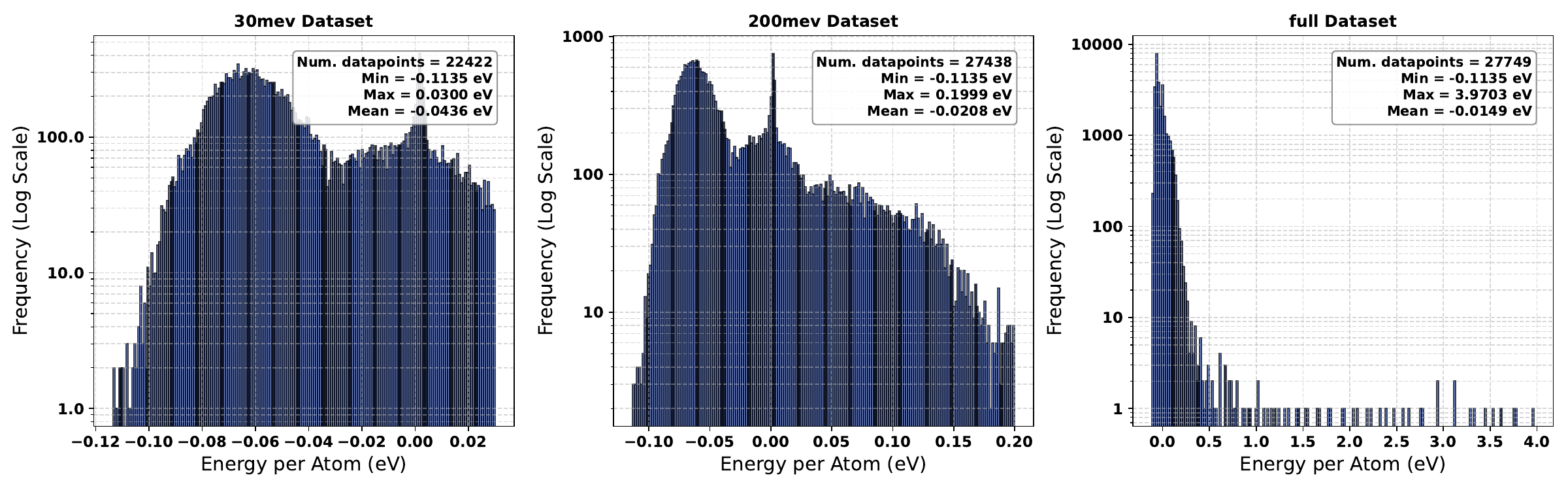}
    \caption{Histograms showing the distribution of energy per atom (in eV) on a logarithmic frequency scale for three different datasets. The 30\,meV dataset contains 22,422 datapoints with an energy range of $-0.1135\text{ eV}$ to $0.0300\text{ eV}$ and a mean of $-0.0436\text{ eV}$. The 200\,meV dataset includes 27,438 datapoints ranging from $-0.1135\text{ eV}$ to $0.1999\text{ eV}$ with a mean of $-0.0208\text{ eV}$. Finally, the full dataset comprises 27,749 datapoints extending up to a maximum energy of $3.9703\text{ eV}$, with a minimum of $-0.1135\text{ eV}$ and a mean of $-0.0149\text{ eV}$.}
    \label{fig:placeholder}
\end{figure}

\section{F1 score calculation} To evaluate the predictive reliability of the model variants across the potential energy surface, an F1 score framework was implemented by converting energy prediction accuracy into a threshold-based binary classification task. Specifically, predictions on the test set were evaluated against reference DFT data using a strict error threshold of $1~\text{meV}$ per atom. A prediction was categorized as a success (positive) if the absolute error in energy per atom was $\le 1~\text{meV}$, and a failure otherwise. Precision ($\text{Precision}$) was calculated as the proportion of predictions within the threshold that were accurate, while recall ($\text{Recall}$) measured the proportion of valid data points successfully captured within this error bound. The F1 score is then computed as the harmonic mean of precision and recall:

\begin{equation}
    \text{F1} = 2 \cdot \frac{\text{Precision} \cdot \text{Recall}}{\text{Precision} + \text{Recall}}
\end{equation}

The significance of this metric lies in its balanced assessment of model performance; unlike global continuous errors (such as MAE or RMSE) which can mask local deviations, the F1 score penalizes both false positives (overconfident incorrect regions) and false negatives (missed high-precision states), providing a robust, threshold-constrained metric for identifying models that maintain strict chemical accuracy.

\begin{table}[htbp]
\centering
\small 
\renewcommand{\arraystretch}{1.3} 
\setlength{\tabcolsep}{5pt}        

\caption{\textbf{Performance comparison of MACE and SCME-augmented MACE models.} Model evaluation across $30~\text{meV}$, $200~\text{meV}$, and Full datasets using energy error metrics (MAE in $\text{meV/atom}$) alongside classification performance (Accuracy and F1 Score) evaluated at a $1.00~\text{meV/atom}$ threshold.}
\label{tab:evaluation_metrics_segmented}
\vspace{0.2cm}
\rowcolors{2}{rowgray}{white} 
\begin{tabular}{|l|c|c|c|}
\hline
\rowcolor{tableheader}
\textbf{Model Name} & \textbf{\shortstack{MAE\\(meV/atom)}} & \textbf{\shortstack{Accuracy\\(\%)}} & \textbf{\shortstack{F1\\Score}} \\ \hline

\rowcolor{sectionheader}
\multicolumn{4}{|c|}{\textbf{--- 30 meV Threshold Dataset ---}} \\ \hline
SCME + l-mace   & 8.6648 (0.3298) & 93.89 (96.39) & 0.9685 (0.9816) \\ \hline
l-mace          & 1.6544 (0.5496) & 85.55 (86.67) & 0.9221 (0.9286) \\ \hline
SCME + m-mace   & 8.4560 (0.3481) & 92.82 (95.53) & 0.9628 (0.9771) \\ \hline
m-mace          & 2.0468 (0.5038) & 86.22 (87.73) & 0.9260 (0.9346) \\ \hline
SCME + s-mace   & 8.4449 (0.4176) & 89.60 (92.33) & 0.9451 (0.9601) \\ \hline
s-mace          & 1.1018 (0.5557) & 83.29 (84.51) & 0.9088 (0.9161) \\ \hline

\rowcolor{sectionheader}
\multicolumn{4}{|c|}{\textbf{--- 200 meV Threshold Dataset ---}} \\ \hline
SCME + l-mace   & 7.9285 (0.3508) & 94.89 (95.42) & \textbf{0.9738 (0.9766)} \\ \hline
l-mace          & 1.6188 (0.5546) & 86.01 (86.28) & 0.9248 (0.9263) \\ \hline
SCME + m-mace   & 7.3847 (0.3648) & 94.27 (94.82) & 0.9705 (0.9734) \\ \hline
m-mace          & 1.9082 (0.5149) & 86.93 (87.25) & \textbf{0.9301 (0.9319)} \\ \hline
SCME + s-mace   & 7.6209 (0.4453) & 90.58 (91.10) & 0.9506 (0.9534) \\ \hline
s-mace          & 0.9334 (0.5674) & 83.71 (83.99) & 0.9113 (0.9130) \\ \hline

\rowcolor{sectionheader}
\multicolumn{4}{|c|}{\textbf{--- Full Dataset ---}} \\ \hline
SCME + l-mace   & 0.7996 & 73.85 & 0.8496 \\ \hline
SCME + m-mace   & 0.8080 & 73.17 & 0.8450 \\ \hline
SCME + s-mace   & 0.7713 & 75.06 & 0.8575 \\ \hline
l-mace          & 0.6293 & 82.68 & 0.9052 \\ \hline
m-mace          & 0.6431 & 79.92 & 0.8884 \\ \hline
s-mace          & 0.6569 & 78.99 & 0.8826 \\ \hline

\end{tabular}
\end{table}

\begin{table}[!h]
  \centering
\captionof{table}{Evaluation of effective center-of-mass (COM) separation corresponding to an interatomic cutoff distance ($R_{\text{cut}} = 5.0\,\text{\AA}$) across seven distinct water dimer symmetry configurations.}
\label{tab:mace_cutoff_com}
\begin{tabular}{l S[table-format=1.4] S[table-format=1.4]}
    \toprule
    {System} & {Min. Interatomic Dist. (\AA)} & {COM Distance (\AA)} \\
    \midrule
    c2hcyc   & 4.5133 & 5.0363 \\
    c2v      & 4.5087 & 5.0371 \\
    ci       & 4.4908 & 5.4956 \\
    cs       & 4.5140 & 5.4693 \\
    dbc2h    & 4.4959 & 4.9689 \\
    pbc2v    & 4.4919 & 5.0151 \\
    thb      & 4.4971 & 4.9023 \\
    \midrule
    \textbf{Average} & {---} & \textbf{5.1321} \\
    \bottomrule
  \end{tabular}
\end{table}

\begin{table}[htbp]
\centering
\caption{Architectural and training hyperparameters of the fine-tuned MACE
models. Architectural hyperparameters are inherited from the corresponding
mace-mp-0 foundation models. COM cutoffs are the atomic cutoff $r_{\max}$
expressed as an equivalent water--water centre-of-mass distance
(Section~S3); the transition region is given in parentheses.}
\label{tab:mace_hyperparameters}
\renewcommand{\arraystretch}{1.2}
\resizebox{\textwidth}{!}{%
\begin{tabular}{|l|c|c|c|}
\hline
 & \textbf{Small} & \textbf{Medium} & \textbf{Large} \\
\hline
\multicolumn{4}{|l|}{\textit{Architecture (mace-mp-0)}} \\
\hline
Hidden irreps & \texttt{128x0e} & \texttt{128x0e + 128x1o} & \texttt{128x0e + 128x1o + 128x2e} \\
Max.\ rotation order $L$ of hidden features & 0 & 1 & 2 \\
Message-passing layers & 2 & 2 & 2 \\
Correlation order $\nu$ & 3 & 3 & 3 \\
Max.\ spherical-harmonic order $\ell_{\max}$ & 3 & 3 & 3 \\
Channels & 128 & 128 & 128 \\
Radial basis & \multicolumn{3}{c|}{10 Bessel functions, polynomial cutoff envelope} \\
Radial MLP & \multicolumn{3}{c|}{$[64, 64, 64]$, SiLU} \\
Atomic cutoff $r_{\max}$ (\AA) & 6.0 & 6.0 & 4.5 \\
COM cutoff (\AA) & 6.65 (6.44--7.06) & 6.65 (6.44--7.06) & 5.13 (4.90--5.50) \\
\hline
\multicolumn{4}{|l|}{\textit{Training (shared by all models)}} \\
\hline
Initialization & \multicolumn{3}{c|}{mace-mp-0 foundation weights (all parameters fine-tuned)} \\
Fine-tuning protocol & \multicolumn{3}{c|}{single-head (naive) fine-tuning} \\
Optimizer & \multicolumn{3}{c|}{AMSGrad (Adam), gradient clipping at 10} \\
Learning rate & \multicolumn{3}{c|}{$10^{-3}$} \\
Batch size (train / validation) & \multicolumn{3}{c|}{64 / 32} \\
Max.\ epochs & \multicolumn{3}{c|}{500} \\
Validation interval & \multicolumn{3}{c|}{every 2 epochs} \\
Early-stopping patience & \multicolumn{3}{c|}{50 validation evaluations} \\
Loss weights (energy / forces) & \multicolumn{3}{c|}{100 / 100} \\
Stochastic weight averaging & \multicolumn{3}{c|}{from epoch 200, loss weights 100 / 100} \\
EMA decay & \multicolumn{3}{c|}{0.99} \\
Atomic reference energies $E_0(Z)$ & \multicolumn{3}{c|}{re-estimated on training set} \\
Precision / random seed & \multicolumn{3}{c|}{float32 / 123} \\
\hline
\end{tabular}%
}
\end{table}

\noindent \section{Finding the cutoff} 

To determine the spatial threshold where two water molecules interact within the radial cutoff of the MACE architecture, the trajectory of each dimer geometry was analyzed as a function of interatomic separation. For a model trained with a pairwise cutoff of $R_{\text{cut}} = 5.0\,\text{\AA}$, the closest interatomic distance between Monomer~1 (atoms $0$--$2$) and Monomer~2 (atoms $3$--$5$) was computed across all configurations. The frame yielding a minimum inter-molecular atomic distance nearest to $5.0\,\text{\AA}$ was identified for each water dimer system.  Because the relative orientation of the monomers varies across symmetry configurations, the corresponding COM distance ranges from $5.3983\,\text{\AA}$ for the triple hydrogen bond (\texttt{thb}) configuration to $6.0394\,\text{\AA}$ for the inverted dimer (\texttt{ci}), yielding an ensemble average COM distance of $5.6368\,\text{\AA}$.

\begin{figure}[htbp]
  \centering
  \includegraphics[width=0.8\textwidth]{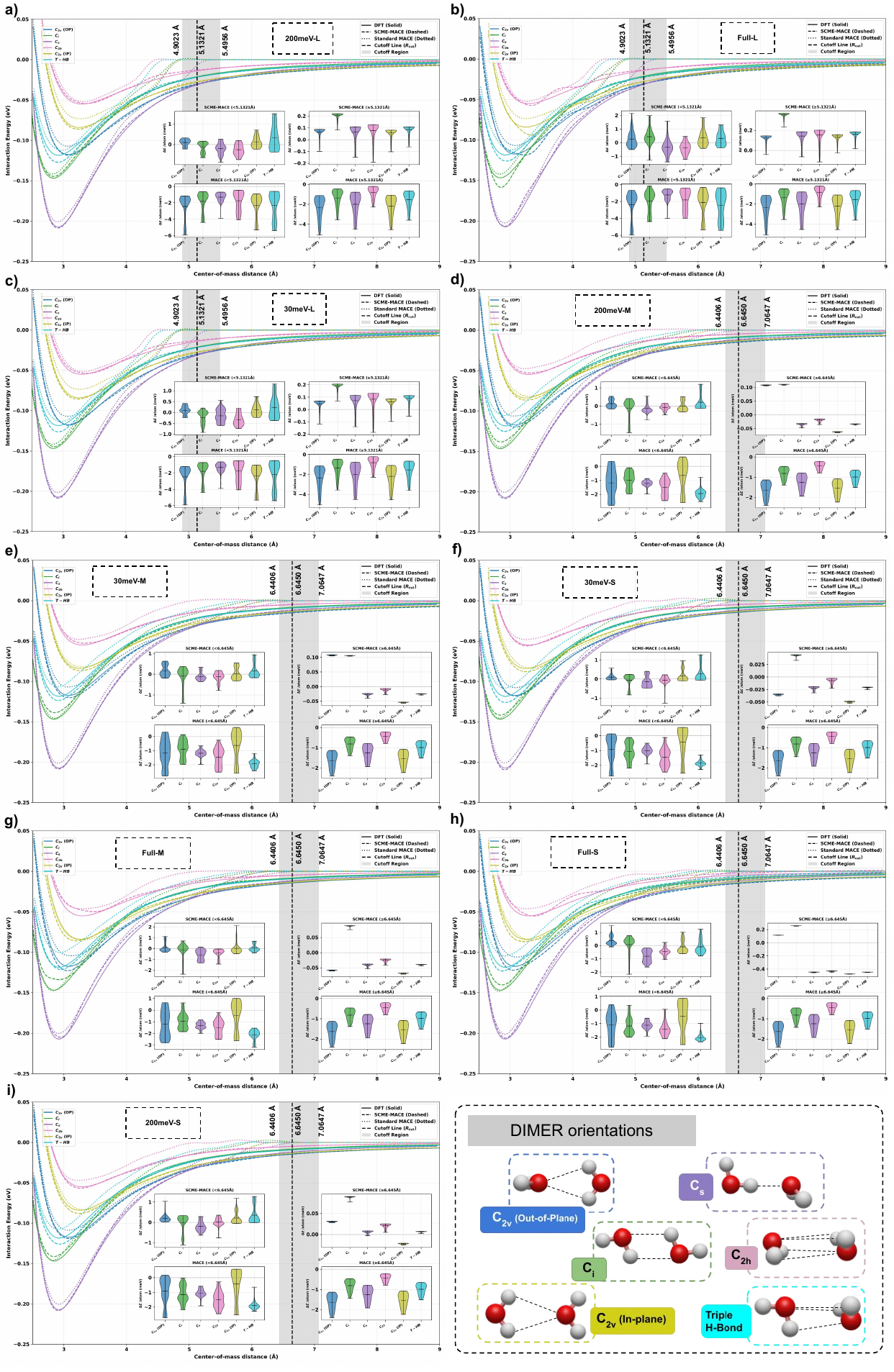}
  \caption{\textbf{Comparison of interaction energy profiles and prediction error distributions across model variants and cutoff regimes.} 
 }
  \label{fig:dimer_curves_combined}
\end{figure}

\textbf{Figure \ref{fig:dimer_curves_combined} explaination:}  Figure~\ref{fig:dimer_curves_combined} systematically compares interaction energy profiles (eV) as a function of center-of-mass distance (\AA) for six key water dimer symmetries ($C_{2v}$ OP, $C_i$, $C_s$, $C_{2h}$, $C_{2v}$ IP, and T-HB) calculated using reference solid DFT (solid lines), SCME-MACE (dashed lines), and standard MACE (dotted lines) across nine distinct model training regimes (panels a--i: 200meV-L, Full-L, 30meV-L, 200meV-M, 30meV-M, 30meV-S, Full-M, Full-S, and 200meV-S). Vertical dashed lines and grey shaded bands mark the model-specific radial cutoff distances ($R_{\text{cut}}$) and transition ranges, set to $5.1321~\text{\AA}$ ($4.9023\text{--}5.4956~\text{\AA}$) for panels~(a--c) and $6.6450~\text{\AA}$ ($6.4406\text{--}7.0647~\text{\AA}$) for panels~(d--i). Each subfigure features inset violin plots quantifying the distribution of per-atom energy prediction errors ($\Delta E/\text{atom}$ in meV) for SCME-MACE (top row) and standard MACE (bottom row), evaluated separately in the short-range ($< R_{\text{cut}}$) and long-range ($\ge R_{\text{cut}}$) regimes, complemented by structural schematics (bottom-right) illustrating the corresponding dimer geometries.

\begin{table}[!t]
\centering
\caption{Interaction-energy errors per atom, $|\Delta E|/N_\mathrm{atoms}$
(meV/atom), of MACE-M and SCME-MACE-L for water clusters
$(\mathrm{H}_2\mathrm{O})_n$, $n = 3$--$6$. Values in brackets are 95\%
confidence intervals from a bootstrap over configurations (1000 resamples).
Q1--Q3 is the interquartile range. For each cluster, the lower MAE or median is
shown in bold where the confidence intervals of the two models do not
overlap.}
\label{tab:energy_errors}
\renewcommand{\arraystretch}{1.15}
\setlength{\tabcolsep}{4pt}
\small
\begin{tabular}{|l|l|c|c|c|r|}
\hline
$(\mathrm{H}_2\mathrm{O})_n$ & Model & MAE & Median & Q1--Q3 & Max \\ \hline
\multirow{2}{*}{$n = 3$} & MACE-M      & 0.705 [0.692, 0.717]          & 0.562 [0.547, 0.574]          & 0.267--0.990 & 5.50 \\
                         & SCME-MACE-L & \textbf{0.456} [0.435, 0.484] & \textbf{0.304} [0.295, 0.311] & 0.132--0.577 & 87.6 \\ \hline
\multirow{2}{*}{$n = 4$} & MACE-M      & 0.404 [0.392, 0.416]          & 0.334 [0.317, 0.355]          & 0.157--0.584 & 2.04 \\
                         & SCME-MACE-L & \textbf{0.310} [0.300, 0.319] & \textbf{0.239} [0.228, 0.249] & 0.114--0.426 & 1.88 \\ \hline
\multirow{2}{*}{$n = 5$} & MACE-M      & 0.363 [0.355, 0.372]          & 0.304 [0.291, 0.314]          & 0.146--0.531 & 1.57 \\
                         & SCME-MACE-L & \textbf{0.284} [0.276, 0.291] & \textbf{0.231} [0.222, 0.240] & 0.109--0.396 & 1.90 \\ \hline
\multirow{2}{*}{$n = 6$} & MACE-M      & 0.354 [0.348, 0.361]          & 0.286 [0.277, 0.295]          & 0.133--0.506 & 1.98 \\
                         & SCME-MACE-L & \textbf{0.318} [0.313, 0.324] & \textbf{0.264} [0.257, 0.270] & 0.122--0.452 & 1.74 \\ \hline
\end{tabular}
\end{table}

\begin{table}[!t]
\centering
\caption{Force-component errors $|\Delta F| = |F_\mathrm{model} - F_\mathrm{DFT}|$
(meV/\AA) of MACE-M and SCME-MACE-L for water clusters $(\mathrm{H}_2\mathrm{O})_n$,
$n = 3$--$6$, pooling the $x$, $y$ and $z$ components of all atoms over all
configurations. Values in brackets are 95\% confidence intervals from a
bootstrap over configurations (1000 resamples). Q1--Q3 is the interquartile
range. For each cluster, the lower MAE or median is shown in bold where the
confidence intervals of the two models do not overlap.}
\label{tab:force_errors}
\renewcommand{\arraystretch}{1.15}
\setlength{\tabcolsep}{4pt}
\small
\begin{tabular}{|l|l|c|c|c|r|}
\hline
$(\mathrm{H}_2\mathrm{O})_n$ & Model & MAE & Median & Q1--Q3 & Max \\ \hline
\multirow{2}{*}{$n = 3$} & MACE-M      & 18.54 [18.35, 18.71]          & 13.02 [12.90, 13.11]          & 5.84--24.52 & 429.0 \\
                         & SCME-MACE-L & 18.34 [18.00, 18.67]          & \textbf{10.15} [10.02, 10.26] & 4.29--21.60 & 1649.0 \\ \hline
\multirow{2}{*}{$n = 4$} & MACE-M      & 16.00 [15.88, 16.12]          & 12.80 [12.69, 12.90]          & 5.97--22.51 & 124.9 \\
                         & SCME-MACE-L & \textbf{14.92} [14.75, 15.10] & \textbf{10.52} [10.40, 10.64] & 4.67--20.17 & 204.6 \\ \hline
\multirow{2}{*}{$n = 5$} & MACE-M      & \textbf{16.92} [16.83, 17.02] & 13.12 [13.05, 13.21]          & 6.03--23.58 & 161.8 \\
                         & SCME-MACE-L & 18.61 [18.44, 18.78]          & \textbf{12.88} [12.77, 13.00] & 5.66--25.16 & 285.8 \\ \hline
\multirow{2}{*}{$n = 6$} & MACE-M      & \textbf{18.65} [18.55, 18.73] & 14.28 [14.20, 14.36]          & 6.57--26.01 & 212.5 \\
                         & SCME-MACE-L & 20.63 [20.50, 20.77]          & \textbf{14.07} [13.97, 14.17] & 6.17--27.74 & 524.5 \\ \hline
\end{tabular}
\end{table}

\begin{figure}
    \centering
    \includegraphics[width=1\linewidth]{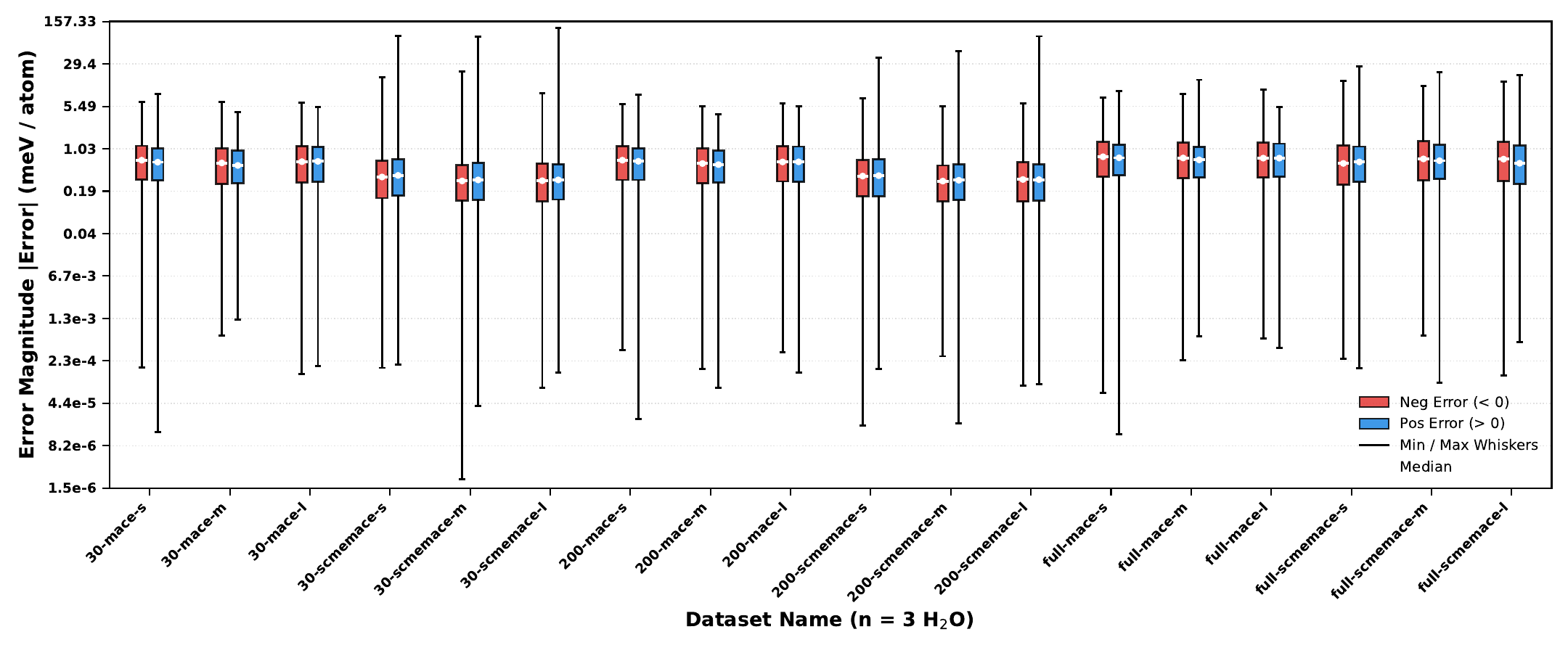}
    \caption{\textbf{Distribution of per-atom absolute energy error magnitudes across water trimer configurations ($n = 3\text{ H}_2\text{O}$).} 
Comparison of absolute per-atom error magnitudes ($|\text{Error}|$ in meV/atom, shown on a logarithmic scale ranging from $1.5\times10^{-6}$ to $157.33\text{ meV/atom}$) for 18 distinct machine-learned interatomic potential variants relative to reference DFT-PBE calculations. For each model variant, errors are partitioned based on the sign of the reference DFT energy: negative reference energies ($E_{\text{DFT}} < 0$, red boxplots) representing bound/attractive states, and positive reference energies ($E_{\text{DFT}} > 0$, blue boxplots) representing repulsive/unbound configurations. The boxplot components define the interquartile range (IQR, 5th to 95th percentiles) by the solid boxes, the median values by the white horizontal lines, mean values by the white dots, and full extent (minimum to maximum error bounds) by the black whiskers. Model variants are categorized across three training dataset regimes (\texttt{30}, \texttt{200}, and \texttt{full}), two potential architectures (\texttt{mace} vs. \texttt{scmemace}), and three model capacity sizes: small (\texttt{-s}), medium (\texttt{-m}), and large (\texttt{-l}).}
    \label{fig:trimer_cluster}
\end{figure}

\begin{figure}
    \centering
    \includegraphics[width=1\linewidth]{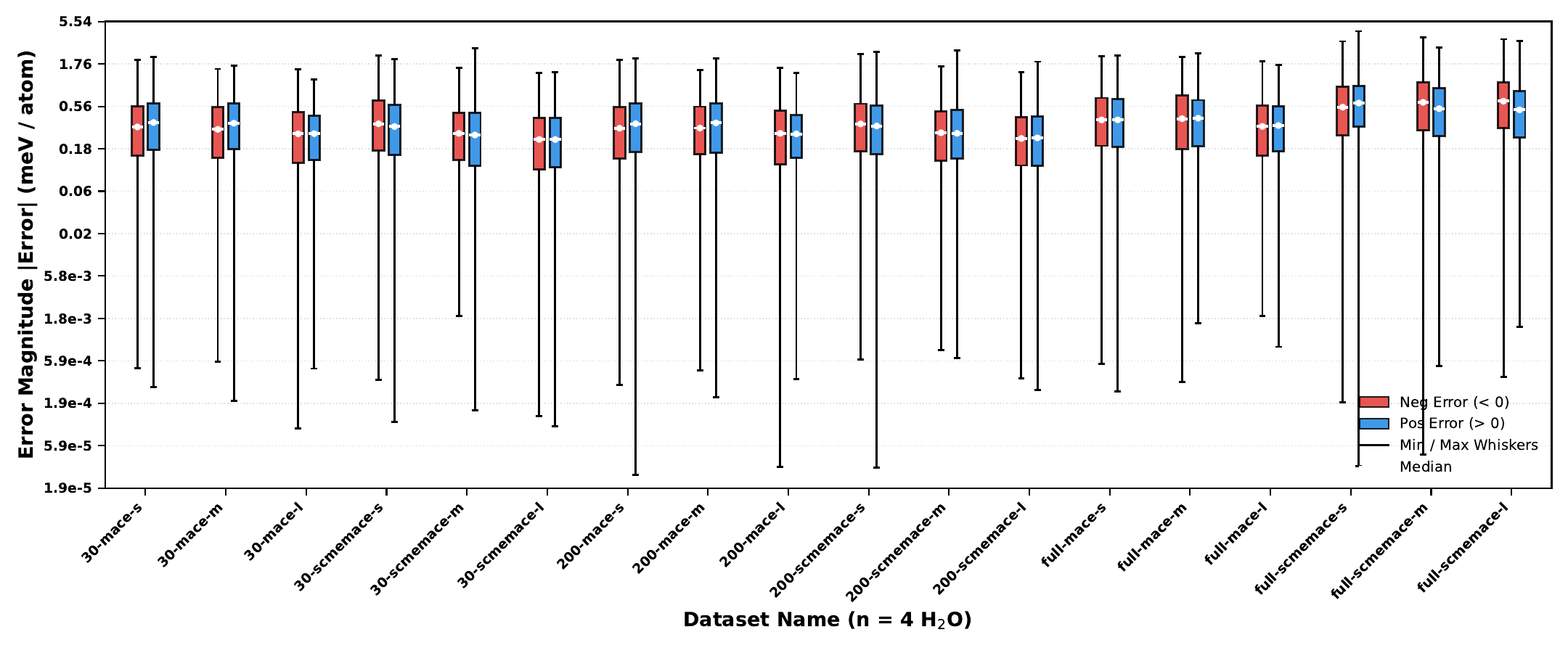}
    \caption{\textbf{Distribution of per-atom absolute energy error magnitudes across water tetramer configurations ($n = 4\text{ H}_2\text{O}$).} Components are explained in Figure \ref{fig:trimer_cluster} caption.}
    \label{fig:tetramer_cluster}
\end{figure}

\begin{figure}
    \centering
    \includegraphics[width=1\linewidth]{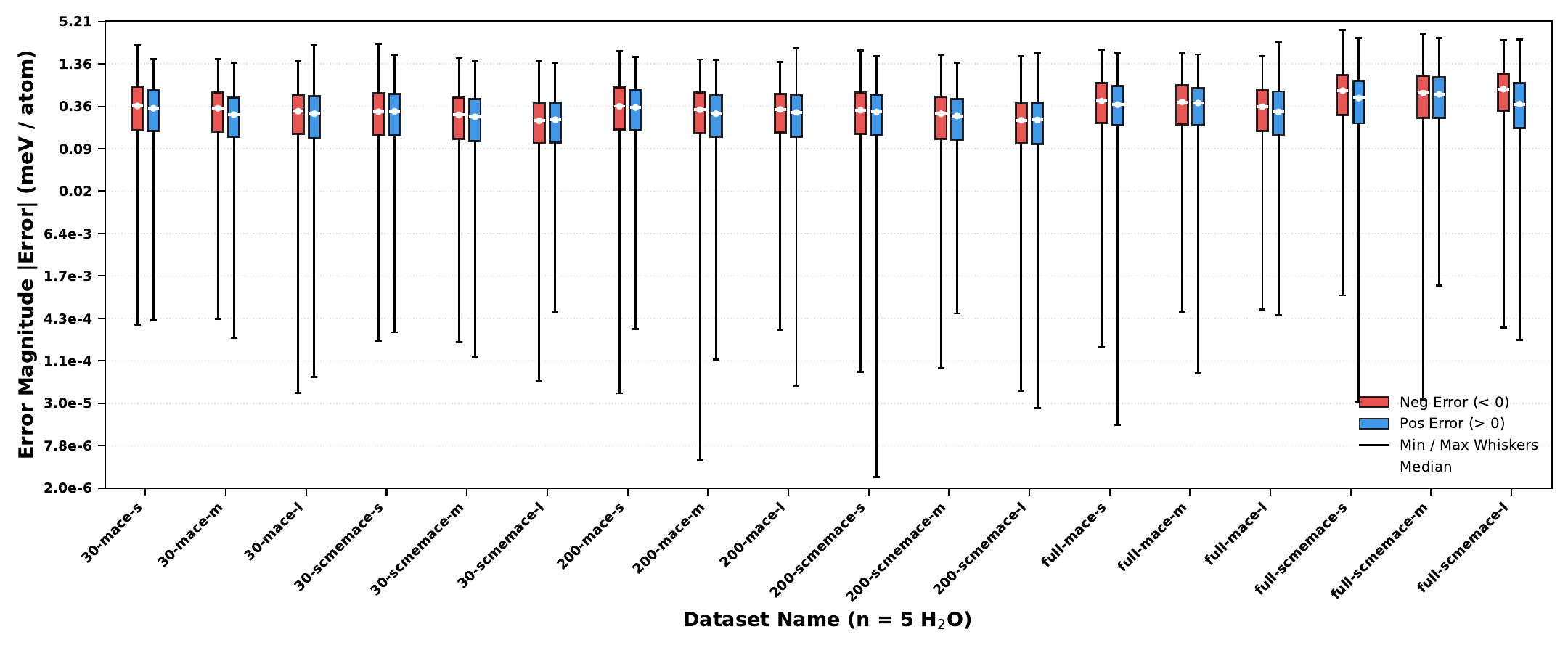}
    \caption{\textbf{Distribution of per-atom absolute energy error magnitudes across water pentamer configurations ($n = 5\text{ H}_2\text{O}$).} Components are explained in Figure \ref{fig:trimer_cluster} caption.}
    \label{fig:pentamer_cluster}
\end{figure}

\begin{figure}
    \centering
    \includegraphics[width=1\linewidth]{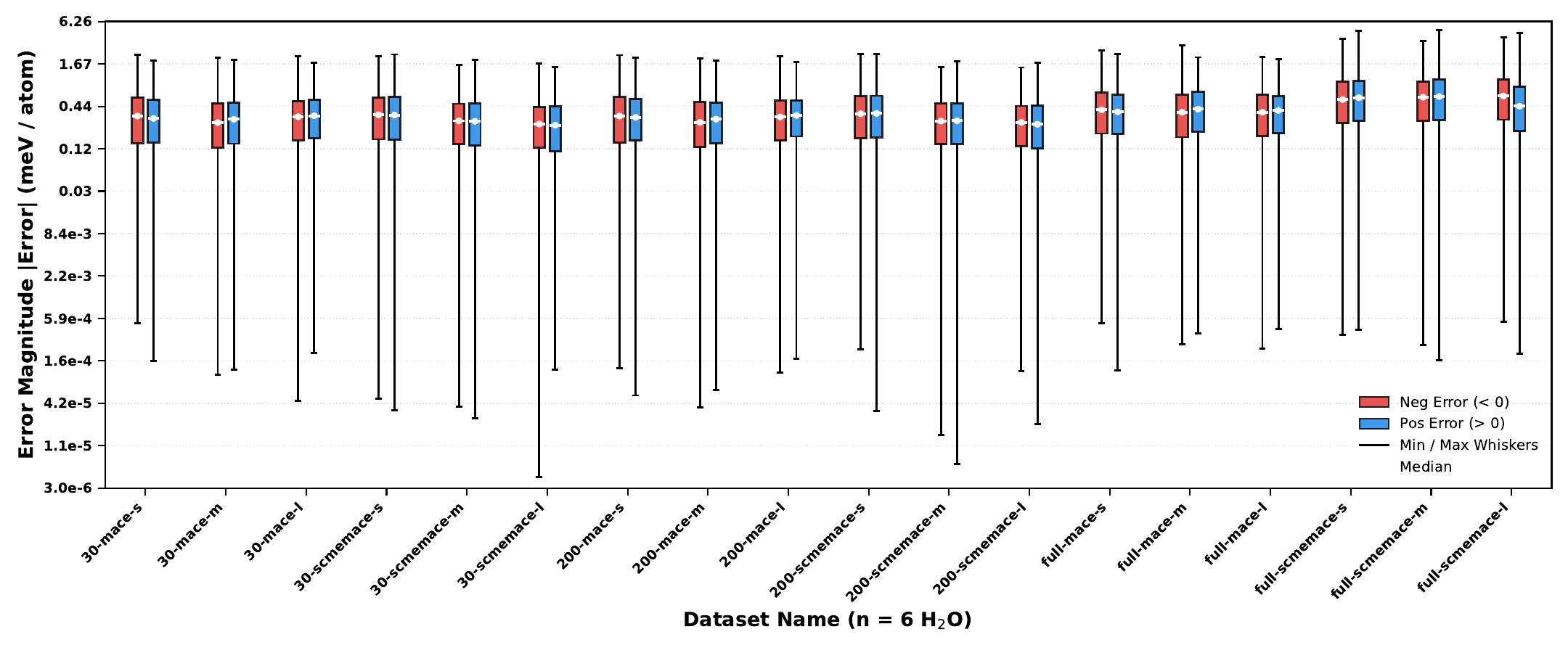}
    \caption{\textbf{Distribution of per-atom absolute energy error magnitudes across water hexamer configurations ($n = 6\text{ H}_2\text{O}$).} Components are explained in Figure \ref{fig:trimer_cluster} caption.}
    \label{fig:hexamer_cluster}
\end{figure}

\begin{figure}[!t]
\centering
\includegraphics[width=\linewidth]{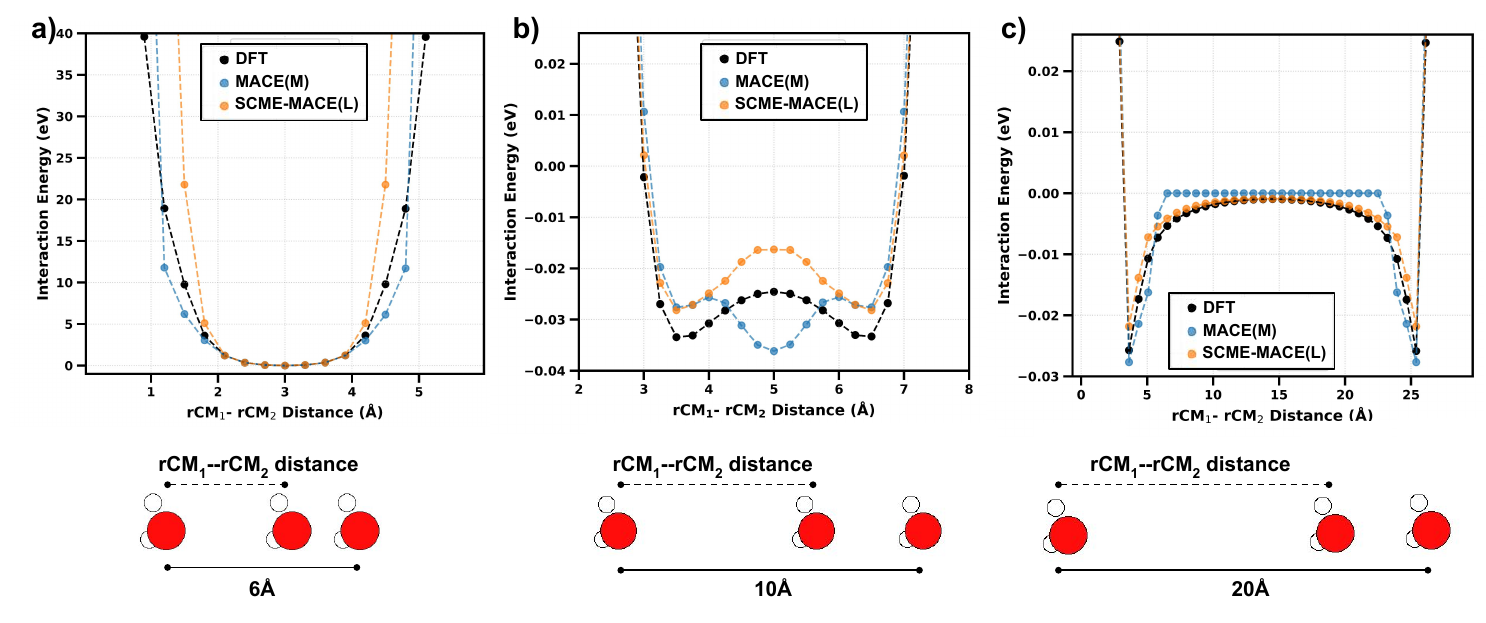} 
\caption{\textbf{Interaction energy profiles for the water trimer system (Zoomed-Out):} Comparison of interaction energies ($E_{\text{interaction}}$ in eV) calculated using reference DFT (black), standard MACE-M (blue), and SCMEMACE-L (orange) as a function of the center-of-mass distance between the first two water molecules ($r\mathrm{CM}_{1}$--$r\mathrm{CM}_2$ distance in \AA) across three distinct spacings between the first and third molecule: \textbf{(a)} 6~\AA, \textbf{(b)} 10~\AA, and \textbf{(c)} 20~\AA. Schematic representations below each plot display the corresponding trimer geometric configurations and overall span distances. Scatter points denote single-point evaluation data, while dashed lines are provided as visual guides.}
  \label{fig:water_trimer_curve}
\end{figure}

\newpage
\section{Extension to other molecular symmetries}

For symmetric linear triatomic molecules such as CO$_2$, the two bonds are
equivalent, so the same coordinates can be used directly. The bond-length
displacements are combined into symmetric and antisymmetric stretching
coordinates, and the bending coordinate is unchanged:
\begin{align}
\Delta r_{\mathrm{CO}_i} &= r_{\mathrm{CO}_i} - r_{\mathrm{ref}} \qquad (i = 1, 2), \\
\Delta s_1 &= \frac{1}{\sqrt{2}}\left(\Delta r_{\mathrm{CO}_1} + \Delta r_{\mathrm{CO}_2}\right), \label{eq:ds1}\\
\Delta s_2 &= \frac{1}{\sqrt{2}}\left(\Delta r_{\mathrm{CO}_1} - \Delta r_{\mathrm{CO}_2}\right), \label{eq:ds2}\\
\Delta s_3 &= \theta_{\mathrm{OCO}} - \theta_{\mathrm{ref}}.
\end{align}

For asymmetric molecules of the general form ABC, the two bonds are no longer
equivalent. Examples are linear species such as acetonitrile and bent species
such as nitroxyl (HNO). In this case the symmetric and antisymmetric
combinations in Eqs.~\eqref{eq:ds1} and \eqref{eq:ds2} lose their meaning. Each
bond is therefore described by its own displacement from its own reference
length:
\begin{align}
\Delta s_1 &= r_{\mathrm{AB}} - r_{\mathrm{AB}}^{\mathrm{ref}}, \label{eq:ds1_1}\\
\Delta s_2 &= r_{\mathrm{BC}} - r_{\mathrm{BC}}^{\mathrm{ref}}, \label{eq:ds2_1}\\
\Delta s_3 &= \theta_{\mathrm{ABC}} - \theta_{\mathrm{ref}}.
\end{align}

\noindent \section{Dipole-dipole polarizabilities of (H$_2$O)$_n$, $n=2-6$.} 

\begin{table}[htbp]
\centering
\caption{Full dipole--dipole polarizability tensors $\boldsymbol{\alpha}$ (in atomic units, $e^2a_0^2E_\mathrm{h}^{-1}$) of water clusters $(\mathrm{H}_2\mathrm{O})_n$, $n = 1$--$6$, from SCME-MACE-L (left) and PBE (right). Both were obtained by finite differences of the total cluster dipole with respect to a uniform external field, $\alpha_{ab} = [\mu_a(+F\hat{e}_b)-\mu_a(-F\hat{e}_b)]/2F$, at the same PBE-relaxed geometries and in the same Cartesian frame. In SCME-MACE-L, the field response comes entirely from the self-consistent SCME induced moments; the MACE term has no field dependence. The PBE tensors are symmetrized, $\tfrac{1}{2}(\boldsymbol{\alpha}+\boldsymbol{\alpha}^{\mathsf{T}})$; their largest relative asymmetry before symmetrization is $1.4\times10^{-4}$. The last column gives the angle $\theta$ between the unique principal axes of the two tensors (equation~\ref{eq:SI_pol_angle}).}
\label{tab:SI_pol_tensors}
\small
\renewcommand{\arraystretch}{1.1}
\begin{tabular}{lccc}
\hline
$(\mathrm{H}_2\mathrm{O})_n$ & SCME-MACE-L & PBE & $\theta$ ($^\circ$) \\
\hline
Monomer & $\left(\begin{array}{rrr} 10.72 & 0.00 & 0.02 \\ 0.00 & 10.80 & 0.08 \\ 0.02 & 0.08 & 10.79 \end{array}\right)$ & $\left(\begin{array}{rrr} 10.71 & 0.00 & 0.02 \\ 0.00 & 10.80 & 0.08 \\ 0.02 & 0.08 & 10.79 \end{array}\right)$ & 0.1 \\[4pt]
Dimer & $\left(\begin{array}{rrr} 25.46 & -0.68 & 0.06 \\ -0.68 & 20.47 & -0.01 \\ 0.06 & -0.01 & 20.50 \end{array}\right)$ & $\left(\begin{array}{rrr} 24.60 & -0.94 & 0.04 \\ -0.94 & 20.49 & -0.02 \\ 0.04 & -0.02 & 20.94 \end{array}\right)$ & 4.7 \\[4pt]
Trimer & $\left(\begin{array}{rrr} 36.42 & 0.03 & -0.50 \\ 0.03 & 36.31 & 0.72 \\ -0.50 & 0.72 & 29.06 \end{array}\right)$ & $\left(\begin{array}{rrr} 35.28 & 0.08 & -0.54 \\ 0.08 & 35.44 & 0.22 \\ -0.54 & 0.22 & 28.62 \end{array}\right)$ & 3.8 \\[4pt]
Tetramer & $\left(\begin{array}{rrr} 50.42 & -0.13 & 1.72 \\ -0.13 & 50.44 & 1.69 \\ 1.72 & 1.69 & 37.97 \end{array}\right)$ & $\left(\begin{array}{rrr} 48.05 & -0.11 & 1.48 \\ -0.11 & 47.99 & 1.44 \\ 1.48 & 1.44 & 37.47 \end{array}\right)$ & 0.1 \\[4pt]
Pentamer & $\left(\begin{array}{rrr} 64.17 & 0.97 & -3.02 \\ 0.97 & 63.33 & 4.64 \\ -3.02 & 4.64 & 48.50 \end{array}\right)$ & $\left(\begin{array}{rrr} 60.38 & 0.91 & -2.70 \\ 0.91 & 59.65 & 3.95 \\ -2.70 & 3.95 & 48.01 \end{array}\right)$ & 1.5 \\[4pt]
Hexamer & $\left(\begin{array}{rrr} 69.38 & 0.18 & 3.34 \\ 0.18 & 66.69 & -0.29 \\ 3.34 & -0.29 & 67.67 \end{array}\right)$ & $\left(\begin{array}{rrr} 66.07 & 0.22 & 3.11 \\ 0.22 & 64.54 & -0.30 \\ 3.11 & -0.30 & 66.08 \end{array}\right)$ & 7.2 \\[4pt]
\hline
\end{tabular}
\end{table}

\paragraph{Principal-axis analysis.}
To compare the orientation of the polarizability response independently of the components in a particular frame, each tensor is diagonalized,
\begin{equation}
\boldsymbol{\alpha} = \sum_{k=1}^{3} \lambda_k\, \mathbf{v}_k \mathbf{v}_k^{\mathsf{T}}, \qquad \lambda_1 \leq \lambda_2 \leq \lambda_3,
\label{eq:SI_pol_eig}
\end{equation}
where $\lambda_k$ are the eigenvalues listed in Table~4 of the main text and $\mathbf{v}_k$ are the orthonormal principal axes. For each cluster, the \emph{unique} axis $k^{*}$ is the one whose eigenvalue is most separated from the other two,
\begin{equation}
k^{*} =
\begin{cases}
1, & \lambda_2-\lambda_1 > \lambda_3-\lambda_2,\\
3, & \text{otherwise}.
\end{cases}
\label{eq:SI_pol_unique}
\end{equation}
For the cyclic trimer, tetramer and pentamer, $k^{*} = 1$ is the out-of-plane axis: it lies within $12^\circ$ (trimer), $0.1^\circ$ (tetramer) and $4^\circ$ (pentamer) of the normal to the best-fit plane of the oxygen atoms, for both SCME-MACE-L and PBE. For the dimer, $k^{*} = 3$ is the axis of the single enhanced eigenvalue and lies within $7^\circ$ (SCME-MACE-L) and $12^\circ$ (PBE) of the O--O axis, i.e.\ close to the hydrogen-bond direction. The hexamer is three-dimensional (each oxygen has three O--O contacts shorter than $3.1$\,\AA, nine in total, consistent with the prism isomer). Its unique axis, $k^{*} = 3$, lies within $13^\circ$ (SCME-MACE-L) and $20^\circ$ (PBE) of the longest principal axis of the oxygen-atom distribution. The misalignment of the SCME-MACE-L and PBE responses is quantified by the angle between their unique axes,
\begin{equation}
\theta = \arccos\!\left|\mathbf{v}^{\mathrm{SCME}}_{k^{*}} \cdot \mathbf{v}^{\mathrm{PBE}}_{k^{*}}\right|,
\label{eq:SI_pol_angle}
\end{equation}
where the absolute value removes the arbitrary sign of an eigenvector, so that $0 \leq \theta \leq 90^\circ$. The unique axis is used because the other two eigenvalues are nearly degenerate (they differ by only about $0.2$\,a.u.\ for the cyclic clusters), which makes the individual eigenvectors within that pair ill-defined. The plane they span, however, is perpendicular to $\mathbf{v}_{k^{*}}$, so $\theta$ also measures the misalignment of that plane. The resulting angles are $0.1$--$7.2^\circ$ (Table~\ref{tab:SI_pol_tensors}). The largest value, for the hexamer, should be read with care: its eigenvalues are the least well separated (the ratio of the larger to the smaller eigenvalue gap is $2.6$, compared with $37$--$80$ for the cyclic clusters), so its unique axis is less sharply defined.

\section{GPAW Egg-Box Error Correction - PES and IR}

The two O--H bonds of water are equivalent, so the exact PES is invariant under
exchange of the hydrogen atoms, $E_\mathrm{mon}(r_{\mr{OH}_1},r_{\mr{OH}_2},\theta_\mr{HOH}) =
E_\mathrm{mon}(r_{\mr{OH}_2},r_{\mr{OH}_1},\theta_\mr{HOH})$. The Morse, H--H repulsion and
damping terms satisfy this by construction, but the polynomial in
equation~(9), fitted with $1 \leq a+b+c \leq 7$ (119 terms), does so only if
$c_{abc} = c_{bac}$. The unconstrained least-squares fit does not impose this. The reference
energies contain small exchange-asymmetric errors, mainly the egg-box error of the real-space
grid (the energy depends on the position of each atom relative to the grid points), and the
configurations are not sampled symmetrically. Because the high-order terms are strongly
correlated, the fit can absorb such noise into nearly cancelling, antisymmetric combinations of
coefficients: the 50 pairs $(c_{abc}, c_{bac})$ with $a \neq b$ differ by 6\% (median), and a few
even differ in sign. We therefore enforced the symmetry after the fit by replacing each pair
with its mean,
\begin{equation}
c^\mathrm{sym}_{abc} = c^\mathrm{sym}_{bac} = \tfrac{1}{2}\left(c_{abc} + c_{bac}\right),
\label{eq:cabc_sym}
\end{equation}
which leaves 69 independent polynomial coefficients. Since all other terms are already
symmetric, this is equivalent to averaging the fitted PES over the exchange of the two bonds,
\begin{equation}
E^\mathrm{sym}_\mathrm{mon}(r_{\mr{OH}_1},r_{\mr{OH}_2},\theta_\mr{HOH}) =
\tfrac{1}{2}\left[E_\mathrm{mon}(r_{\mr{OH}_1},r_{\mr{OH}_2},\theta_\mr{HOH}) +
E_\mathrm{mon}(r_{\mr{OH}_2},r_{\mr{OH}_1},\theta_\mr{HOH})\right],
\label{eq:Emon_sym}
\end{equation}
so the procedure only removes the antisymmetric part of the fit,
\begin{equation}
\Delta E_\mathrm{anti} = E_\mathrm{mon} - E^\mathrm{sym}_\mathrm{mon} =
\tfrac{1}{2}\left[E_\mathrm{mon}(r_{\mr{OH}_1},r_{\mr{OH}_2},\theta_\mr{HOH}) -
E_\mathrm{mon}(r_{\mr{OH}_2},r_{\mr{OH}_1},\theta_\mr{HOH})\right],
\label{eq:Emon_anti}
\end{equation}
and, by the triangle inequality, it cannot change the root-mean-square error (RMSE) of the fit by
more than the RMS of $\Delta E_\mathrm{anti}$. Over $0.80 \leq r_{\mr{OH}_i} \leq 1.30$~\AA{} and
$80^\circ \leq \theta_\mr{HOH} \leq 140^\circ$, $\Delta E_\mathrm{anti}$ has an RMS of $0.09$~meV
and a maximum of $0.31$~meV, about two orders of magnitude below the RMSE of the fit
($6.7$~meV for both the training and the test set). The symmetrization therefore does not degrade
the fit. It makes the minimum exactly symmetric ($r_{\mr{OH}_1} = r_{\mr{OH}_2} = 0.97034$~\AA,
compared with $0.97032$ and $0.97035$~\AA{} before, and
$\theta_\mr{HOH} = 104.373^\circ$), and leaves the harmonic frequencies unchanged to within
$0.01$~cm$^{-1}$ ($1627.66$, $3714.08$ and $3812.52$~cm$^{-1}$).

\paragraph{Reference DFT frequencies.} 
The PBE frequencies were obtained by finite differences of the GPAW forces ($\delta = 0.01$\,\AA, grid spacing $0.18$\,\AA). On a real-space grid, the energy depends weakly on the position of each atom relative to the grid (the egg-box effect), which breaks translational and rotational invariance. This dependence can be expressed as
\begin{equation}
E_\mathrm{grid}(\mathbf{R}_1,\dots,\mathbf{R}_N) = E(\mathbf{R}_1,\dots,\mathbf{R}_N) + \sum_{a=1}^{N} \varepsilon(\mathbf{R}_a), \qquad \varepsilon(\mathbf{R}+h\hat{\mathbf{e}}_k) = \varepsilon(\mathbf{R}),
\label{eq:SI_eggbox}
\end{equation}
The term breaks translational and rotational invariance, so the six rigid-body modes acquire spurious frequencies and mix with the soft intermolecular modes (in this work the six rigid-body modes appear between $383i$ and $215$\,cm$^{-1}$).

Each Cartesian coordinate $R_{ai}$ (atom $a$, direction $i = x,y,z$) is displaced by $\pm\delta$, and the forces $\mathbf{F}$ and the dipole moment $\boldsymbol{\mu}$ are computed at each displaced geometry. With the two-point central stencil,
\begin{align}
H_{ai,bj} &= -\frac{\partial F_{bj}}{\partial R_{ai}} \approx \frac{F_{bj}{(-\delta)} - F_{bj}{(+\delta)}}{2\,\delta},
\label{eq:SI_hess_fd}\\
Z_{\alpha,ai} &= \frac{\partial \mu_\alpha}{\partial R_{ai}} \approx \frac{-\mu_\alpha{(-\delta)} + \mu_\alpha{(+\delta)}}{2\,\delta},
\label{eq:SI_dip_fd}
\end{align}

Because each $\varepsilon(\mathbf{R}_a)$ depends on the coordinates of a single atom, its second derivatives enter only the diagonal $3\times3$ blocks $\mathbf{H}_{aa}$ of the Hessian. Before diagonalization, we therefore imposed the acoustic sum rule, $\sum_b \mathbf{H}_{ab} = 0$, by rebuilding each atom's self block $\mathbf{H}_{aa}$ from its off-diagonal blocks. 

\paragraph{Acoustic sum rule.}
For an isolated system, a rigid translation does not change the forces, which requires
\begin{equation}
\sum_{b=1}^{N} \mathbf{H}_{ab} = \mathbf{0} \qquad \text{for every atom } a,
\label{eq:SI_asr}
\end{equation}
where $\mathbf{H}_{ab}$ is the $3\times3$ block with elements $H_{ai,bj}$. Since the egg-box error, equation~\ref{eq:SI_eggbox}, contaminates only the self blocks, the sum rule is imposed by rebuilding each self block from the off-diagonal blocks of the same row,
\begin{equation}
\mathbf{H}_{aa} \leftarrow -\sum_{b \neq a} \mathbf{H}_{ab},
\label{eq:SI_asr_fix}
\end{equation}
followed by a second symmetrization. If the grid error is exactly of the form of equation~\ref{eq:SI_eggbox}, this removes it completely.

\paragraph{Projection of translations and rotations.}
The corrected Hessian is mass-weighted, $\tilde{\mathbf{H}} = \mathbf{M}^{-1/2}\mathbf{H}\mathbf{M}^{-1/2}$, with $\mathbf{M}$ the diagonal $3N\times3N$ matrix of atomic masses. The mass-weighted translations and infinitesimal rotations are
\begin{equation}
\bigl(\mathbf{t}_k\bigr)_{a} = \sqrt{m_a}\,\hat{\mathbf{e}}_k, \qquad
\bigl(\mathbf{r}_k\bigr)_{a} = \sqrt{m_a}\,\hat{\mathbf{e}}_k \times \bigl(\mathbf{R}_a - \mathbf{R}_\mathrm{COM}\bigr), \qquad k = x,y,z,
\label{eq:SI_rigid}
\end{equation}
where $(\cdot)_a$ denotes the three components belonging to atom $a$ and $\mathbf{R}_\mathrm{COM}$ is the centre of mass. These six vectors are orthonormalized (by a singular value decomposition) into the columns of $\mathbf{Q}$ ($3N\times6$, or $3N\times5$ for a linear molecule), and the projector onto the vibrational subspace is
\begin{equation}
\mathbf{P} = \mathbf{I} - \mathbf{Q}\mathbf{Q}^{\mathsf{T}}.
\label{eq:SI_projector}
\end{equation}
The vibrational frequencies and mass-weighted normal modes then follow from the eigenvalue problem
\begin{equation}
\mathbf{P}\tilde{\mathbf{H}}\mathbf{P}\,\mathbf{v}_n = \lambda_n \mathbf{v}_n, \qquad
\tilde{\nu}_n = \frac{\operatorname{sign}(\lambda_n)\sqrt{|\lambda_n|}}{2\pi c},
\label{eq:SI_eig}
\end{equation}
in which the six eigenvectors lying in the rigid-body subspace ($\lVert\mathbf{Q}^{\mathsf{T}}\mathbf{v}_n\rVert \approx 1$, $\lambda_n = 0$) are discarded. A negative $\lambda_n$ is reported as an imaginary frequency. For $\mathbf{H}$ in eV\,\AA$^{-2}$ and masses in amu, $\sqrt{|\lambda_n|}/2\pi c = 521.47\,\sqrt{|\lambda_n|}$\,cm$^{-1}$.

The monomer was treated in the same way. The correction removes the rigid-body contamination and restores the degeneracies required by symmetry (e.g.\ the doubly degenerate bend and hydrogen-bonded O--H stretch of the $S_4$ tetramer, which are split by $22$ and $21$\,cm$^{-1}$ in the uncorrected Hessian and by $0.1$ and $3.7$\,cm$^{-1}$ after correction). SCME-MACE-L and MACE-M have no grid and were analyzed in the same way, with translations and rotations omitted.

\paragraph{Charge neutrality of the dipole derivatives.}
For a neutral system, a rigid translation does not change the dipole moment, so the atomic polar tensors must satisfy
\begin{equation}
\sum_{a=1}^{N} Z_{\alpha,ak} = 0 \qquad (\alpha, k = x,y,z),
\label{eq:SI_neutral}
\end{equation}
which is imposed by subtracting the mean over atoms, $Z_{\alpha,ak} \leftarrow Z_{\alpha,ak} - \frac{1}{N}\sum_{b} Z_{\alpha,bk}$.

\paragraph{IR intensities.}
With the Cartesian normal-mode displacements $\mathbf{L}_n = \mathbf{M}^{-1/2}\mathbf{v}_n$, the integrated IR intensity of mode $n$ is
\begin{equation}
I_n = \frac{N_\mathrm{A}}{12\,\varepsilon_0 c^2} \left\lVert \frac{\partial\boldsymbol{\mu}}{\partial Q_n} \right\rVert^2
    = \frac{N_\mathrm{A}}{12\,\varepsilon_0 c^2} \sum_{\alpha} \Bigl(\sum_{a,i} Z_{\alpha,ai} L_{ai,n}\Bigr)^2 ,
\label{eq:SI_ir}
\end{equation}
which gives $974.86$\,km\,mol$^{-1}$ per $e^2\,\mathrm{amu}^{-1}$ (equivalently $42.255$\,km\,mol$^{-1}$ per (D/\AA)$^2$\,amu$^{-1}$, the unit used by ASE).

\begin{table}[htbp]
\centering
\caption{Harmonic vibrational frequencies (cm$^{-1}$) of the cyclic water trimer from PBE (corrected Hessian, see text), MACE-M and SCME-MACE-L, with the signed deviations from PBE, $\Delta = \nu_\mathrm{model} - \nu_\mathrm{PBE}$, in cm$^{-1}$ and in percent. Modes are matched by frequency order within each region; the six rigid-body modes are omitted.}
\label{tab:SI_freq_trimer}
\small
\begin{tabular}{rr rrr rrr}
\hline
 & & \multicolumn{3}{c}{MACE-M} & \multicolumn{3}{c}{SCME-MACE-L} \\
Mode & PBE & $\nu$ & $\Delta$ & $\Delta$ (\%) & $\nu$ & $\Delta$ & $\Delta$ (\%) \\
\hline
\multicolumn{8}{l}{\textit{Intermolecular}} \\
6 & 190.3 & 189.5 & $-0.8$ & $-0.4$ & 198.5 & $+8.2$ & $+4.3$ \\
7 & 195.7 & 200.7 & $+5.0$ & $+2.6$ & 207.7 & $+12.0$ & $+6.1$ \\
8 & 212.2 & 214.8 & $+2.6$ & $+1.2$ & 229.5 & $+17.3$ & $+8.2$ \\
9 & 218.0 & 224.2 & $+6.2$ & $+2.8$ & 235.9 & $+17.9$ & $+8.2$ \\
10 & 223.9 & 227.1 & $+3.2$ & $+1.4$ & 238.9 & $+15.0$ & $+6.7$ \\
11 & 260.1 & 261.8 & $+1.7$ & $+0.7$ & 268.9 & $+8.8$ & $+3.4$ \\
12 & 382.7 & 370.9 & $-11.8$ & $-3.1$ & 378.9 & $-3.8$ & $-1.0$ \\
13 & 395.5 & 382.3 & $-13.2$ & $-3.3$ & 390.0 & $-5.5$ & $-1.4$ \\
14 & 482.1 & 473.9 & $-8.2$ & $-1.7$ & 479.7 & $-2.4$ & $-0.5$ \\
15 & 640.1 & 613.7 & $-26.4$ & $-4.1$ & 618.8 & $-21.3$ & $-3.3$ \\
16 & 709.1 & 694.4 & $-14.7$ & $-2.1$ & 697.4 & $-11.7$ & $-1.6$ \\
17 & 947.3 & 926.5 & $-20.8$ & $-2.2$ & 929.4 & $-17.9$ & $-1.9$ \\
\hline
\multicolumn{8}{l}{\textit{H--O--H bend}} \\
18 & 1599.4 & 1539.3 & $-60.1$ & $-3.8$ & 1638.9 & $+39.5$ & $+2.5$ \\
19 & 1602.5 & 1542.7 & $-59.8$ & $-3.7$ & 1642.7 & $+40.2$ & $+2.5$ \\
20 & 1622.3 & 1559.3 & $-63.0$ & $-3.9$ & 1656.7 & $+34.4$ & $+2.1$ \\
\hline
\multicolumn{8}{l}{\textit{Hydrogen-bonded O--H stretch}} \\
21 & 3322.8 & 3417.3 & $+94.5$ & $+2.8$ & 3381.0 & $+58.2$ & $+1.8$ \\
22 & 3411.9 & 3470.0 & $+58.1$ & $+1.7$ & 3438.9 & $+27.0$ & $+0.8$ \\
23 & 3421.5 & 3477.6 & $+56.1$ & $+1.6$ & 3447.7 & $+26.2$ & $+0.8$ \\
\hline
\multicolumn{8}{l}{\textit{Free O--H stretch}} \\
24 & 3777.1 & 3778.2 & $+1.1$ & $0.0$ & 3759.5 & $-17.6$ & $-0.5$ \\
25 & 3780.2 & 3780.1 & $-0.1$ & $0.0$ & 3761.7 & $-18.5$ & $-0.5$ \\
26 & 3783.4 & 3780.2 & $-3.2$ & $-0.1$ & 3762.6 & $-20.8$ & $-0.5$ \\
\hline
\end{tabular}
\end{table}

\begin{table}[htbp]
\centering
\caption{Harmonic vibrational frequencies (cm$^{-1}$) of the cyclic water tetramer ($S_4$) from PBE (corrected Hessian, see text), MACE-M and SCME-MACE-L, with the signed deviations from PBE, $\Delta = \nu_\mathrm{model} - \nu_\mathrm{PBE}$, in cm$^{-1}$ and in percent. Modes are matched by frequency order within each region; the six rigid-body modes are omitted.}
\label{tab:SI_freq_tetramer}
\small
\begin{tabular}{rr rrr rrr}
\hline
 & & \multicolumn{3}{c}{MACE-M} & \multicolumn{3}{c}{SCME-MACE-L} \\
Mode & PBE & $\nu$ & $\Delta$ & $\Delta$ (\%) & $\nu$ & $\Delta$ & $\Delta$ (\%) \\
\hline
\multicolumn{8}{l}{\textit{Intermolecular}} \\
6 & 49.6 & 55.0 & $+5.4$ & $+10.9$ & 55.9 & $+6.3$ & $+12.7$ \\
7 & 94.9 & 101.7 & $+6.8$ & $+7.2$ & 103.4 & $+8.5$ & $+9.0$ \\
8 & 219.3 & 214.1 & $-5.2$ & $-2.4$ & 212.1 & $-7.2$ & $-3.3$ \\
9 & 241.0 & 241.3 & $+0.3$ & $+0.1$ & 252.8 & $+11.8$ & $+4.9$ \\
10 & 262.0 & 272.4 & $+10.4$ & $+4.0$ & 269.6 & $+7.6$ & $+2.9$ \\
11 & 264.5 & 272.5 & $+8.0$ & $+3.0$ & 269.6 & $+5.1$ & $+1.9$ \\
12 & 281.8 & 277.5 & $-4.3$ & $-1.5$ & 285.8 & $+4.0$ & $+1.4$ \\
13 & 283.8 & 277.6 & $-6.2$ & $-2.2$ & 285.8 & $+2.0$ & $+0.7$ \\
14 & 287.3 & 291.6 & $+4.3$ & $+1.5$ & 288.9 & $+1.6$ & $+0.6$ \\
15 & 323.6 & 315.6 & $-8.0$ & $-2.5$ & 324.1 & $+0.5$ & $+0.2$ \\
16 & 443.9 & 438.8 & $-5.1$ & $-1.1$ & 449.1 & $+5.2$ & $+1.2$ \\
17 & 480.5 & 489.9 & $+9.4$ & $+2.0$ & 497.2 & $+16.7$ & $+3.5$ \\
18 & 491.4 & 494.8 & $+3.4$ & $+0.7$ & 502.8 & $+11.4$ & $+2.3$ \\
19 & 493.9 & 494.9 & $+1.0$ & $+0.2$ & 502.8 & $+8.9$ & $+1.8$ \\
20 & 806.4 & 810.0 & $+3.6$ & $+0.4$ & 810.6 & $+4.2$ & $+0.5$ \\
21 & 896.4 & 890.2 & $-6.2$ & $-0.7$ & 895.1 & $-1.3$ & $-0.1$ \\
22 & 900.9 & 890.2 & $-10.7$ & $-1.2$ & 895.1 & $-5.8$ & $-0.6$ \\
23 & 1071.1 & 1060.2 & $-10.9$ & $-1.0$ & 1070.7 & $-0.4$ & $0.0$ \\
\hline
\multicolumn{8}{l}{\textit{H--O--H bend}} \\
24 & 1597.9 & 1542.5 & $-55.4$ & $-3.5$ & 1642.0 & $+44.1$ & $+2.8$ \\
25 & 1615.6 & 1551.3 & $-64.3$ & $-4.0$ & 1653.2 & $+37.6$ & $+2.3$ \\
26 & 1615.7 & 1551.4 & $-64.3$ & $-4.0$ & 1653.2 & $+37.5$ & $+2.3$ \\
27 & 1648.0 & 1581.7 & $-66.3$ & $-4.0$ & 1680.5 & $+32.5$ & $+2.0$ \\
\hline
\multicolumn{8}{l}{\textit{Hydrogen-bonded O--H stretch}} \\
28 & 3049.4 & 3124.6 & $+75.2$ & $+2.5$ & 3090.5 & $+41.1$ & $+1.3$ \\
29 & 3189.9 & 3222.4 & $+32.5$ & $+1.0$ & 3185.6 & $-4.3$ & $-0.1$ \\
30 & 3193.6 & 3222.4 & $+28.8$ & $+0.9$ & 3185.7 & $-7.9$ & $-0.2$ \\
31 & 3245.8 & 3294.1 & $+48.3$ & $+1.5$ & 3242.9 & $-2.9$ & $-0.1$ \\
\hline
\multicolumn{8}{l}{\textit{Free O--H stretch}} \\
32 & 3775.8 & 3755.5 & $-20.3$ & $-0.5$ & 3742.5 & $-33.3$ & $-0.9$ \\
33 & 3776.5 & 3755.5 & $-21.0$ & $-0.6$ & 3742.6 & $-33.9$ & $-0.9$ \\
34 & 3778.0 & 3759.2 & $-18.8$ & $-0.5$ & 3747.2 & $-30.8$ & $-0.8$ \\
35 & 3779.4 & 3763.0 & $-16.4$ & $-0.4$ & 3747.3 & $-32.1$ & $-0.8$ \\
\hline
\end{tabular}
\end{table}

\begin{table}[htbp]
\centering
\caption{Harmonic vibrational frequencies (cm$^{-1}$) of the cyclic water pentamer from PBE (corrected Hessian, see text), MACE-M and SCME-MACE-L, with the signed deviations from PBE, $\Delta = \nu_\mathrm{model} - \nu_\mathrm{PBE}$, in cm$^{-1}$ and in percent. Modes are matched by frequency order within each region; the six rigid-body modes are omitted.}
\label{tab:SI_freq_pentamer}
\small
\begin{tabular}{rr rrr rrr}
\hline
 & & \multicolumn{3}{c}{MACE-M} & \multicolumn{3}{c}{SCME-MACE-L} \\
Mode & PBE & $\nu$ & $\Delta$ & $\Delta$ (\%) & $\nu$ & $\Delta$ & $\Delta$ (\%) \\
\hline
\multicolumn{8}{l}{\textit{Intermolecular}} \\
6 & 21.4 & 27.1 & $+5.7$ & $+26.6$ & 28.3 & $+6.9$ & $+32.2$ \\
7 & 41.8 & 44.0 & $+2.2$ & $+5.3$ & 44.5 & $+2.7$ & $+6.5$ \\
8 & 75.9 & 88.9 & $+13.0$ & $+17.1$ & 86.6 & $+10.7$ & $+14.1$ \\
9 & 79.0 & 90.5 & $+11.5$ & $+14.6$ & 88.8 & $+9.8$ & $+12.4$ \\
10 & 187.3 & 216.3 & $+29.0$ & $+15.5$ & 221.7 & $+34.4$ & $+18.4$ \\
11 & 224.8 & 227.3 & $+2.5$ & $+1.1$ & 226.0 & $+1.2$ & $+0.5$ \\
12 & 236.2 & 230.3 & $-5.9$ & $-2.5$ & 237.0 & $+0.8$ & $+0.3$ \\
13 & 253.0 & 253.3 & $+0.3$ & $+0.1$ & 261.4 & $+8.4$ & $+3.3$ \\
14 & 256.1 & 282.2 & $+26.1$ & $+10.2$ & 284.8 & $+28.7$ & $+11.2$ \\
15 & 265.9 & 297.6 & $+31.7$ & $+11.9$ & 297.4 & $+31.5$ & $+11.8$ \\
16 & 304.1 & 302.1 & $-2.0$ & $-0.7$ & 306.1 & $+2.0$ & $+0.7$ \\
17 & 326.1 & 316.7 & $-9.4$ & $-2.9$ & 323.9 & $-2.2$ & $-0.7$ \\
18 & 327.3 & 370.7 & $+43.4$ & $+13.3$ & 371.3 & $+44.0$ & $+13.4$ \\
19 & 331.7 & 375.2 & $+43.5$ & $+13.1$ & 376.5 & $+44.8$ & $+13.5$ \\
20 & 458.8 & 448.5 & $-10.3$ & $-2.2$ & 459.5 & $+0.7$ & $+0.2$ \\
21 & 467.2 & 464.7 & $-2.5$ & $-0.5$ & 476.5 & $+9.3$ & $+2.0$ \\
22 & 495.4 & 495.5 & $+0.1$ & $0.0$ & 505.2 & $+9.8$ & $+2.0$ \\
23 & 503.2 & 510.6 & $+7.4$ & $+1.5$ & 519.1 & $+15.9$ & $+3.2$ \\
24 & 581.5 & 564.1 & $-17.4$ & $-3.0$ & 577.1 & $-4.4$ & $-0.8$ \\
25 & 772.6 & 783.5 & $+10.9$ & $+1.4$ & 785.8 & $+13.2$ & $+1.7$ \\
26 & 841.7 & 846.3 & $+4.6$ & $+0.5$ & 850.2 & $+8.5$ & $+1.0$ \\
27 & 925.1 & 941.2 & $+16.1$ & $+1.7$ & 945.6 & $+20.5$ & $+2.2$ \\
28 & 956.7 & 957.9 & $+1.2$ & $+0.1$ & 963.2 & $+6.5$ & $+0.7$ \\
29 & 1058.4 & 1065.1 & $+6.7$ & $+0.6$ & 1073.5 & $+15.1$ & $+1.4$ \\
\hline
\multicolumn{8}{l}{\textit{H--O--H bend}} \\
30 & 1597.1 & 1535.6 & $-61.5$ & $-3.9$ & 1636.8 & $+39.7$ & $+2.5$ \\
31 & 1610.9 & 1545.3 & $-65.6$ & $-4.1$ & 1647.1 & $+36.2$ & $+2.2$ \\
32 & 1625.6 & 1556.4 & $-69.2$ & $-4.3$ & 1658.4 & $+32.8$ & $+2.0$ \\
33 & 1647.2 & 1575.7 & $-71.5$ & $-4.3$ & 1677.5 & $+30.3$ & $+1.8$ \\
34 & 1658.9 & 1584.6 & $-74.3$ & $-4.5$ & 1685.1 & $+26.2$ & $+1.6$ \\
\hline
\multicolumn{8}{l}{\textit{Hydrogen-bonded O--H stretch}} \\
35 & 2990.7 & 3061.3 & $+70.6$ & $+2.4$ & 3030.1 & $+39.4$ & $+1.3$ \\
36 & 3119.5 & 3150.9 & $+31.4$ & $+1.0$ & 3120.1 & $+0.6$ & $0.0$ \\
37 & 3128.0 & 3152.5 & $+24.5$ & $+0.8$ & 3122.2 & $-5.8$ & $-0.2$ \\
38 & 3196.1 & 3240.6 & $+44.5$ & $+1.4$ & 3190.2 & $-5.9$ & $-0.2$ \\
39 & 3203.9 & 3242.4 & $+38.5$ & $+1.2$ & 3192.1 & $-11.8$ & $-0.4$ \\
\hline
\multicolumn{8}{l}{\textit{Free O--H stretch}} \\
40 & 3778.3 & 3753.4 & $-24.9$ & $-0.7$ & 3741.4 & $-36.9$ & $-1.0$ \\
41 & 3779.6 & 3755.2 & $-24.4$ & $-0.6$ & 3743.6 & $-36.0$ & $-1.0$ \\
42 & 3781.5 & 3758.1 & $-23.4$ & $-0.6$ & 3746.5 & $-35.0$ & $-0.9$ \\
43 & 3782.3 & 3762.9 & $-19.4$ & $-0.5$ & 3748.8 & $-33.5$ & $-0.9$ \\
44 & 3783.7 & 3764.5 & $-19.2$ & $-0.5$ & 3750.1 & $-33.6$ & $-0.9$ \\
\hline
\end{tabular}
\end{table}
